\documentclass[12pt]{article}
\usepackage{graphicx}
\usepackage{amsfonts,amsmath,amssymb,epsf}
\usepackage{amsmath,braket}

\usepackage{hyperref,color}
\usepackage[toc,page]{appendix}
\usepackage{tikz}
\usepackage{cite}
\hypersetup{
    unicode=false,          
    pdftoolbar=true,        
    pdfmenubar=true,        
    pdffitwindow=false,     
    pdfstartview={FitH},    
    pdfnewwindow=true,      
    colorlinks=true,       
    linkcolor=blue,          
    citecolor=blue,        
    filecolor=blue,      
    urlcolor=blue           
}
\usepackage{hyperref}

\usepackage[T1]{fontenc}

\usepackage{braket}
\usepackage{amsmath}
\usepackage{amssymb}
\usepackage{caption}

\makeatletter
\numberwithin{figure}{section}
\numberwithin{equation}{section}
\numberwithin{table}{section}

\newcommand{\be}{\begin{equation}}
\newcommand{\ba}{\begin{eqnarray}}
\newcommand{\ea}{\end{eqnarray}}
\newcommand{\ee}{\end{equation}}

\newcommand{\bea}{\begin{eqnarray}}
\newcommand{\eea}{\end{eqnarray}}
\newcommand{\bes}{\begin{equation*}}
\newcommand{\beas}{\begin{eqnarray*}}
\newcommand{\eeas}{\end{eqnarray*}}
\newcommand{\bas}{\begin{array*}}
\newcommand{\eas}{\end{array*}}
\newcommand{\ees}{\end{equation*}}
\newcommand{\nn}{\nonumber}
\newcommand{\p}{\partial}

\newcommand{\intI}[2]{
\hspace{-6ex}\int\limits_{\hspace{7ex}{#1}\leq y\leq {#2}} \hspace{-6ex}}
\newcommand{\intb}[1]{
\hspace{-2ex}\int\limits_{\hspace{3ex}y={#1}} \hspace{-2ex}}
\newcommand{\inty}{\int_{\yir}^{\yuv}dy\,}

\newcommand{\sumn}{\sum_{n=1}^\infty}
\newcommand{\sump}{\sum_{p=0}^\infty}

\newcommand{\yuv}[0]{y_\mathrm{UV}}
\newcommand{\yir}[0]{y_\mathrm{IR}}
\newcommand{\euv}[0]{\eta_\mathrm{UV}}
\newcommand{\eir}[0]{\eta_\mathrm{IR}}

\newcommand{\wt}{\widetilde}

\newcommand{\ra}{\rightarrow}

\newcommand{\tr}{\operatorname{tr}}
\newcommand{\Tr}{\operatorname{Tr}}
\newcommand{\cA}{{\cal A}}
\newcommand{\cF}{{\cal F}}
\newcommand{\cO}{{\cal O}}

\makeatother
\usepackage{comment}
\usepackage{babel}

\allowdisplaybreaks

\begin{document}

\begin{titlepage}
\thispagestyle{empty}

\begin{flushright}
KUNS-3142
\\
 RIKEN-iTHEMS-Report-26
\end{flushright}

\vspace{0.5cm}

\begin{center}
\noindent{\Large \bf 
Unifying Photons and Gravitons with Hadrons\\[10pt] in Holographic QCD }
\vspace{1.2cm}

Shigeki Sugimoto$^*$$^\dagger$$^\ddagger$, Yu-ki Suzuki$^\infty$,
Daichi Takeda$^\infty$
\vspace{0.8cm}\\

{\it $^*$Department of Physics, Kyoto University, Kyoto 606-8502, Japan}\\
\vspace{0.1cm}
{\it $^\dagger$Center for Gravitational Physics and Quantum Information,
Yukawa Institute for Theoretical Physics, Kyoto University, Kyoto 606-8502, Japan}\\
\vspace{0.1cm}
{\it $^\ddagger$Kavli Institute for the Physics and Mathematics of the Universe (WPI),\\
The University of Tokyo, Kashiwanoha, Kashiwa 277-8583, Japan},\\
\vspace{0.1cm}
{\it $^\infty$ RIKEN Center for Interdisciplinary Theoretical and\\ Mathematical Sciences (iTHEMS), Wako, Saitama 351-0198, Japan}

\end{center}
\vspace{0.5cm}

\begin{abstract}

We study a bottom-up holographic model of QCD with dynamical gauge fields and gravity, in which photons and mesons are unified in a 5-dimensional gauge field, while gravitons and glueballs are unified in the bulk metric. The model is constructed by combining the Randall-Sundrum model and holographic QCD with Neumann boundary conditions imposed on a selected components of the gauge field as well as the metric at the UV brane.
We analyze the spectrum and the strength of interactions, and show how the hierarchy among gravitational, electromagnetic and hadronic interactions arise in this framework. As the UV brane approaches the AdS boundary, the photons and gravitons decouple, while the hadronic mass scale and interactions remain finite.
Introducing an electron field localized on the UV brane, we compute tree-level scattering amplitudes involving electrons and charged pions in our model, and compare them with those of the hidden local symmetry model coupled to a dynamical photon field.
We further construct a formal effective action that makes vector meson dominance manifest. Interestingly, the photon field no longer appears explicitly in the effective action, but electromagnetic interactions are recovered through a massless pole that emerges in the collective vector meson propagator. Since this description is equivalent to the original one, comparing the two yields nontrivial identities and sum rules relating the electric charge, meson masses, and hadronic couplings.

\end{abstract}

\end{titlepage}

\newpage

\tableofcontents
\newpage
\section{Introduction}
\label{introduction}

\subsubsection*{Motivation}

The gauge/string duality (also called the AdS/CFT correspondence for conformal field theory (CFT)) states an equivalence between a gauge theory and a string theory in some curved background~\cite{Maldacena:1997re}. For a gauge theory defined in a $d$-dimensional flat spacetime, the spacetime of the dual string theory description is a $(d+1)$-dimensional (or higher-dimensional) warped spacetime (times a compact manifold). Because it connects two theories defined in different spacetime dimensions, it is also referred to as holographic duality.

One might wonder whether the Standard Model of elementary particles admits a holographic dual description in terms of string theory in a higher-dimensional warped spacetime.
Since holography is particularly useful for studying strongly coupled large-$N$ gauge theories, a possible approach to answering this question is to consider a holographic description of the QCD sector of the Standard Model.\footnote{See, e.g., \cite{Cascales:2005rj,Franco:2008jc} for other approaches to this question.} A holographic description of QCD was proposed in \cite{Sakai:2004cn} (see also \cite{Kruczenski:2003uq}) based on an intersecting D-brane configuration in type IIA string theory.
This construction suggests that QCD can be described by string theory in a higher-dimensional warped spacetime, with open and closed strings interpreted as mesons and glueballs, respectively. A natural question is whether this framework can be extended to include dynamical 4-dimensional gravity as well as the other degrees of freedom in the Standard Model, such as photons, W/Z-bosons, Higgs bosons and leptons.

To explain our idea, let us briefly summarize an intuitive understanding of why the gauge/string duality works~\cite{Maldacena:1997re}. Consider, for example, $N_c$ D3-branes in type IIB string theory. The theory realized on the D3-brane worldvolume is ${\cal N}=4$ supersymmetric Yang-Mills (SYM) theory (with higher derivative terms) coupled with massive stringy excited states and gravity as well as other closed string states in 10 dimensions. 
It can be shown that this theory flows to ${\cal N}=4$ SYM decoupled from other fields in a decoupling limit in which the string length $l_s$ is taken to be zero. On the other hand, if one views the D3-branes as the corresponding solution of supergravity equations of motion,
this decoupling limit corresponds to the near-horizon limit in which the D3-brane solution becomes AdS$_5\times S^5$. This suggests that ${\cal N}=4$ SYM is equivalent to type IIB string theory in AdS$_5\times S^5$, because both descriptions are obtained by taking the same limit in the same system (D3-branes) with different viewpoints.

It is then reasonable to expect that the duality holds even before taking the decoupling/near-horizon limit. In the example considered above, ${\cal N}=4$ SYM coupled with gravity and other fields, realized as an open-closed string system in type IIB string theory with D3-branes is conjectured to be equivalent to type IIB string theory in the D3-brane background without taking the near-horizon limit. In this example, however, the gravitons propagate in the 10-dimensional spacetime. One way to obtain 4-dimensional gravity is to compactify the system to 4 dimensions. This type of setup was already considered in 1999 by Verlinde in \cite{Verlinde:1999fy}. (See also \cite{Brower:2002xp}.) Intriguingly, it was pointed out that the fundamental Planck-scale string and the QCD string (in the case of a confining gauge theory realized on the D-branes) appear as the same object in the description obtained by replacing the D-branes with the corresponding curved background.
The realization of 4-dimensional gravity, and the mechanism to relate the Planck scale to the QCD scale were also motivated by the works of Randall and Sundrum \cite{Randall:1999ee,Randall:1999vf}.

In order to apply this idea to more realistic systems, one could start with the Standard Model realized as an intersecting D-brane system, such as \cite{Ibanez:2001nd}.\footnote{See, e.g., \cite{Blumenhagen:2006ci,Ibanez:2012zz} for reviews of the intersecting D-brane models} By replacing some of the D-branes in the system with the corresponding supergravity solution, a new description of the Standard Model would be obtained. If one wishes to consider a holographic dual of the QCD sector, one is led to replace the D-branes carrying the $SU(3)$ color degrees of freedom, referred to as color branes, with the corresponding supergravity solution and treat the other D-branes as probes \cite{Karch:2002sh}, as was done in the holographic QCD proposed in \cite{Kruczenski:2003uq,Sakai:2004cn}.
Unfortunately, it is not straightforward to find an explicit supergravity solution for this system. In order to proceed, we analyze a bottom-up model that captures the essential features of the physics we are interested in.

\subsubsection*{Unification of Mesons and Photons, and of Glueballs and Gravitons}

In this paper, we study a holographic description of QCD coupled with the dynamical gauge field associated with a subgroup $H$ of chiral symmetry $G=U(N_f)_L\times U(N_f)_R$ as well as dynamical gravitons, using a bottom-up holographic model of QCD.
When $H$ is chosen to be the electromagnetic $U(1)_{\rm EM}$ embedded in $G$, we obtain a system with dynamical photons.
An interesting point here is that the photons (and other gauge particles associated with $H$) are unified with mesons such as $\pi$, $\eta$, $\rho$, $\omega$, $a_1$, $f_1$, etc., in a 5-dimensional gauge field. Upon Kaluza-Klein (KK) decomposition of the 5-dimensional gauge field, the photon and pion appear as zero modes in the vector and scalar components in 4 dimensions, respectively, and other mesons are obtained as massive modes, as it was studied in \cite{DaRold:2005mxj}. The unification of photons and mesons is expected in the string theory realization considered above, because both arise from open strings ending on the probe branes.
The analogous argument can be applied to the gravity sector in which the KK decomposition of the 5-dimensional metric induces 4-dimensional massless gravitons as well as massive glueballs, realizing the unification of gravitons and glueballs as pointed out in \cite{Verlinde:1999fy}.
This unification is similar to gauge-Higgs unification \cite{Manton:1979kb,Fairlie:1979at,Fairlie:1979zy,Hosotani:1983vn,Hosotani:1983xw,Hosotani:1988bm} and Kaluza-Klein theory \cite{Kaluza:1921tu,Klein:1926tv} in the sense that different fields are unified into higher-dimensional fields. However, it has the distinctive feature that photons and gravitons are unified with composite particles, such as mesons and glueballs, rather than with elementary particles.
\begin{figure}[ht]
 \centering
 \includegraphics[keepaspectratio, scale=0.6]
    {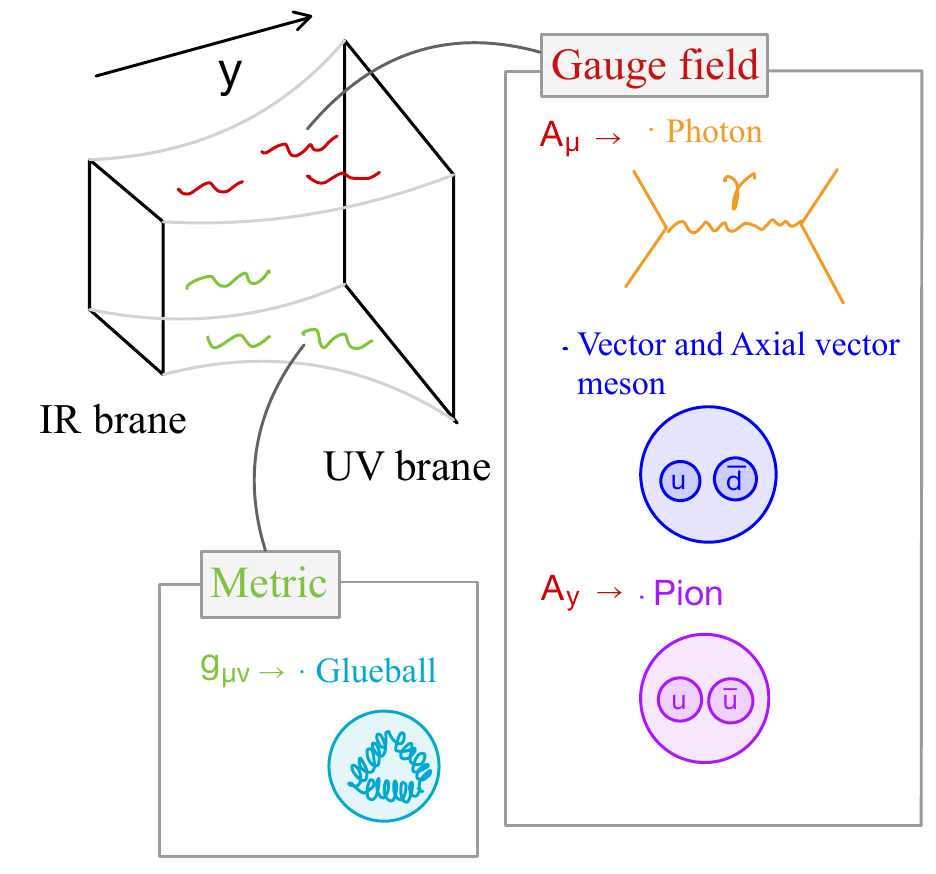}
 \caption{Unification of gauge fields and hadrons.}
 \label{Unification}
\end{figure}

The main aim of this paper is to investigate a holographic model of QCD incorporating dynamical photons and gravitons, and to understand the implications of the resulting unification. In particular, we would like to address the following questions: If photons and mesons, as well as gravitons and glueballs, are unified, why are gravitational and electromagnetic interactions much weaker than hadronic interactions? Can we explain why gravity is the weakest of these interactions? Is it possible to take a decoupling limit in which the gravitational and electromagnetic interactions vanish? If so, does this limit reproduce conventional holographic QCD without dynamical photons and gravitons?
We also consider the cases in which part of the gauge group $H$ is broken by spontaneous chiral symmetry breaking $G\rightarrow U(N_f)_V$. In this case, the components of the gauge field associated with the broken generators are expected to acquire masses as a result of the Higgs mechanism. In the decoupling limit, these massive gauge fields decouple, though they formally become massless, and the would-be Nambu-Goldstone (NG) modes absorbed in the massive gauge fields become genuine NG modes. We show how this is realized in the holographic description.

After verifying these properties, we investigate the structure of the interactions by analyzing the amplitudes for elastic $ee$, $\pi\pi$, and $e\pi$ scattering processes involving contributions from photon and vector meson exchange. We will write down the amplitudes in both 4 and 5-dimensional forms, and explicitly show that the electromagnetic and hadronic interactions are incorporated on an equal footing. Furthermore, in an attempt to demonstrate vector meson dominance, we construct an effective action that does not explicitly contain the photon field. We show how electromagnetic interaction is induced from this effective action and find a lot of non-trivial relations among electric charge and hadronic quantities.

\subsubsection*{The organization of the paper}

This paper is organized as follows.
In section \ref{model}, we introduce our model and explain the boundary conditions that make the $H$ gauge field dynamical. The analysis of the spectrum is given in section \ref{spec}, in which the decoupling limit and the Higgs mechanism are also discussed.
In section \ref{scattering}, we consider a few examples of the scattering amplitudes obtained by the exchange of the 5-dimensional gauge field. We decompose the amplitude into the contribution of a photon and a tower of vector mesons at the tree-level and see if it is consistent with a traditional approach to include the contribution of the photons and rho mesons using an effective action obtained by imposing hidden local symmetry. We also construct a 4-dimensional effective action that manifestly realizes vector meson dominance (VMD) in section \ref{VMD} and reconsider the scattering amplitudes. Comparing the results in this section and the previous one, a lot of non-trivial sum rules involving masses and couplings are found. Direct proofs of these sum rules are also given.
Section \ref{conclusion} is devoted to a summary and discussion.

\section{The Model}
\label{model}
In this paper, we consider a bottom-up holographic model that is supposed to describe 4-dimensional $SU(N_c)$ QCD with $N_f$ massless flavors coupled with dynamical gravity and the gauge field obtained by gauging the $H$ subgroup of the chiral symmetry $G=U(N_f)_L\times U(N_f)_R$. As in the standard AdS/CFT correspondence, the holographic description is expected to be a theory with gravity defined in a 5-dimensional curved spacetime in which the global symmetry $G$ in QCD is promoted to be a gauge symmetry. As a minimal set-up that realizes these properties, we consider pure gauge theory with gauge group $G$ coupled with Einstein gravity in 5 dimensions. The gravity sector is chosen to be the same as the Randall-Sundrum model \cite{Randall:1999ee,Randall:1999vf} with the TeV scale replaced with the QCD scale. In particular, the 5-dimensional spacetime is assumed to be AdS$_5$ with two boundaries (the end-of-the-world branes), which are called UV and IR branes. We assume that the radion is stabilized.
The gauge theory sector is almost the same as that of the bottom-up holographic model of QCD considered in \cite{Erlich:2005qh,DaRold:2005mxj,Hirn:2005nr,Panico:2007qd,Pomarol:2007kr}\footnote{See \cite{Cappiello:2026mzp} for a recent review of these models.}, except that the UV boundary conditions are modified so that we have additional 4-dimensional dynamical $H$ gauge field. For the case with $H=U(1)_{\rm EM}$, the gauge theory sector is the same as that of the model considered in \cite{DaRold:2005mxj}.\footnote{The inclusion of dynamical gauge fields in the dual field theory by modifying the UV boundary conditions has also been studied in \cite{Witten:2003ya,Marolf:2006nd}
and applied to other holographic settings, including holographic superconductivity and magnetohydrodynamics. See, e.g., \cite{Domenech:2010nf,Maeda:2010br,Silva:2011zzc,Gao:2012yw,Ahn:2022azl,Jeong:2023las,Ahn:2025ptl}.}
Of course, we do not claim that the model we consider is an exact holographic dual description of QCD coupled with gravity and $H$ gauge field, but consider it as a toy model that captures the features such as the hierarchy between the QCD scale and the Planck scale, the spontaneous chiral symmetry breaking in QCD, the existence of pion as Nambu-Goldstone (NG) boson, existence of the $H$ gauge particles and gravitons as well as massive mesons and glueballs, etc. These features are expected to be robust and do not depend much on the details of the model. 

The model considered in this paper is also very similar to phenomenological models beyond the Standard Model (BSM) with warped extra dimensions and bulk gauge fields such as~\cite{Davoudiasl:1999tf,Pomarol:1999ad,Gherghetta:2000qt,Pomarol:2000hp,Arkani-Hamed:2000ijo}.\footnote{
See also reviews \cite{Csaki:2004ay,Gherghetta:2006ha,Ponton:2012bi} and references therein.} The main difference is that our model is intended to describe QCD with dynamical gauge fields, such as the photon field, as well as gravity, and the energy scale of interest is around the QCD scale. In particular, the KK-modes are interpreted as mesons and glueballs, rather than the BSM particles.

\subsection{The action}

The action of the model is
\begin{align}
S&=S_{\rm EH}+S_{\rm brane}+S_{\rm YM}+S_{\rm CS}+S_{\rm matter}\ ,\nn\\
S_{\rm EH}&=\frac{1}{16\pi G_N^{(5)}}\intI{\yir}{\yuv} d^4 xdy\sqrt{-g}\,(R-2\Lambda)\ ,\nn\\
S_{\rm brane}&=\frac{1}{8\pi G_N^{(5)}}\intb{\yir}d^4 x\sqrt{-\gamma}\,(K-T_{\rm IR})
+\frac{1}{8\pi G_N^{(5)}}\intb{\yuv}d^4 x\sqrt{-\gamma}\,(K-T_{\rm UV})\ ,\nn\\
S_{\rm YM}&=-\frac{1}{4g_{(5)}^2}\intI{\yir}{\yuv} d^4xdy\sqrt{-g}\,g^{MM'}g^{NN'}\Tr
\left(F_{MN}F_{M'N'}\right)\ ,
\nn\\
S_{\rm CS}&=\frac{N_c}{24\pi^2}\intI{\yir}{\yuv} \left(\omega_5(A^{(L)})-\omega_5(A^{(R)})\right)\ ,
\label{action}
\end{align}
where $(x^M)=(x^\mu,y)$ ($M=0,1,2,3,y$; $\mu=0,1,2,3$; $y_{\rm IR}\le y\le y_{\rm UV}$) are the coordinates of the 5-dimensional spacetime with boundaries at $y=y_{\rm IR}$ and $y=y_{\rm UV}$.
$S_{\rm EH}$ is the Einstein-Hilbert action with the 5-dimensional Newton's constant $G_N^{(5)}$ and cosmological constant $\Lambda$. Here, $R$ is the Ricci scalar defined by the 5-dimensional metric $g_{MN}$ and $g:=\det g_{MN}$ denotes its determinant. $S_{\rm brane}$ is the brane action, where $\gamma$, $K$ and $T_{\rm UV/IR}$ are the determinant of the induced metric $\gamma_{\mu\nu}$, the trace of the extrinsic curvature $K_{\mu\nu}$ and the tension of the UV/IR branes at $y=y_{\rm UV/IR}$, respectively. The term with $K$ in $S_{\rm brane}$ is the Gibbons-Hawking-York term that is needed to make the variational principle well-defined in the spacetime with boundaries. $S_{\rm YM}$ is the 5-dimensional Yang-Mills (YM) action for the $G=U(N_f)_L\times U(N_f)_R$ gauge field $A_M$ in the bulk, which corresponds to pion and vector (axial-vector) mesons in 4 dimensions, with the field strength $F_{MN}:=\p_M A_N-\p_N A_M-i[A_M,A_N]$ and $g_{(5)}$ is the gauge coupling. $S_{\rm CS}$ is the Chern-Simons term needed to reproduce the chiral anomaly in QCD \cite{Sakai:2004cn}. $A^{(L)}$ and $A^{(R)}$ are the gauge fields associated with $U(N_f)_L$ and $U(N_f)_R$, respectively, and $\omega_5(A)$ is the Chern-Simons 5-form.
$S_{\rm matter}$ is the action for other matter fields such as leptons and Higgs fields. (We consider the electron field (\ref{Smatter}) in section \ref{scattering}.)

Following \cite{Randall:1999ee,Randall:1999vf}, we assume that the cosmological constant $\Lambda$ is negative and the brane tensions are fine-tuned to be 
\be
T_{\rm IR}=-\frac{3}{L}\ ,\qquad T_{\rm UV}=\frac{3}{L}\ ,
\label{tension}
\ee
where $L$ is the parameter related to the cosmological constant as
\footnote{For the case with $(d+1)$-dimensional bulk, the brane tension (\ref{tension}) and cosmological constant (\ref{cosmo}) become
\be
T_{\rm IR}=-\frac{d-1}{L}\ ,~~~
T_{\rm UV}=\frac{d-1}{L}\ ,~~~
\Lambda=-\frac{d(d-1)}{2L^2}\ ,
\ee
respectively.}
\be
\Lambda=-\frac{6}{L^2}\ .
\label{cosmo}
\ee
As shown in \cite{Randall:1999ee}, this model admits the AdS$_5$ background 
restricted to an interval $y_{\rm IR}\le y\le y_{\rm UV}$ with metric
\be
ds^2=g_{MN}^{\rm b.g.}dx^Mdx^N=dy^2+e^{2\omega(y)}\eta_{\mu\nu}dx^\mu dx^\nu\ ,\label{eq: AdS metric}
\ee
where $\eta_{\mu\nu}$ ($\mu,\nu=0,\cdots,3$) is the 4-dimensional Minkowski metric and
\be
\omega(y)=\frac{y}{L}\ .
\ee

\begin{figure}[ht]
 \centering
 \includegraphics[keepaspectratio, scale=0.65]
      {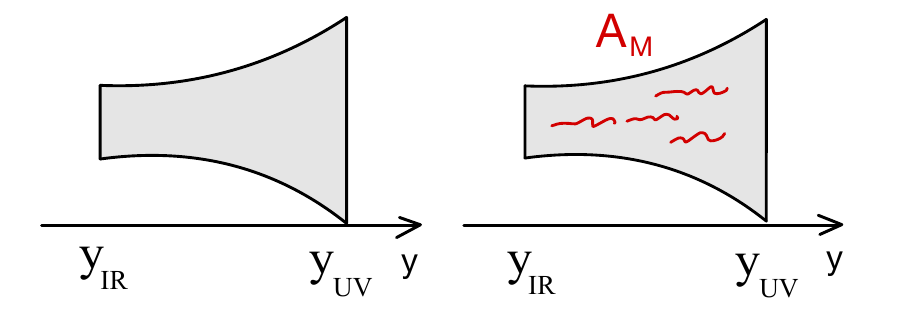}
 \captionsetup{width=0.8\textwidth}
 \caption{A schematic figure of our set-up. The left panel shows the Randall-Sundrum model with two boundaries at $y=y_{\rm IR}$ and $y=y_{\rm UV}$. The gray region represents AdS$_5$ with the warp factor $e^{2\omega(y)}$ monotonically increasing with respect to $y$.
 In our set-up (right panel), we additionally introduce the 5-dimensional bulk gauge field $A_M$.}
 \label{setup}
\end{figure}

In this background, the 5-dimensional YM action $S_{\rm YM}^0:=S_{\rm YM}|_{g_{MN}=g_{MN}^{\rm b.g.}}$ is written as
\be
S_{\rm YM}^0=-\frac{1}{2g_{(5)}^2}
\intI{\yir}{\yuv}d^4xdy\Tr\left(
\frac{1}{2}h(y)F_{\mu\nu}F^{\mu\nu}+
k(y)F_{\mu y}F^{\mu}_{~y}
\right)\ ,
\label{YM2}
\ee
where\footnote{For AdS$_{d+1}$, they are $h(y)=e^{(d-4)\omega(y)}$ and $k(y)=e^{(d-2)\omega(y)}$.}
\be
h(y)=1\ ,~~~k(y)=e^{2\omega(y)}\ .
\label{hk}
\ee
Here, the 4-dimensional Lorentz indices are raised/lowered by contracting with the 4-dimensional Minkowski metric.
In what follows, for later convenience, we consider
the YM action (\ref{YM2}) without specifying the explicit form of the functions $h(y)$ and $k(y)$ unless otherwise stated.

In this paper, we represent an element of $G$ by a block diagonal $2N_f\times 2N_f$ matrix ${\rm diag}(g_L,g_R)$ with $g_L\in U(N_f)_L$ and $g_R\in U(N_f)_R$. Then, the gauge field $A_M$ can be written as $A_M={\rm diag}(A_M^{(L)},A_M^{(R)})$, where $A_M^{(L)}$ and $A_M^{(R)}$ are the gauge fields associated with $U(N_f)_L$ and $U(N_f)_R$, respectively. They are decomposed as
$A_M^{(L)}=A_M^{(L)a}t^a$ and $A_M^{(R)}=A_M^{(R)a}t^a$ with
the $U(N_f)$ generators $t^a$ ($a=1,2,\cdots,N_f^2$) in the fundamental representation. Using these fields, the action (\ref{YM2}) can be written as
\be
S_{\rm YM}^0=-\frac{1}{2g_{(5)}^2}
\intI{\yir}{\yuv}d^4xdy
\tr\left(
\frac{1}{2}h(y)\left((F^{(L)}_{\mu\nu})^2+(F^{(R)}_{\mu\nu})^2\right)
+k(y)\left((F^{(L)}_{\mu y})^2+(F^{(R)}_{\mu y})^2\right)
\right)
\ ,
\label{FLFR}
\ee
where $F_{MN}^{(L/R)}$ is the field strength of $A_M^{(L/R)}$.
Here, `$\tr$' denotes the trace for $N_f\times N_f$ matrices, while `$\Tr$' in (\ref{action}) is the trace for $2N_f\times 2N_f$ matrices.

We also use the following notation:
\be
    A_M^{(\pm)}:=A_M^{(\pm)a}T_\pm^a\ ,
    \label{Apm}
\ee
where\footnote{We choose the normalization of the $U(N_f)$ generators $t^a$ such that $\tr(t^at^b)=\frac12\delta^{ab}$. Then, $T_\pm^a$ satisfy
$\Tr(T^a_\pm T^b_\pm)=\delta^{ab}$ and $\Tr(T^a_\pm T^b_\mp)=0$.}
\be
    A_M^{(\pm)a}:=\frac12(A_M^{(L)a}\pm A_M^{(R)a})\ ,~~~~
    T_\pm^{a}:={\rm diag}(t^a,\pm t^a)\ ,~~~~
(a=1,2,\cdots, N_f^2)\ .
\label{Tpm}
\ee
Here, $A_M^{(+)}$ and $A_M^{(-)}$ correspond to the vector and axial-vector components of the gauge field, respectively.\footnote{
The parity transformation $\vec x\rightarrow -\vec x$ involves the exchange of $A_M^{(L)}$ and $A_M^{(R)}$, which is needed for the invariance of the Chern-Simons term~\cite{Sakai:2004cn}.}
$A_M^{(+)}$ is the gauge field associated with the diagonal (vector-like) subgroup $U(N_f)_V\subset G$.
Note that the $G$ gauge field $A$\footnote{The gauge field $A$ without the spacetime index $M$ is understood as the one-form $A=A_Mdx^M$.} can be decomposed into the vector and axial-vector parts as
\be
A=A^{(+)}+A^{(-)}\ .
\ee
Then, the action (\ref{FLFR}) becomes
\be
S_{\rm YM}^0=-\frac{1}{2g_{(5)}^2}
\intI{\yir}{\yuv}d^4xdy
\Tr\left(
\frac{1}{2}h(y)\left((F^{(+)}_{\mu\nu})^2+(F^{(-)}_{\mu\nu})^2\right)
+k(y)\left((F^{(+)}_{\mu y})^2+(F^{(-)}_{\mu y})^2\right)
\right)
\label{F+F-}
\ee
with
\begin{align}
F_{MN}^{(+)}&:=\p_MA_N^{(+)}-\p_NA_M^{(+)}-i[A_M^{(+)},A_N^{(+)}]-i[A_M^{(-)},A_N^{(-)}]
\ ,
\\
F_{MN}^{(-)}&:=\p_MA_N^{(-)}-\p_NA_M^{(-)}-i[A_M^{(+)},A_N^{(-)}]-i[A_M^{(-)},A_N^{(+)}]
\ .
\end{align}

Note that this setup is related to the holographic models of QCD considered in \cite{Son:2003et,Sakai:2004cn}, in which the gauge group for the meson effective theory is $U(N_f)$, as follows.
Consider the case with $y_{\rm IR}=0$, and 
define a $U(N_f)$ gauge field $\cA_M(x^\mu,y)$ on a 5-dimensional spacetime with an extended interval $-y_{\rm UV}\leq y\leq y_{\rm UV}$ as
\be
\cA_\mu(x^\mu, y)=
\left\{
  \begin{array}{lc}
    A^{(L)}_\mu(x^\mu,-y) & (\mbox{for}~y<0)\ ,  \\
    A^{(R)}_\mu(x^\mu,y) & (\mbox{for}~y>0)\ ,
  \end{array}
\right.
~
\cA_y(x^\mu, y)=
\left\{
  \begin{array}{lc}
    -A^{(L)}_y(x^\mu,-y) & (\mbox{for}~y<0)\ ,  \\
    A^{(R)}_y(x^\mu,y) & (\mbox{for}~y>0)\ .
  \end{array}
\right.
\label{extended}
\ee
The functions $h(y)$ and $k(y)$ are also extended to the $y<0$ region by imposing $h(-y)=h(y)$ and $k(-y)=k(y)$, and here we assume that they are smooth at $y=0$.\footnote{The assumption of smoothness at $y=0$ is imposed only in this paragraph to discuss the relation to the setup in \cite{Sakai:2004cn,Son:2003et}. } 
The continuity of the gauge field $\cA_M$ and its derivative at $y=0$ requires the boundary condition:
\begin{align}
&A^{(L)}_\mu|_{y=0}=A^{(R)}_\mu|_{y=0}\ ,~~
A^{(L)}_y|_{y=0}=-A^{(R)}_y|_{y=0}\ ,\nn\\
&\p_yA^{(L)}_\mu|_{y=0}=-\p_yA^{(R)}_\mu|_{y=0}\ ,~~
\p_yA^{(L)}_y|_{y=0}=\p_yA^{(R)}_y|_{y=0}\ .
\label{IRbc0}
\end{align}
In fact, this is the boundary condition we impose at $y=y_{\rm IR}$ as we will shortly discuss in section \ref{bdrycond}.
Then, the action (\ref{YM2}) is written as
\be
S_{\rm YM}^0=-\frac{1}{2g_{(5)}^2}\intI{-\yuv}{\yuv}d^4xdy\tr\left(
\frac{1}{2}h(y)\cF_{\mu\nu}\cF^{\mu\nu}+
k(y)\cF_{\mu y}\cF^{\mu}_{~y}
\right)\ ,
\label{YM3}
\ee
which gives the meson effective action considered in \cite{Son:2003et,Sakai:2004cn} by choosing $h(y)$ and $k(y)$ appropriately.

Later, we will also use a coordinate
\be
\eta:= Le^{-y/L}
\ee
with which the background metric (\ref{eq: AdS metric}) becomes
\be
ds^2=\frac{L^2}{\eta^2}\left(
\eta_{\mu\nu}dx^\mu dx^\nu+d\eta^2
\right)\ ,
\label{metric_eta}
\ee
and the action (\ref{YM2}) is given by replacing $y$ with $\eta$ and setting
$h(\eta)=k(\eta)=L/\eta$.

Another useful coordinate is
\be
z:=\frac{L}{2}
\left(e^{-2\frac{y_{\rm IR}}{L}}-
e^{-2\frac{y}{L}}\right)\ ,
\label{z}
\ee
which implies
\be
ds^2=b(z)\eta_{\mu\nu}dx^\mu dx^\nu
+b(z)^2dz^2
\ee
with
\be
b(z)=\frac{L}{Le^{-2\omega(y_{\rm IR})}-2z}=e^{2\omega(y)}=e^{2\frac{y}{L}}\ .
\ee
Then, the functions $h(z)$ and $k(z)$ in the action (\ref{YM2}) written with this coordinate $z$ are $h(z)=b(z)$ and $k(z)=1$.

\subsection{Boundary Conditions}
\label{bdrycond}

Let us next consider the boundary conditions for the gauge fields and the metric. In general, the boundary conditions are chosen so that the variational principle for the action is well-defined. More explicitly, we demand that the variation of the action vanishes for all the field configurations satisfying the equations of motion and the boundary conditions. In particular, the bulk and boundary terms of the variation of the action imply the equations of motion and the boundary conditions, respectively.

\subsubsection{Gauge fields}
\label{gaugeBC}

Here, we set $g_{MN}=g_{MN}^{\rm b.g.}$ and $S_{\rm CS}=S_{\rm matter}=0$\footnote{For the discussion of the spectrum in section \ref{spec}, the interaction terms can be neglected, and neither $S_{\rm CS}$ nor $S_{\rm matter}$ affects the analysis. In sections \ref{scattering} and \ref{VMD}, the interaction due to $S_{\rm CS}$ will not be considered, and $S_{\rm matter}$ will be taken into account perturbatively.} for simplicity, and follow the discussion in \cite{Panico:2007qd} to fix our boundary conditions for the gauge fields.
By taking the variation of the action (\ref{YM2}), we obtain\footnote{
See, e.g., \cite{Csaki:2003dt,Sakai:2006qi} for the discussion including the gauge fixing terms.} 
\begin{align}
    \delta S=&-\frac{1}{g_{(5)}^2}\int d^4x dy \Tr\big(\delta A^\mu(
    h(y)D^\nu F_{\mu\nu} + D_y(k(y)F_{\mu y}))
    -\delta A_y(k(y)D^\nu F_{\nu y})\big)\nn\\
    &+\frac{1}{g_{(5)}^2}\int d^4x \Big{[}
    \Tr\big(\delta A^\mu k(y)F_{\mu y}\big)\Big{]}^{y=y_{\rm UV}}_{y=y_{\rm IR}}\ ,
    \label{variation}
\end{align}
where $D_M$ is the covariant derivative ($D_M F_{PQ}=\p_M F_{PQ}-i[A_M,F_{PQ}]$).

The first line of (\ref{variation}) gives the equations of motion
\begin{align}
    h(y)D^\nu F_{\mu\nu} + D_y(k(y)F_{\mu y})=0\ ,~~
    D^\nu F_{\nu y}=0\ .
    \label{bulkEOM}
\end{align} 
The boundary conditions are chosen so that the second line of (\ref{variation}) vanishes.
One way to satisfy this condition is to impose either
\begin{align}
    \delta A_\mu^a=0~~(\mbox{Dirichlet})
    ~~~\mbox{or}~~~F_{\mu y}^a=0~~(\mbox{Neumann})\ ,~~~(\mu=0,\dots,3)
    \label{bc}
\end{align}
for each $a=1,2,\cdots,\dim G(=2N_f^2)$
at the boundaries $y=y_{\rm UV}$ and $y=y_{\rm IR}$.
Here, we have chosen a set of generators
$\{T^a\}$ ($a=1,2,\cdots,\dim G$) of the gauge group $G$, satisfying $\Tr(T^aT^b)=\delta^{ab}$, and $A_M^a$ denotes the coefficient of $T^a$ in the expansion $A_M=A_M^aT^a$.
The former condition in (\ref{bc})
is called the Dirichlet boundary condition, which requires
the gauge field $A^a_\mu$ to take a fixed value at the boundary, and the latter is called the Neumann boundary condition.

The boundary conditions we choose are as follows.
At the IR boundary ($y=y_{\rm IR}$),
following \cite{Hirn:2005nr}, we impose the Neumann boundary condition for the components corresponding to the diagonal (vector-like) $U(N_f)$ subgroup of $G$, denoted as $U(N_f)_V$ and the Dirichlet boundary condition for the other components. More explicitly, the IR boundary condition is written as
\be
F_{\mu y}^{(+)}|_{y=y_{\rm IR}}=0\ ,~~
A_\mu^{(-)}|_{y=y_{\rm IR}}=0\ .
\label{IRbc}
\ee
Note that the boundary condition (\ref{IRbc0}) implies (\ref{IRbc}).
It has been shown that this boundary condition is consistent with the spontaneous chiral symmetry breaking $G\rightarrow U(N_f)_V$ in QCD.\footnote{The axial $U(1)_A$ subgroup of $G$ is anomalous and the NG mode associated with $U(1)_A$ is massive. Although the effect of this $U(1)_A$ anomaly can be taken into account in the holographic description (See section 5.8 of \cite{Sakai:2004cn}.), we neglect this effect in this paper, because it does not affect our main conclusion and is suppressed in the large $N_c$ limit.} (See, e.g. \cite{Son:2003et,Sakai:2004cn,Sakai:2005yt,Hirn:2005nr} and also section \ref{case1}.)
Because the symmetry breaking is due to the boundary condition, one might think that this is an explicit symmetry breaking. However, as we will discuss in section \ref{spec}, we find the NG modes (or, would-be NG modes, depending on the UV boundary condition) associated with the chiral symmetry breaking, and hence it is interpreted as the spontaneous symmetry breaking. See section \ref{spontaneous-explicit} for further discussion.

The UV boundary conditions imposed at $y=y_{\rm UV}$ depend on the choice of the dynamical gauge field one wants to include in the model.
In the standard AdS/CFT dictionary, the UV boundary condition of the bulk gauge field is chosen to be Dirichlet boundary condition, and its fixed boundary value is interpreted as the external gauge field that acts as a non-dynamical source for the current operator associated with a global symmetry of the boundary CFT.
If one wants to make the gauge field associated to a subgroup $H$ of $G$ dynamical, the UV boundary condition for the $H$ gauge field should be changed to the Neumann boundary condition so that the boundary value of the $H$ gauge field can fluctuate. 
More precisely, we first choose the generators of $G$ as $\{T^a\}=\{T_H^\alpha,T_{G/H}^i\}$
where $T_H^\alpha$ ($\alpha=1,\cdots,\dim H$) are the generators of $H$ and $T_{G/H}^i$ ($i=1,\cdots,\dim G/H$) are the rest of the generators of $G$ satisfying $\Tr(T_H^\alpha T_{G/H}^i)=0$ (for $\forall\alpha,i$), and decompose the gauge field $A$ as
\be
A=A^aT^a=A^H+A^{G/H}\ ,
\label{AHAGH}
\ee
where $A^H:=A^\alpha T_H^\alpha$ and $A^{G/H}:=A^iT_{G/H}^i$. Then, the UV boundary condition is given by
\be
F_{\mu y}^H|_{y=y_{\rm UV}}=0\ ,~~~
A_\mu^{G/H}|_{y=y_{\rm UV}}=0\ ,
\ee
where $F^H_{MN}$ denotes the field strength for the $H$ gauge field $A^H_M$.

\begin{figure}[t]
 \centering
 \includegraphics[keepaspectratio, scale=0.5]
      {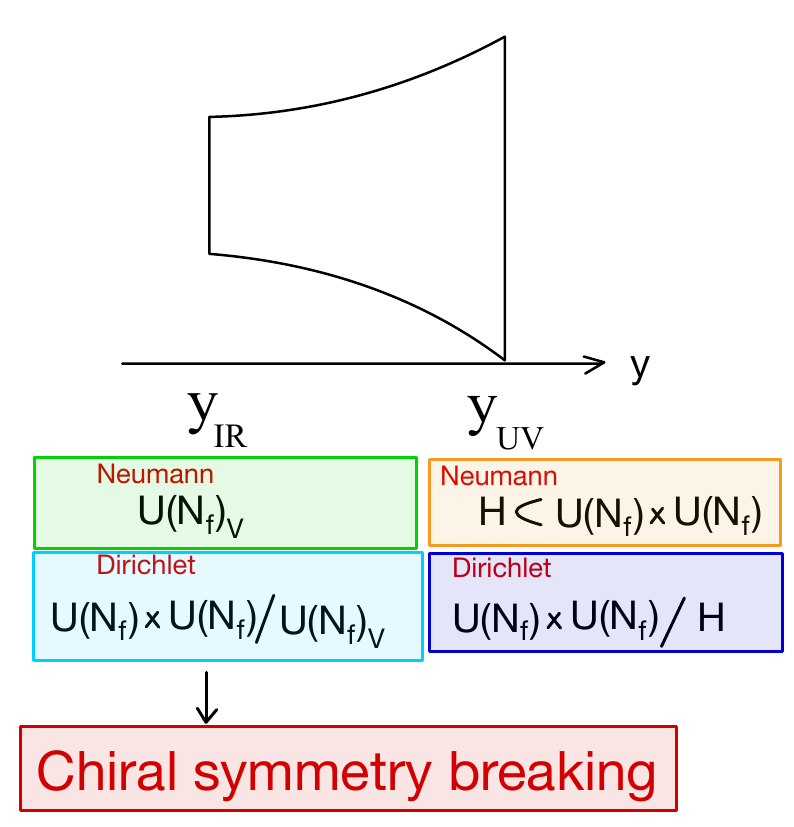}
 \caption{Boundary conditions for the gauge field.}
 \label{fig:bc}
\end{figure}

In section \ref{spec}, we analyze the spectrum of the 4-dimensional fields obtained from the 5-dimensional gauge field. For this purpose, it is convenient to choose a gauge such that
\be
h(y)\p_\mu A^\mu+\p_y(k(y)A_y)=0\ .
\label{gauge}
\ee
In this gauge, the linearized EOM, obtained by neglecting the interaction terms in (\ref{bulkEOM}), become
\begin{align}
&\Box A_\mu+h(y)^{-1}\p_y(k(y)\p_y A_\mu)=0\ ,
\label{eom:Amu}\\
&\Box A_y+\p_y(h(y)^{-1}\p_y(k(y)A_y))=0\ ,
\label{eom:Ay}
\end{align}
where $\Box=\eta^{\mu\nu}\p_\mu\p_\nu$.
Possible boundary conditions compatible with 
the boundary conditions (\ref{bc}) and the gauge choice (\ref{gauge}) are
\begin{align}
    &A_\mu^a=0\ ,~~\p_y(k(y)A_y^a)=0~~~\mbox{(Dirichlet)}\ ,
    \label{bc:D}\\
\mbox{or}~~~~    &\p_yA_\mu^a=0\ ,~~A^a_y=0~~~\mbox{(Neumann)}\ .
    \label{bc:N}
\end{align}
It is easy to check that the IR boundary condition considered in (\ref{IRbc0}) is of this form. (Note that $k'(y)|_{y=0}=0$ is assumed in (\ref{IRbc0}).)

To summarize, the boundary conditions we impose at $y=y_{\rm IR}$ and $y=y_{\rm UV}$ are as depicted in figure \ref{fig:bc} and listed in table \ref{table:bc},
\begin{table}[htbp]
  \centering
  \begin{tabular}{|c|c|c|}
  \hline
    & $A^{(+)}$ & $A^{(-)}$ \\ \hline
    $\yir$ & N & D\\ \hline
  \end{tabular}
  ~~~~
  \begin{tabular}{|c|c|c|}
  \hline
    & $A^{H}$ & $A^{G/H}$ \\ \hline
    $\yuv$ & N & D\\ \hline
  \end{tabular}
  \captionsetup{width=0.8\textwidth}
  \caption{The boundary conditions at $y=\yir$ and $y=\yuv$. ``N'' and ``D'' stand for Neumann and Dirichlet boundary conditions, respectively.}
  \label{table:bc}
\end{table}
which are written explicitly as
\begin{align}
    &\p_yA_\mu^{(+)}|_{y=y_{\rm IR}}=0\ ,~~A^{(+)}_y|_{y=y_{\rm IR}}=0\ ,~~
    A_\mu^{(-)}|_{y=y_{\rm IR}}=0\ ,~~\p_y\left(k(y)A_y^{(-)}\right)|_{y=y_{\rm IR}}=0\ ,\\
    &\p_yA_\mu^{H}|_{y=y_{\rm UV}}=0\ ,~~A^{H}_y|_{y=y_{\rm UV}}=0\ ,~~
    A_\mu^{G/H}|_{y=y_{\rm UV}}=0\ ,~~\p_y\left(k(y)A_y^{G/H}\right)|_{y=y_{\rm UV}}=0\ .
\end{align}

\subsubsection{Metric field and perturbation}

The variation of the action with respect to the metric gives
\begin{align}
    0 = &-\int d^4 xdy\sqrt{-g}\left(R_{MN} - \frac{R}{2}g_{MN} + \Lambda g_{MN}\right)\delta g^{MN}\nonumber\\
    &-\sum_{X=\mathrm{IR,UV}} \intb{y_{X}} d^4x\sqrt{-\gamma}\left(K_{\mu\nu} - K\gamma_{\mu\nu} + T_X \gamma_{\mu\nu}\right)\delta \gamma^{\mu\nu}\ ,
    \label{metricEOM}
\end{align}
where the vacuum expectation value of the energy-momentum tensor, except the contribution from the brane tension, is assumed to be zero.
The bulk part vanishes when the metric solves the vacuum Einstein equation as the background (\ref{eq: AdS metric}) does.
For the boundary part (second line of (\ref{metricEOM})) to vanish, we adopt the Neumann boundary condition both at IR and UV boundaries
$y=y_X$ ($X=\mbox{IR,UV}$):
\be
K_{\mu\nu}=(K-T_X)\gamma_{\mu\nu}\ ,
\label{eq: boundary EOM}
\ee
so that there is a 4-dimensional massless graviton in the spectrum.

The extrinsic curvature is obtained as just a derivative of the metric with respect to $y$ in the Gaussian normal coordinates, that is to say, for the metric of the form
\be
ds^2=dy^2+g_{\mu\nu}dx^\mu dx^\nu\ ,
\ee
the extrinsic curvatures at $y=\yir$ and $y=\yuv$ are given by
\be
K_{\mu\nu}=-\frac{1}{2}\p_y g_{\mu\nu}|_{y=\yir}\ ,~~~
K_{\mu\nu}=\frac{1}{2}\p_y g_{\mu\nu}|_{y=\yuv}\ ,
\ee
respectively. (Note that the sign difference is due to the orientation of the normal vector.)
For the AdS$_5$ metric (\ref{eq: AdS metric}), we obtain
\be
K_{\mu\nu}=
-\frac{1}{L}e^{\frac{2\yir}{L}}\eta_{\mu\nu}\ ,~~~
K_{\mu\nu}=
\frac{1}{L}e^{\frac{2\yuv}{L}}\eta_{\mu\nu}\ ,
\ee
at $y=\yir$ and $y=\yuv$, respectively.
Plugging these into \eqref{eq: boundary EOM}, the tensions of the IR and UV branes are fixed as in (\ref{tension}).

Among the fluctuations of the metric, we are mostly interested in the components corresponding to spin-2 particles interpreted as the graviton and glueballs in 4 dimensions, which are included in the metric as
\begin{align}
    ds^2 = dy^2 + e^{2\omega(y)}(\eta_{\mu\nu} + \chi_{\mu\nu}(x^\mu,y))dx^\mu dx^\nu\ ,
    \label{eq: metric perturbation}
\end{align}
with the gauge conditions
\be
    \eta^{\mu\nu}\chi_{\mu\nu} = 0\ ,\quad
    \partial_\mu \chi^{\mu\nu} = 0\ .
    \label{graviton_gauge}
\ee
Here we raise and lower the 4-dimensional indices $\mu,\nu$ by $\eta_{\mu\nu}$ and $\eta^{\mu\nu}$.
Then, the linearized Einstein equation becomes\footnote{For the case of AdS$_{d+1}$, this equation becomes
\be
    \Box\chi_{\mu\nu}
    +e^{-(d-2)y/L}\p_y\left(e^{dy/L}\p_y\chi_{\mu\nu}\right) = 0\ .
    \label{eq: gravity eigen ddim}
\ee
}
\begin{align}
    \Box\chi_{\mu\nu}
    +e^{-2y/L}\p_y\left(e^{4y/L}\p_y\chi_{\mu\nu}\right) = 0\ ,
    \label{eq: gravity eigen}
\end{align}
and the boundary condition (\ref{eq: boundary EOM}) implies
\begin{align}
    \p_y\chi_{\mu\nu} = 0\qquad
    (\mbox{at}~ y = \yuv,\yir)\ .
    \label{eq: gravity boundary condition}
\end{align}

\section{Spectrum, symmetry breaking and decoupling limit}
\label{spec}

In this section, we investigate the spectrum of some typical explicit examples of the holographic model of 4-dimensional QCD coupled with $H$ gauge field described in section \ref{model}, where $H$ is a subgroup of the chiral symmetry $G=U(N_f)_L\times U(N_f)_R$ of massless QCD.

First, we discuss mode expansions of the gauge field and derive the eigenvalue equations that determine the mass eigenvalues of the corresponding 4-dimensional fields.
Then, we examine the existence of massless modes and discuss their possible interpretations. We also study the hierarchy of the mass scales, such as Planck scale, QCD scale and the scale of the symmetry breaking, that appear in the 4-dimensional effective action. In particular, we investigate the behavior of these mass scales and the coupling constants in the $\yuv\ra\infty$ limit, in which gravity and the $H$ gauge field are decoupled from QCD physics.

Although we are mainly interested in physics in 4-dimensional spacetime (with 5-dimensional bulk), we consider general $d$ dimensions in order to identify the features that are special to $d=4$.

\subsection{Mode expansions and the zero modes}
\label{modeexp-zeromode}

\subsubsection{\texorpdfstring{$H\subset U(N_f)_V\subset G=U(N_f)_L\times U(N_f)_R$}{H subset U(Nf)V subset G=U(Nf)L x U(Nf)R}}
\label{case1}

In this subsection, we consider the case in which the gauged subgroup $H$ (see section \ref{bdrycond}) is a subgroup of $U(N_f)_V$. An important example of this kind is the case with $H=U(1)_{\rm EM}$, where $U(1)_{\rm EM}$ is the $U(1)$ subgroup of $G$ associated with the electromagnetic gauge field, which will be analyzed in more detail in section \ref{scattering}. As discussed in section \ref{bdrycond}, $A^{(-)}$ and $A^{(+)}$ defined in (\ref{Apm}) obey the Dirichlet and Neumann boundary conditions at the IR boundary, respectively. To see the UV boundary conditions, note that the generators of $U(N_f)_V$ can be chosen as $\{T^\alpha_H,T^i_{U/H}\}$ where $T^\alpha_H$ ($\alpha=1,\cdots,\dim H$) are the generators of $H$ and $T^i_{U/H}$ ($i=1,\cdots,\dim U(N_f)_V/H$) are the generators of $U(N_f)_V$ orthogonal to $\{T_H^\alpha\}$. Then, $A^{(+)}$ can be decomposed into two parts $A^{(+)}_H$ and $A^{(+)}_{U/H}$ as
\be
A^{(+)}=A^{(+)}_{H}+A^{(+)}_{U/H}
=A^{(+)\alpha}_{H}T^\alpha_H+A^{(+)\,i}_{U/H}T^i_{U/H}\ .
\label{A+}
\ee
It is easy to see that $A^H$ and $A^{G/H}$ defined in (\ref{AHAGH}) correspond to $A^H=A^{(+)}_H$, and $A^{G/H}=A^{(+)}_{U/H}+A^{(-)}$ in this case. According to the discussion in section \ref{bdrycond} (see table \ref{table:bc}), the boundary conditions we impose are as summarized in table \ref{table:bc_case1}.
\begin{table}[htbp]
  \centering
  \begin{tabular}{|l|c|c|c|}
  \hline
    & $A^{(+)}_H$ & $A^{(+)}_{U/H}$ & $A^{(-)}$ \\ \hline
    $\yir$ & N &N& D\\
    $\yuv$ & N& D& D\\  \hline
  \end{tabular}
  \captionsetup{width=0.8\textwidth}
  \caption{The boundary conditions for the case with $H\subset U(N_f)_V$. }
  \label{table:bc_case1}
\end{table}
Therefore, we have three options for the boundary conditions, denoted as NN, ND and DD, where, for example, ND represents that the boundary conditions at $y=\yir$ and $y=\yuv$ are the Neumann and Dirichlet, respectively. For completeness, we also include the case with the DN boundary condition in the discussion below.

Now, let $A^\Gamma$ be the component of the gauge field satisfying the boundary condition labeled by $\Gamma={\rm NN,ND,DN,DD}$. ({\it i.e.} $A^{\rm NN}=A^{(+)}_H$, $A^{\rm ND}=A^{(+)}_{U/H}$, $A^{\rm DD}=A^{(-)}$)
It can be expanded as
\begin{align}
    A_\mu^{\Gamma}(x^\mu,y)=\sum_n B_\mu^{\Gamma n}(x^\mu)\psi^\Gamma_n(y)\ ,\qquad
    A_y^{\Gamma}(x^\mu,y)=\sum_n\varphi^{\Gamma n}(x^\mu)\phi_n^{\Gamma}(y)\ ,
    \label{mode exp}
\end{align}
where $\{\psi_n^\Gamma\}$ and $\{\phi_n^\Gamma\}$ are complete sets of functions of $y$ consistent with the boundary condition $\Gamma$. In our notation, $n$ takes values in either $\mathbf{Z}_{\ge 0}$ or $\mathbf{Z}_{\ge 1}$.\footnote{$\mathbf{Z}_{\ge a}:=\{n\in\mathbf{Z}\,|\,n\ge a\}$.} $n=0$ is used for the modes corresponding to the massless field, which will be referred to as zero modes, or nearly massless modes (see section \ref{meson_mass}), if such modes exist. (See below for more details.)
$B_\mu^{\Gamma n}(x^\mu)$ and $\varphi^{\Gamma n}(x^\mu)$ are $d$-dimensional fields, which are interpreted as photon, pion, $\rho$-meson, $a_1$-meson etc., depending on their properties as we will discuss shortly. For notational simplicity, we often suppress the superscript $\Gamma$ in the following.

It is convenient to choose the complete sets $\{\psi_n\}$ and $\{\phi_n\}$ such that 
the linearized EOM (\ref{eom:Amu}) and (\ref{eom:Ay})
in the gauge with (\ref{gauge}) reduce to the free Klein-Gordon equations for $B_\mu^n(x^\mu)$ and $\varphi^n(x^\mu)$, which is achieved if $\psi_n$ and $\phi_n$ satisfy the eigenvalue equations:
\be
-h(y)^{-1}\p_y(k(y)\p_y\psi_n)=m_n^2\psi_n\ ,~~~
-\p_y(h(y)^{-1}\p_y(k(y)\phi_n))=m_n^2\phi_n
\label{eigeneq}
\ee
with eigenvalue $m_n^2$ interpreted as the mass-squared for the fields $B_\mu^n$ and $\varphi^n$.\footnote{These eigenvalue equations can be written in Schr\"odinger form. See Appendix \ref{Schrodinger}.} It can be shown that for non-zero modes with $m_n^2\ne 0$, the eigenvalues of the two eigenvalue equations in (\ref{eigeneq}) are the same. In fact, there is a one-to-one correspondence between $\{\psi_n\}$ and $\{\phi_n\}$ given by
\be
\phi_n(y)=m_n^{-1}\p_y\psi_n(y)\ ,~~~
\psi_n(y)= -m_n^{-1}h(y)^{-1}\p_y (k(y)\phi_n(y))\ .
\label{phi_psi}
\ee
for the non-zero modes.\footnote{As pointed out in \cite{Lim:2005rc,Lim:2008hi,Ohya:2010wf,Sakamoto:2012ew}, this structure has a beautiful interpretation in terms of supersymmetric quantum mechanics (SUSY QM). The difference between the number of zero modes
for $\{\psi_n\}$ and $\{\phi_n\}$, which corresponds to the difference between the number of massless vector (photon) fields and the number of massless scalar (pion) fields, is interpreted as the Witten index \cite{Witten:1982df} for the corresponding SUSY QM.}
In order to satisfy the boundary conditions (\ref{bc:D}) and (\ref{bc:N}), we impose the boundary conditions for $\psi_n$ and $\phi_n$ such that
\begin{align}
    &\psi_n(y)=0\ ,~~\p_y(k(y)\phi_n(y))=0~~~\mbox{(Dirichlet)}\ ,
    \label{bc:D2}\\
    &\p_y\psi_n(y)=0\ ,~~\phi_n(y)=0~~~\mbox{(Neumann)}
    \label{bc:N2}
\end{align}
at the boundaries. The relations (\ref{phi_psi}) are consistent with these boundary conditions.
Using the explicit form (\ref{hk}) of the functions $h(y)$ and $k(y)$, the eigenvalue equations (\ref{eigeneq}) can be solved explicitly. The general solutions are obtained as linear combinations of Bessel functions, as we will discuss in section \ref{meson_mass}. (See also Appendix \ref{explicit}.)

The zero modes are the eigenfunctions $\psi_0(y)$ and $\phi_0(y)$ satisfying (\ref{eigeneq}) with $m_0=0$, respectively. One can easily check that in the NN and DD sectors,
\begin{align}
\psi_0(y)&=c'~~~(\mbox{NN sector})\ ,
\label{psi0}
\\
\phi_0(y)&=\frac{c}{k(y)}~~~(\mbox{DD sector})\ ,
\label{phi0}
\end{align}
where $c,c'$ are normalization constants, are zero modes compatible with the boundary conditions  (\ref{bc:N}) and (\ref{bc:D}), respectively,
while there is no zero mode in the ND and DN sector.

Inserting the mode expansions (\ref{mode exp}) into the equations of motion (\ref{eom:Amu})--(\ref{eom:Ay}) and using (\ref{eigeneq}), we obtain
\be
\Box B^n_\mu-m_n^2 B^n_\mu=0\ ,~~~
\Box \varphi^n-m_n^2 \varphi^n=0\ ,
\ee
and the gauge condition (\ref{gauge}) implies
\be
\p^\mu B^n_\mu=m_n\varphi^n
\label{wouldbeNG}
\ee
for the non-zero modes, where we have used the relation (\ref{phi_psi}).
Therefore, we obtain $d$-dimensional massless vector and scalar fields in the NN and DD sectors ($A_H^{(+)}$ and $A^{(-)}$ in this case), respectively, together with an infinite tower of massive vector fields $B^n_\mu$ ($n\ne 0$).
The massless vector field $B_\mu^0$ obtained from the zero mode in $A_H^{(+)}$ corresponds to the gauge field associated with the $H$ gauge symmetry. In the case with $H=U(1)_{\rm EM}$, it is interpreted as the photon field. On the other hand, the massless scalar field $\varphi^0$ in $A^{(-)}$ is interpreted as the NG mode associated with the chiral symmetry breaking (pion field).\footnote{\label{foot_chargedpion}In QCD coupled to dynamical $H$ gauge field, the chiral symmetry $G$ is explicitly broken by the gauging of $H$. Consequently, the components of the pion field that are charged under $H$ gauge symmetry are pseudo NG modes that can acquire mass of order $\cO(e)$, where $e$ is the electric charge. In our model, such mass can be generated from loop corrections. We neglect this mass because it is suppressed by $N_c^{-1/2}$, given that the electric charge scales as $e=\cO(N_c^{-1/2})$, as shown in (\ref{Ndep}).} The massive modes are interpreted as the vector or axial-vector mesons. ($\rho$-meson, $a_1$-meson etc.) All these fields are unified in the $(d+1)$-dimensional gauge field $A$.

\subsubsection{\texorpdfstring{$H=H'\times H'\subset G=U(N_f)_L\times U(N_f)_R$}{H=H'x H' subset G=U(Nf)L x U(Nf)R}}
\label{case2}

As an example with $H\not\subset U(N_f)_V$, let us next consider the case with $H=H'\times H'$, where each $H'$ factor is a subgroup of $U(N_f)_L$ or $U(N_f)_R$.\footnote{\label{foot5}The Chern-Simons term in the action (\ref{action}) induces anomalous contribution at $y=y_{\rm UV}$ for the gauge transformation with respect to $H$, which corresponds to the chiral anomaly in QCD. We assume that this anomaly is canceled by the contribution from the matter sector.}
This case is particularly interesting to study how the Higgs mechanism is realized in this setup, since the gauge symmetry $H=H'\times H'$ is spontaneously broken to the diagonal subgroup $H'_V$ due to the spontaneous chiral symmetry breaking $G\rightarrow U(N_f)_V$ in QCD.

Following the discussion in section \ref{case1}, we decompose the gauge field as
\be
A^{(+)}=A_{H'}^{(+)}+A_{U/H'}^{(+)}\ ,~~~
A^{(-)}=A_{H'}^{(-)}+A_{U/H'}^{(-)}\ ,
\ee
where $A^{(\pm)}_{H'}$ and $A^{(\pm)}_{U/H'}$ are defined similarly to (\ref{A+}).
In this case, $A^H$ and $A^{G/H}$ in (\ref{AHAGH}) are given by $A^H=A_{H'}^{(+)}+A_{H'}^{(-)}$ and $A^{G/H}=A_{U/H'}^{(+)}+A_{U/H'}^{(-)}$ and the boundary conditions are as listed in table \ref{table:bc_case2}.
\begin{table}[htbp]
  \centering
  \begin{tabular}{|l|c|c|c|c|}
  \hline
    & $A_{H'}^{(+)}$ & $A_{U/H'}^{(+)}$ & $A_{H'}^{(-)}$ & $A_{U/H'}^{(-)}$ \\ \hline
    $\yir$ & N& N& D& D\\
    $\yuv$ & N& D& N& D\\  \hline
  \end{tabular}
  \captionsetup{width=0.8\textwidth}
  \caption{The boundary conditions for the case with $H=H'\times H'$. }
  \label{table:bc_case2}
\end{table}

As discussed in section \ref{case1}, $d$-dimensional massless vector and scalar fields are included as the zero modes of $A_{H'}^{(+)}$ (NN sector) and $A_{U/H'}^{(-)}$ (DD sector), respectively.
The massless vector field in $A^{(+)}_{H'}$ corresponds to the gauge field associated with the unbroken subgroup $H'_V$ of the gauge group $H$. The massless scalar field in $A^{(-)}_{U/H'}$ corresponds to the NG field associated with the chiral symmetry breaking $G\rightarrow U(N_f)_V$, excluding the components corresponding to the spontaneous breaking of the gauged part $H \rightarrow H'_V$.

It is possible to consider this system as that obtained from the system in section \ref{case1} with $H=H'_V$ by enhancing the gauge symmetry to $H=H'\times H'$.
In section \ref{case1}, we found an NG mode associated with the chiral symmetry breaking in $A^{(-)}$. When $H=H'\times H'$ is gauged, we expect that the modes associated with the broken part of the gauge symmetry $(H'\times H')/H'_V$ become would-be NG modes that are absorbed by the corresponding components of the gauge field to make them massive via the Higgs mechanism.
In fact, the components of the gauge field associated with broken gauge symmetry and the would-be NG modes are both contained in $A_{H'}^{(-)}$. (In the gauge with (\ref{gauge}), they are related by (\ref{wouldbeNG}).) Because $A_{H'}^{(-)}$ is in the DN sector and hence there is no zero-mode in it, they become massive as expected from the Higgs mechanism.

Similarly to the DN sector, the components of the ND sector field $A_{U/H'}^{(+)}$ also become massive due to the boundary conditions. Interestingly, although the mechanism to make the fields massive in the DN and ND sectors is the same in the 5-dimensional description, the interpretations in terms of the 4-dimensional QCD are very different.
For the ND sector, because there is no dynamical gauge field turned on and there is no component corresponding to the NG modes, the 4-dimensional fields obtained from the mode expansion of $A_{U/H'}^{(+)}$ are all interpreted as massive vector mesons in QCD.

As a consistency check, it is possible to show that the mass scale of the lightest modes of the DN and ND sectors is around the scale of the Higgs mechanism and the QCD scale, respectively, as we will discuss in sections \ref{meson_mass} and \ref{SSB}.

\subsubsection{\texorpdfstring{$H\subset U(N_f)_L\subset G=U(N_f)_L\times U(N_f)_R$}{H subset U(Nf)L subset G=U(Nf)L x U(Nf)R}}

Next we consider the case in which the gauged subgroup $H$ is included in $U(N_f)_L$.\footnote{Similar to the case considered in section \ref{case2}, we assume that the anomaly of $H$ gauge symmetry is canceled by additional matter sectors introduced at $y=\yuv$. See the footnote \ref{foot5} in section \ref{case2}.} This example shows how to introduce the $SU(2)_L$ gauge field corresponding to the weak interaction in the Standard Model.\footnote{In this paper, we do not try to incorporate the Higgs field in the Standard Model and hence $SU(2)_L$ is not broken by the condensation of the Higgs field, though it is broken at the QCD scale by the strong dynamics (the chiral symmetry breaking) in QCD.} For this case, we assume that the coordinate $y$ is chosen such that $y_{\rm IR}=0$ and $k'(y)|_{y=\yir}=0$. For example, the coordinate $z$ introduced in (\ref{z}) satisfies these conditions. Then, following the discussion given around (\ref{extended}), we introduce a $(d+1)$-dimensional $U(N_f)$ gauge field $\cA$ defined on the extended interval $-\yuv<y<\yuv$. The $U(N_f)$ gauge transformations restricted at $y=-\yuv$ and $y=\yuv$ correspond to $U(N_f)_L$ and $U(N_f)_R$ of the chiral symmetry $G=U(N_f)_L\times U(N_f)_R$, respectively.

In order to gauge the $H$ subgroup of $U(N_f)_L$, we decompose the $U(N_f)$ gauge field $\cA$ into $\cA_H$ and $\cA_{U/H}$:
\be
\cA=\cA_H+\cA_{U/H}
\ee
as is done for $A^{(+)}$ in (\ref{A+}) and set the boundary conditions at $y=\pm\yuv$ as in table \ref{table:bc_case3}.
\begin{table}[htbp]
  \centering
  \begin{tabular}{|l|c|c|}
  \hline
    & $\cA_{H}$ & $\cA_{U/H}$ \\ \hline
    $-\yuv$ & N& D\\
    $+\yuv$ & D& D\\  \hline
  \end{tabular}
  \captionsetup{width=0.8\textwidth}
  \caption{The boundary conditions for the case with $H\subset U(N_f)_L$. }
  \label{table:bc_case3}
\end{table}

Similarly to the previous case considered in section \ref{case2},
in terms of $d$-dimensional QCD coupled with $H$ gauge field,
we expect that the $H$ gauge field becomes massive because the $H$ gauge symmetry is spontaneously broken by the chiral symmetry breaking in QCD. This is nicely reproduced in our setup. The $H$ gauge field as well as the would-be NG modes are included as one of the modes in $\cA_H$ and because it obeys the ND-type boundary condition, there is no massless mode in it.
On the other hand, $\cA_{U/H}$ contains a zero mode corresponding to the $d$-dimensional massless scalar field. This is interpreted as the NG mode associated with the chiral symmetry breaking excluding the components corresponding to the would-be NG mode absorbed by the $H$ gauge field.

\subsubsection{The gravitons and glueballs}

In this subsection, we assume $d\ge 3$ so that there are propagating massless graviton degrees of freedom in $(d+1)$-dimensions.
For the fluctuations $\chi_{\mu\nu}$ of the metric in (\ref{eq: metric perturbation}), the mode expansion is given as
\be
\chi_{\mu\nu}(x^\mu, y)=\sum_n h_{\mu\nu}^n(x^\mu)\Psi_n(y)\ ,
\label{chi_expansion}
\ee
where $\Psi_n(y)$ ($n=0,1,2,\cdots$) are eigenfunctions of the following eigenvalue equation with eigenvalues $M_n^2$:\footnote{See Appendix \ref{Schrodinger} for the Schr\"odinger form of this eigenvalue equation.}
\be
-e^{-(d-2)y/L}\p_y\left(e^{d y/L}\p_y\Psi_n\right)
= M_n^2 \Psi_n\ .
\label{eigeneq_gravity}
\ee
Then, the EOM (\ref{eq: gravity eigen ddim}) implies
\be
\Box h_{\mu\nu}^n-M_n^2 h_{\mu\nu}^n=0\ ,
\ee
and hence $h^n_{\mu\nu}$ corresponds to spin-2 particles of mass $M_n$ in $d$ dimensions.

In order to be consistent with the boundary condition (\ref{eq: gravity boundary condition}), we impose
the Neumann boundary conditions for the mode function
\be
\p_y\Psi_n=0\ ,~~~(y=\yuv,\yir)\ .
\label{Neumann_Psi}
\ee
Therefore, there is a zero mode with
\be
\Psi_0=C\ ,
\label{Psi0}
\ee
where $C$ is a constant. The component $h_{\mu\nu}^0$ associated with the zero mode gives a spin-2 massless particle, interpreted as the graviton in $d$ dimensions.\footnote{This works for $d\ge 4$.}
The other components $h_{\mu\nu}^n$ ($n\ne 0$) are all massive and interpreted as the glueballs. In this way, the graviton and glueballs are unified in the $(d+1)$-dimensional metric field.

\subsection{The mass hierarchy and decoupling limit}

In our setup described in section \ref{model}, there are many parameters with mass dimension 1: $\yuv^{-1}$, $\yir^{-1}$, $L^{-1}$, $g_{(5)}^{-2}$, $(G_N^{(5)})^{-1/3}$. It is important to know which combinations of these parameters determine the mass scales for gravity (Planck scale), hadrons (QCD scale), and the Higgs mechanism discussed in section \ref{case2}.
For the gravity sector, Randall and Sundrum considered this problem in \cite{Randall:1999ee} and found an attractive scenario to get a large hierarchy between the Planck scale and the weak scale. In this subsection, we first review the Randall-Sundrum scenario (in sections \ref{Planck} and \ref{glueball}, although the TeV scale in \cite{Randall:1999ee} is scaled down to the QCD scale here) and then extend the discussion to the meson sector.
It turns out that gravity and the $H$ gauge field in $d$ ($\ge 4$) dimensions decouple in the $\yuv\ra\infty$ limit. We analyze in detail the behavior of the mass scales and coupling constants in this limit and discuss its implications.

\subsubsection{The Planck scale}
\label{Planck}

We have learned that the $d$-dimensional massless graviton arises from the mode $h^0_{\mu\nu}$ in the expansion of $\chi_{\mu\nu}$ (\ref{chi_expansion}) with the constant mode function $\Psi_0$ (\ref{Psi0}) along the $y$-direction. The $d$-dimensional Einstein-Hilbert action is obtained by inserting the ansatz
\be
ds^2=dy^2+e^{2\omega(y)}\hat g_{\mu\nu}(x)dx^\mu dx^\nu\ ,
\ee
($\mu,\nu=0,1,\cdots,d-1$) into the $(d+1)$-dimensional Einstein-Hilbert action $S_{\rm EH}$ together with the boundary term $S_{\rm brane}$ in (\ref{action}) and integrating over $y$. In particular, we have
\begin{align}
S_{\rm EH}&=\frac{1}{16\pi G_N^{(d+1)}}\intI{\yir}{\yuv}d^dx dy \sqrt{-g}(R-2\Lambda)\nn\\
&=\frac{1}{16\pi G_N^{(d+1)}}\intI{\yir}{\yuv} d^dx dy \sqrt{-\hat{g}}\,e^{(d-2)\omega(y)}\hat{R}+\cdots
\nn\\
&=\frac{1}{16\pi G_N}\int d^dx \sqrt{-\hat{g}}\hat{R}+\cdots\ ,
\end{align}
where $G_N$ is Newton's constant for the $d$-dimensional gravity defined by
\begin{align}
\frac{1}{16\pi G_N}&:=
\frac{1}{16\pi G_N^{(d+1)}}\int_{\yir}^{\yuv}
dy\,e^{(d-2)\omega(y)}\nn\\
&=
\left\{
\begin{array}{ll}
\frac{1}{16\pi G_N^{(d+1)}}\frac{L}{d-2}\left(e^{(d-2)\frac{y_{\rm UV}}{L}}-e^{(d-2)\frac{y_{\rm IR}}{L}}\right)
&  (d>2)\ , \\
\frac{1}{16\pi G_N^{(d+1)}}(\yuv-\yir)
&  (d=2)\ .
\label{G_N}
\end{array}
\right.
\end{align}
For $d>2$, the Planck mass $M_{\rm pl}$ in $d$ dimensions is determined from this Newton's constant as
$M_{\rm pl}
\propto G_N^{-\frac{1}{d-2}}$,
which behaves as
\be
M_{\rm pl}\sim 
\left(\frac{L}{G_N^{(d+1)}}\right)^{\frac{1}{d-2}}
e^{\frac{\yuv}{L}}\ ,
\label{Mpl}
\ee
up to a numerical prefactor, 
for $\yir\ll\yuv$ and becomes exponentially large in the limit $\yuv\ra\infty$.\cite{Randall:1999ee}
Interestingly, as pointed out in \cite{Randall:1999vf}, the Newton's constant remains finite in the $\yir\ra-\infty$ limit for $d>2$ and the $d$-dimensional gravity survives as a zero mode localized at the UV brane.

\subsubsection{Glueball mass}
\label{glueball}

Consider $d\ge 3$ and 
the massive modes $h_{\mu\nu}^n$ ($n>0$) in the expansion (\ref{chi_expansion}). They are interpreted as spin-2 glueball fields in $d$-dimensions. The masses of these modes can be determined as the eigenvalues of the eigenvalue equation (\ref{eigeneq_gravity}).
To analyze the mass spectrum, it is useful to use the coordinate $\eta:=Le^{-y/L}$ with which the background AdS$_{d+1}$ metric is written as (the $(d+1)$-dimensional version of) (\ref{metric_eta}). In this coordinate,
the eigenvalue equation for the graviton (\ref{eigeneq_gravity}) is written as
\be
-\eta^{d-1}\p_\eta(\eta^{1-d}\p_\eta\Psi_n)=M_n^2\Psi_n\ ,
\label{eigeneq_gravity2}
\ee
and its general solution is
\be
\Psi_n=\left(\frac{\eta}{L}\right)^{\frac{d}{2}}\left(
C_1 J_{\frac{d}{2}}(M_n\eta)+C_2 Y_{\frac{d}{2}}(M_n\eta)
\right)\ ,
\label{general_sol1}
\ee
where $J_\nu$ and $Y_\nu$ are the Bessel functions of the first and second kinds, respectively, and $C_1$, $C_2$ are constants to be determined.
The derivative of $\Psi_n$ with respect to $\eta$ is
\be
\p_\eta\Psi_n=M_n\left(\frac{\eta}{L}\right)^{\frac{d}{2}}\left(
C_1 J_{\frac{d}{2}-1}(M_n\eta)+C_2 Y_{\frac{d}{2}-1}(M_n\eta)
\right)\ .
\ee
Assuming $M_n\ne 0$, the Neumann boundary condition (\ref{Neumann_Psi}) at $\eta=\eir,\euv$ implies
\be
\left(
\begin{array}{cc}
J_{\frac{d}{2}-1}(M_n\eir)&Y_{\frac{d}{2}-1}(M_n\eir)\\
J_{\frac{d}{2}-1}(M_n\euv)&Y_{\frac{d}{2}-1}(M_n\euv)
\end{array}
\right)
\left(
\begin{array}{c}
C_1\\
C_2
\end{array}
\right)
=0\ ,
\label{Ceq}
\ee
and hence
\be
X_{\frac{d-2}{2}\frac{d-2}{2}}(M_n\eir,M_n\euv)=0\ ,
\label{X=0}
\ee
where $X_{\nu\nu'}(v,w)$ is the cross-product of the Bessel functions of the first and second kinds defined as
\be
X_{\nu\nu'}(v,w):=J_\nu(v)Y_{\nu'}(w)-Y_\nu(v)J_{\nu'}(w)\ .
\label{cross}
\ee
When (\ref{X=0}) is satisfied, $C_1$ and $C_2$ are determined by solving (\ref{Ceq}) up to overall normalization constant:
\be
\Psi_n(\eta)\propto \left(\frac{\eta}{L}\right)^{\frac{d}{2}}\left(
Y_{\frac{d}{2}-1}(M_n\eir)J_{\frac{d}{2}}(M_n\eta)
-J_{\frac{d}{2}-1}(M_n\eir)Y_{\frac{d}{2}}(M_n\eta)
\right)\ .
\label{Psi_n}
\ee

Let us discuss the behavior of the mass spectrum in the $\euv\ra 0$ limit. In this limit, because $Y_{\frac{d}{2}-1}(M_n\euv)/J_{\frac{d}{2}-1}(M_n\euv)\ra\infty$, the condition (\ref{X=0}) becomes
\be
J_{\frac{d}{2}-1}(M_n\eir)=0
\label{J=0}
\ee
for the modes with $M_n\ne 0$.
Therefore, the masses of the glueballs are obtained from the zeros of the Bessel function.
In particular, since the first non-zero solution of (\ref{J=0}) is at $x\sim{\cal O}(1)$, the mass scale of light glueballs, which is identified as the QCD scale $\Lambda_{\rm QCD}$, is given by
\be
M_n\sim\Lambda_{\rm QCD}\sim \frac{1}{\eir}=\frac{1}{L}
e^{\frac{\yir}{L}}\ .
\label{glueball_mass}
\ee
An important point here is that (\ref{glueball_mass}) is independent of the UV cutoff scale $\yuv$ and remains finite in the limit $\yuv/L\rightarrow\infty$.
In this way, assuming that the positions of the UV and IR branes are stabilized with $\euv/\eir\ll 1$, a large mass hierarchy (i.e. $\Lambda_{\rm QCD}\ll M_{\rm pl}$) between the Planck scale (\ref{Mpl}) and the QCD scale (\ref{glueball_mass}) is realized.\cite{Randall:1999ee}
In a realistic model with $d=4$, $M_{\rm pl}\sim 10^{19}$ GeV and $\Lambda_{\rm QCD}\sim 1$ GeV, 
assuming $G_N^{(5)}\sim L^{3}$, (\ref{Mpl}) and (\ref{glueball_mass}) imply $1/\euv\sim 10^{19}$ GeV and $1/\eir\sim 1$ GeV. For this reason, we are mostly interested in the case that $\euv$ is much smaller than $\eir$. We are also interested in the decoupling limit $\euv\ra 0$, in which the gravity decouples from the QCD sector.

Note that (\ref{J=0}) also has a solution with
$M_n=0$. However, it does not imply the existence of a mode that becomes massless in the $\euv\ra 0$ limit, because, in the derivation of (\ref{J=0}) from (\ref{X=0}), we have assumed that $Y_{\frac{d}{2}-1}(M_n\eir)$ remains finite in the $\euv\ra0$ limit. In fact, when $M_n\eir\ll 1$, using the formulas for the Bessel functions (see appendix \ref{bessel}), the condition (\ref{X=0}) becomes
\be
\left(\frac{\eir}{\euv}\right)^{\frac{d}{2}-1}-\left(\frac{\euv}{\eir}\right)^{\frac{d}{2}-1}\approx 0\ ,
\ee
which is satisfied only when $\eir\approx\euv$. Therefore, (\ref{J=0}) should be used only for the modes with $M_n>0$.

\subsubsection{Meson mass}
\label{meson_mass}

The masses of the mesons can be obtained by solving the eigenvalue equations (\ref{eigeneq})  (with $h(y)=e^{(d-4)y/L}$ and $k(y)=e^{(d-2)y/L}$ for AdS$_{d+1}$) as we did for the glueballs in section \ref{glueball}. In the coordinate $\eta=L e^{-y/L}$, the functions $h(\eta)$ and $k(\eta)$ are\footnote{They are related to $h(y)$ and $k(y)$ as $h(\eta)=|\frac{\p y}{\p \eta}|h(y(\eta))=\frac{L}{\eta}h(y(\eta))$ and $k(\eta)=|\frac{\p\eta}{\p y}|k(y(\eta))=\frac{\eta}{L}k(y(\eta))$.}
\be
h(\eta)=k(\eta)=\left(\frac{L}{\eta}\right)^{d-3}\ ,
\ee
and the eigenvalue equations (\ref{eigeneq}) become\footnote{Here, the mode functions in the coordinates $y$ and $\eta$ are related as $\psi_n(\eta)=\psi_n(y(\eta))$ and $\phi_n(\eta)=\frac{\p y}{\p \eta}\phi_n(y(\eta))=-\frac{L}{\eta}\phi_n(y(\eta))$.}
\be
-\eta^{d-3}\p_\eta(\eta^{3-d}\p_\eta\psi_n)=m_n^2\psi_n\ ,~~~
-\p_\eta(\eta^{d-3}\p_\eta(\eta^{3-d}\phi_n))=m_n^2\phi_n\ .
\label{eigeneq2}
\ee

The general solution of the first equation in (\ref{eigeneq2}) is obtained by replacing $d$ with $d-2$ in (\ref{general_sol1}):
\be
\psi_n=\left(\frac{\eta}{L}\right)^{\frac{d}{2}-1}\left(
C_1 J_{\frac{d}{2}-1}(m_n\eta)+C_2 Y_{\frac{d}{2}-1}(m_n\eta)
\right)\ .
\label{general_sol2}
\ee
For non-zero modes, the second equation of (\ref{eigeneq2}) is solved by
\be
\phi_n=m_n^{-1}\p_\eta\psi_n=\left(\frac{\eta}{L}\right)^{\frac{d}{2}-1}\left(
C_1 J_{\frac{d}{2}-2}(m_n\eta)+C_2 Y_{\frac{d}{2}-2}(m_n\eta)
\right)\ .
\ee
Analogous to the condition (\ref{X=0}) for the glueballs, the conditions that determine meson spectrum (for non-zero modes) are
\begin{align}
X_{\frac{d-4}{2}\frac{d-4}{2}}(m_n\eir,m_n\euv)=0\ ,&~~~~\mbox{(NN sector)}\ ,
\label{NN_X=0}\\
X_{\frac{d-2}{2}\frac{d-2}{2}}(m_n\eir,m_n\euv)=0\ ,&~~~~\mbox{(DD sector)}\ ,
\label{DD_X=0}\\
X_{\frac{d-2}{2}\frac{d-4}{2}}(m_n\eir,m_n\euv)=0\ ,&~~~~\mbox{(DN sector)}\ ,
\label{DN_X=0}\\
X_{\frac{d-4}{2}\frac{d-2}{2}}(m_n\eir,m_n\euv)=0\ ,&~~~~\mbox{(ND sector)}\ ,
\label{ND_X=0}
\end{align}
and the mode functions are
\begin{align}
&\psi_n\propto\left(\frac{\eta}{L}\right)^{\frac{d}{2}-1}\left(
Y_{\frac{d}{2}-2}(m_n\eir) J_{\frac{d}{2}-1}(m_n\eta)-J_{\frac{d}{2}-2}(m_n\eir)Y_{\frac{d}{2}-1}(m_n\eta)\right)\ ,~~\mbox{(NN,ND sector)}\ ,\nn\\
\label{NNND}
\\
&\psi_n\propto\left(\frac{\eta}{L}\right)^{\frac{d}{2}-1}\left(
Y_{\frac{d}{2}-1}(m_n\eir) J_{\frac{d}{2}-1}(m_n\eta)-J_{\frac{d}{2}-1}(m_n\eir)Y_{\frac{d}{2}-1}(m_n\eta)\right)\ ,~~\mbox{(DD,DN sector)}\ .\nn\\
\label{DDDN}
\end{align}

Let us consider the behavior of the meson spectrum in the $\euv\ra 0$ limit.
First, we discuss the case with $d=4$.
Note that the conditions (\ref{NN_X=0}) (NN sector) and (\ref{DD_X=0}) (DD sector) for $d=4$
are the same as (\ref{X=0}) for $d=2$ and $d=4$, which become
\be
J_0(m_n\eir)=0~~~(\mbox{NN sector})\ ,~~~
J_1(m_n\eir)=0~~~(\mbox{DD sector})\ ,
\label{d=4_mn_1}
\ee
respectively, in the $\euv\ra 0$ limit. (The solution $m_n=0$ in the DD sector is excluded as discussed in section \ref{glueball}.)
Therefore, the meson mass scale is also given by $m_n\sim 1/\eir\sim\Lambda_{\rm QCD}$ as in (\ref{glueball_mass}). Following the discussion around (\ref{J=0}), one can show that the conditions (\ref{DN_X=0}) and (\ref{ND_X=0}) for DN and ND sectors
become
\be
J_1(m_n\eir)=0~~~(\mbox{DN sector})\ ,~~~
J_0(m_n\eir)=0~~~(\mbox{ND sector})\ ,
\label{d=4_mn_2}
\ee
respectively, (for the modes with $m_n\ne 0$) in the $\euv\ra 0$ limit. Therefore, the mass scale is again given by the QCD scale as expected.

In addition to the massive modes with $m_n\sim \Lambda_{\rm QCD}$ considered above, it turns out that there is a mode that becomes massless as $\euv\ra 0$ in the DN sector.
We refer to this mode as a "nearly massless mode" and assign $n=0$ to distinguish it from the other non-zero modes.
To see this, consider the case with $m_0\ll 1/\eir\ll 1/\euv$. Using the formulas in appendix \ref{bessel}, one can show that
the condition (\ref{DN_X=0}) for the DN is approximated by
\be
-\log(\euv/\eir)\approx \frac{2}{(m_0\eir)^2}~~~~\mbox{(DN sector)}\ ,
\ee
which implies
\be
m_0\approx \frac{1}{\eir}\sqrt{\frac{2}{\log(\eir/\euv)}}\sim\Lambda_{\rm QCD}\sqrt{\frac{2L}{\yuv-\yir}}\ .
\label{d=4_m0}
\ee
The physical interpretation of this formula will be discussed in section \ref{SSB}.

The situation for $d>4$ is qualitatively similar to the case of $d=4$.
In the $\euv\ra 0$ limit,
the conditions (\ref{NN_X=0})--(\ref{ND_X=0}) become
\be
J_{\frac{d-4}{2}}(m_n\eir)=0~~\mbox{(NN,ND sector)}\ ,
~~~
J_{\frac{d-2}{2}}(m_n\eir)=0~~\mbox{(DD,DN sector)}
\label{d>4_mn}
\ee
for $m_n\ne 0$.
As in the $d=4$ case above, the nearly massless mode exists only in the DN sector. By solving (\ref{DN_X=0}) with $m_0\ll 1/\eir\ll 1/\euv$, one can show that the mass of this mode behaves as
\be
m_0^2\approx
(d-2)(d-4)\frac{\euv^{d-4}}{\eir^{d-2}}
\sim \Lambda_{\rm QCD}^2 e^{(4-d)\frac{\yuv-\yir}{L}}\ .
\label{d>4_m0}
\ee
Unlike the $d=4$ case (\ref{d=4_m0}),
the mass of this mode (\ref{d>4_m0}) becomes exponentially small in the $\yuv\ra\infty$ limit.

The lower-dimensional cases can also be analyzed in a similar way. Here, we briefly summarize the results. For $d=3$, the conditions in (\ref{NN_X=0})--(\ref{ND_X=0}) become
\be
J_{\frac{1}{2}}(m_n\eir)=0~~\mbox{(NN,DD sector)}\ ,
~~~
Y_{\frac{1}{2}}(m_n\eir)=0~~\mbox{(DN,ND sector)}
\label{d=3_mn}
\ee
in the $\euv\ra 0$ limit for $m_n\ne0$.
There is no nearly massless mode for $d=3$ and (\ref{d=3_mn}) can be used only for $m_n\ne 0$.
For $d=2$, the conditions in (\ref{NN_X=0})--(\ref{ND_X=0}) become
\be
J_{\frac{4-d}{2}}(m_n\eir)=0~~\mbox{(NN,ND sector)}\ ,~~~
J_{\frac{2-d}{2}}(m_n\eir)=0~~\mbox{(DD,DN sector)}
\label{d=1,2_mn}
\ee
in the $\euv\ra 0$ limit for $m_n\ne 0$. The nearly massless mode exists only in the ND sector.

\subsubsection{Pion decay constant}

As discussed in \cite{Sakai:2004cn}, the $U(N_f)$-valued pion field $U(x^\mu)$ in the chiral Lagrangian can be constructed as follows. First we introduce a $G=U(N_f)_{L}\times U(N_f)_R$-valued field
\begin{align}
\xi^{-1}(x^\mu)={\rm diag}(\xi_L^{-1}(x^\mu),\xi_R^{-1}(x^\mu))&:=P\exp\left(i\int_{\yir}^{\yuv}dy A_y(x^\mu,y)
\right)\ ,
\end{align}
Under the $(d+1)$-dimensional gauge transformation,
\be
A_M\ra g A_M g^{-1}+i g\p_M g^{-1}\ ,
\label{gaugetr}
\ee
with $g={\rm diag}(g_L,g_R)\in U(N_f)_L\times U(N_f)_R=G$, $\xi_{L/R}$ transform as
\be
\xi(x^\mu)\ra
g_{\rm IR}(x^\mu) \xi(x^\mu)
g_{\rm UV}^{-1}(x^\mu)\ ,
\ee
where $g_X=g|_{y=y_X}$ ($X={\rm IR,UV}$) are the values of the gauge function $g$ at the boundaries.
Note here that the gauge transformations at the boundaries are restricted to
the diagonal (vector-like) subgroup $U(N_f)_V$ at $y=\yir$ and the gauged subgroup
$H$ at $y=\yuv$. The $U(N_f)$-valued pion field is given by
\be
U(x^\mu):=\xi_L^{-1}(x^\mu)\xi_R(x^\mu)\ .
\label{U}
\ee
It is also written as 
\be
U(x^\mu)=e^{2i\pi(x^\mu)/f_\pi}\ ,
\label{pi}
\ee
where $\pi(x^\mu)$ is a canonically normalized Hermitian scalar field and $f_\pi$ is called the pion decay constant. 

As we have seen in section \ref{modeexp-zeromode}, there is a massless scalar field $\varphi^0(x^\mu)$ in the expansion of the $(d+1)$-dimensional gauge field in the DD-sector and this mode is interpreted as the NG mode arising from spontaneous chiral symmetry breaking. It corresponds to the components of the pion field $\pi(x^\mu)$ that remain massless after gauging the $H$ subgroup of $G$.\footnote{We neglect the mass suppressed in the large $N_c$ limit. See footnote \ref{foot_chargedpion}.} When the gauge field is small, (\ref{U}) is expanded as
\begin{align}
U(x^\mu)&\simeq 1+2i\int_{\yir}^{\yuv}dy\,
A^{(-)a}_y(x^\mu,y)\,t^a+\cO(A^2)
\nn\\
&=
1+2i\varphi^{0a}(x^\mu)\, t^a\int_{\yir}^{\yuv}dy\,\phi_0(y)+\cO(\varphi^2)\ ,
\end{align}
where $t^a$ $(a=1,2,\cdots,N_f^2)$ are the generators of $U(N_f)$.
Here, we have focused on the DD components of the gauge field, which are included in the axial-vector part $A^{(-)}$ (see table \ref{table:bc_case1} and \ref{table:bc_case2}), and 
used the fact that non-zero modes do not contribute at the linear order because
\be
\int_{\yir}^{\yuv}dy\,\phi_n=m_n^{-1}\int_{\yir}^{\yuv}dy\,\p_y\psi_n=0~~~(\mbox{for}~n\ne 0)\ .
\ee
Comparing this with (\ref{pi}), we find that
$\pi(x^\mu)$ and $\varphi^0(x^\mu)$ are identified at the linear order and the pion decay constant $f_\pi$ is given by
\be
\frac{1}{f_\pi}=\int_{\yir}^{\yuv}dy\,\phi_0(y)
=\int_{\yir}^{\yuv}dy\,\frac{c}{k(y)}\ ,
\label{f_pi1}
\ee
when the normalization constant $c$ in (\ref{phi0}) is chosen
such that $\varphi^0(x^\mu)$ is canonically normalized.
The kinetic term of $\varphi^0(x^\mu)$ arises from the $F_{\mu y}^2$ term in the action (\ref{FLFR}), which gives
\begin{align}
S_{\rm YM}^0&=-\frac{1}{2g_{(d+1)}^2}
\intI{\yir}{\yuv}d^dxdy\,k(y)
\tr\left(
(\p_\mu A^{(L)}_y)^2 +(\p_\mu A^{(R)}_y)^2
\right)+\cdots
\nn\\
&=
-\frac{1}{2g_{(d+1)}^2}
\intI{\yir}{\yuv}d^dxdy\,k(y)
\left(
(\p_\mu A^{(-)a}_y)^2+\cdots
\right)+\cdots
\nn\\
&=
-\frac{1}{2g_{(d+1)}^2}
\intI{\yir}{\yuv}d^dxdy\,k(y)\phi_0^2
\left(
(\p_\mu \varphi^{0a})^2+\cdots
\right)+\cdots\ .
\end{align}
Therefore, the condition for $\varphi^0(x^\mu)$ to have a canonically normalized kinetic term is
\be
1=\frac{1}{g_{(d+1)}^2}
\inty k(y)\phi_0^2\ ,
\label{canphi}
\ee
which implies, using (\ref{phi0}),
\be
c^2=g_{(d+1)}^2\left(\int_{\yir}^{\yuv}\frac{dy}{k(y)}\right)^{-1}\ .
\ee
From (\ref{f_pi1}) and (\ref{canphi}), we find
\begin{align}
\frac{1}{f_\pi^2}
&=g_{(d+1)}^2\int_{\yir}^{\yuv}\frac{dy}{k(y)}
=g_{(d+1)}^4c^{-2}
\nn\\
&=
\left\{
\begin{array}{ll}
g_{(d+1)}^2
\frac{L}{2-d}(e^{(2-d)\frac{\yuv}{L}}-e^{(2-d)\frac{\yir}{L}})
& (d\ne 2)\ , \\
g_{(3)}^2(\yuv-\yir)   &  (d=2)\ .
\end{array}
\right.
\label{f_pi}
\end{align}
where we have used $k(y)=e^{(d-2)\frac{y}{L}}$ and (\ref{phi0norm}).

For $d>2$, the pion decay constant is finite and non-zero in the $\yuv\ra\infty$ limit as
\be
f_\pi^2\ra\frac{d-2}{g_{(d+1)}^2L}e^{(d-2)\frac{\yir}{L}}\ .
\label{ddim-f_pi}
\ee

\subsubsection{Gauge coupling}
\label{gauge_coupling}

An analysis analogous to that in section \ref{Planck} can be carried out for the $d$-dimensional massless gauge fields as follows.
As we have seen in section \ref{modeexp-zeromode}, there is a zero mode (\ref{psi0}) in the NN-sector that gives a $d$-dimensional massless gauge field. The gauge field in the NN-sector is the $H$ component of the vector-like combination $A^{(+)}$, and the $d$-dimensional massless gauge field is denoted as $B_\mu^{(+)0}$.
In this subsection, we normalize the gauge field $B_\mu^{(+)0}$ such that it transforms as (\ref{gaugetr}) under $d$-dimensional gauge transformation with respect to the unbroken part of $H$. To realize this, we choose the constant $c'$ in (\ref{psi0}) to be $c'=1$ in this subsection. Then, the kinetic term of the gauge field (\ref{YM2}) becomes
\begin{align}
S_{\rm YM}^0
&=-\frac{1}{4g_{(d+1)}^2}\intI{\yir}{\yuv}
d^dxdy\Tr\left(
h(y)F^{(+)}_{\mu\nu}F^{(+)\mu\nu}+
\cdots
\right)
\nn\\
&=-\frac{1}{4g_{(d+1)}^2}\intI{\yir}{\yuv}
d^dxdy\Tr\left(
e^{(d-4)\omega(y)}B^{(+)0}_{\mu\nu}B^{(+)0\mu\nu}+
\cdots
\right)
\nn\\
&=
-\frac{1}{4e_0^2}\int
d^dx\Tr\left(B^{(+)0}_{\mu\nu}B^{(+)0\mu\nu}+
\cdots
\right)\ ,
\label{YM_reduction}
\end{align}
where $B^{(+)0}_{\mu\nu}:=\p_\mu B^{(+)0}_\nu-\p_\nu B^{(+)0}_\mu$ and the $d$-dimensional gauge coupling is given by
\be
\frac{1}{e_0^2}:=\frac{1}{g_{(d+1)}^2c'^2}\inty h(y)\psi_0^2
=
\left\{
\begin{array}{lll}
\frac{1}{g_{(d+1)}^2}\frac{L}{d-4}\left(e^{(d-4)\frac{\yuv}{L}}-e^{(d-4)\frac{\yir}{L}}\right)
& (d\ne 4)\ , \\
\frac{1}{g_{(5)}^2}(\yuv-\yir)   &  (d=4)\ .
\end{array}
\right.
\label{1/e^2}
\ee
Here, we have used $h(y)=e^{(d-4)\omega(y)}$ and (\ref{psi0}).

Interestingly, for $d=4$, the gauge coupling $e_0$ is small for large $\yuv$, but not exponentially small. This behavior looks roughly consistent with what we observe in nature. For example, as argued in section \ref{glueball}, assuming $G_N^{(5)}\sim L^3$ and using (\ref{Mpl}) and (\ref{glueball_mass}), we have
\be
\frac{M_{\rm pl}}{\Lambda_{\rm QCD}}\sim e^{\frac{\yuv-\yir}{L}}\sim 10^{19}\ ,
\label{hierarchy}
\ee
which implies $(\yuv-\yir)/L\sim 40$. Then, the 4-dimensional gauge coupling predicted from (\ref{1/e^2}) is around the observed value $e_0^2\sim 0.1$, if we choose $g_{(5)}^2/L\sim 4$.\footnote{
In the model considered in \cite{Erlich:2005qh} as well as many subsequent models inspired by it, the 5-dimensional gauge coupling $g_{(5)}$ is fixed to $\frac{g_{(5)}^2}{L}=\frac{12\pi^2}{N_c}$ by matching the leading term of the current-current correlator (\ref{JJ}) at large $|k^2|$ to the perturbative QCD result. Here, we do not attempt to determine this value precisely, as it is model-dependent, and leave this issue for future work.}
This argument suggests a rough hierarchy among the fundamental forces:
\be
\mbox{strong force}\sim\cO(1)\gg
\mbox{electromagnetism}\sim\cO\left((
{\scriptstyle\frac{L}{\yuv-\yir}})^\sharp\right)\gg
\mbox{gravity}\sim\cO\left(e^{-\sharp\frac{\yuv-\yir}{L}}\right)\ ,
\label{force}
\ee
which emerges in the regime $(\yuv-\yir)/L\gg 1$.

For $d>4$, the $d$-dimensional gauge coupling $e_0^2$ (\ref{1/e^2}) becomes exponentially small for large $\yuv/L$ as
\be
e_0^2\approx g_{(d+1)}^2\frac{d-4}{L}e^{(4-d)\frac{\yuv}{L}}\ .
\label{d>4_coupling}
\ee
Therefore, for $d\ge 4$, the $d$-dimensional gauge coupling vanishes in the $\yuv\ra\infty$ limit. This means that the gauge particles decouple from the strong dynamics and the associated gauge symmetry effectively becomes a global symmetry in the $\yuv\ra\infty$ limit.

On the other hand, for $d<4$, the gauge coupling converges to a finite value
\be
e_0^2\ra g_{(d+1)}^2\frac{4-d}{L}e^{(4-d)\frac{\yir}{L}}\ .
\ee
in the $\yuv\ra\infty$ limit. For $d=3$, this implies that $3$-dimensional gauge particles become dynamical when the Neumann boundary condition is imposed at the UV boundary.
This phenomenon has been discussed in \cite{Witten:2003ya,Marolf:2006nd,Imamura:2008ji,Domenech:2010nf,Maeda:2010br}.

\subsubsection{Spontaneous symmetry breaking and Higgs mechanism}
\label{SSB}

In section \ref{meson_mass}, we found a nearly massless mode in the DN sector for $d\ge 4$. This mode is interpreted as the $d$-dimensional gauge field that becomes massive due to Higgs mechanism. In fact, as we discussed in section \ref{case2}, the DN sector corresponds to the part of the gauged subgroup $H$ that is spontaneously broken due to the chiral symmetry breaking of QCD. In general, the mass of the massive gauge field is proportional to the gauge coupling times the mass scale of the symmetry breaking. In our case, the breaking scale is the QCD scale and hence we expect $m\sim e_0\Lambda_{\rm QCD}^{(d-2)/2}$.
As we saw in section \ref{gauge_coupling}, the gauge coupling vanishes, while $\Lambda_{\rm QCD}$ remains finite, in the $\yuv\ra\infty$ limit for $d\ge 4$, which is consistent with the existence of the nearly massless mode. 

To be more explicit, note that the mass of the nearly massless mode $m_0$
((\ref{d=4_m0}) and (\ref{d>4_m0})), pion decay constant $f_\pi$ (\ref{ddim-f_pi}), and gauge coupling $e_0$ ((\ref{1/e^2}) and (\ref{d>4_coupling})) satisfy a simple relation:\footnote{Although this mass is proportional to $e_0$, it is non-zero and finite in the large $N_c$ limit, because $e_0\sim\cO(N_c^{-1/2})$ and $f_\pi\sim\cO(N_c^{1/2}).$}
\be
m_0\approx e_0 f_\pi\ .
\label{m0ef}
\ee
This relation is consistent with the prediction of $d$-dimensional chiral Lagrangian. To see this, consider the chiral Lagrangian of the $U(N_f)$-valued pion field $U(x^\mu)$ with $U(N_f)_L\times U(N_f)_R$ gauge field $B_\mu={\rm diag}(B_\mu^{(L)},B_\mu^{(R)})$ written as\footnote{Here, the coefficient of the kinetic term of the gauge field is chosen so that it is compatible with the normalization in (\ref{YM_reduction}).}
\be
S=-\int d^dx
\tr
\left(\frac{1}{4e_0^2}
\left(B^{(L)}_{\mu\nu}B^{(L)\mu\nu}+B^{(R)}_{\mu\nu}B^{(R)\mu\nu}\right)
-\frac{f_\pi^2}{4}(U^{-1}D_\mu U )^2+\cdots\right)\ ,
\label{S_U}
\ee
where $B_{\mu\nu}={\rm diag}(B_{\mu\nu}^{(L)},B_{\mu\nu}^{(R)}):=\p_\mu B_\nu-\p_\nu B_\mu-i[B_{\mu},B_{\nu}]$ and $D_\mu$ is the covariant derivative
\be
D_\mu U=\p_\mu U -iB_\mu^L U+iU B_\mu^R\ .
\ee
To extract the mass of the gauge field, we focus on the axial-vector component of the gauge field $a_\mu:=\frac12(B_\mu^{(L)}-B_\mu^{(R)})$.
Setting $B^{(L)}_\mu=-B^{(R)}_\mu=a_\mu$ and $U=1$, the action (\ref{S_U}) becomes
\be
S=-\frac{1}{e_0^2}\int d^d x\tr\left(\frac{1}{2}(\p_\mu a_\nu-\p_\nu a_\mu)^2+e_0^2f_\pi^2 a_\mu^2+\cdots
\right)\ ,
\ee
from which we find the relation (\ref{m0ef}).

\subsubsection{Mode functions in the decoupling limit}
\label{spontaneous-explicit}

It is interesting to note that, in our setup, both spontaneous chiral symmetry breaking $G\ra U(N_f)_V$ and the explicit symmetry breaking caused by gauging the $H$ subgroup of $G$ are implemented in the same way. As discussed in section \ref{gaugeBC}, these symmetry breakings are realized by the IR and UV boundary conditions. The main difference between the UV and IR boundaries is the value of the warp factor $e^{2\omega(y)}$ in the metric (\ref{eq: AdS metric}). In fact, in the Randall-Sundrum scenario \cite{Randall:1999ee}, the large hierarchy between the Planck scale and the QCD scale is due to the large difference between the values of the warp factor at $\yir$ and $\yuv$ as suggested in (\ref{hierarchy}). The difference between the two boundary conditions becomes most significant in the $\yuv\ra\infty$ limit. For $d=4$,  (\ref{G_N}) and (\ref{1/e^2}) imply that the gravity and the $H$ gauge field are decoupled from the low energy QCD sector in the $\yuv\ra\infty$ limit, while the QCD scale (\ref{glueball_mass}) remains finite. As a result, in this decoupling limit, we expect to recover the physics of the 4-dimensional QCD sector (without gravity or the dynamical gauge field (photon) associated with $H$). In this subsection, we investigate how this is achieved by examining the behavior of the mode functions in the $\yuv\ra\infty$ limit. Here, we focus on the cases with $d\ge 4$.

As listed in table \ref{normUV}, the mode functions corresponding to the massless photon as well as the graviton become non-normalizable in the $\yuv\ra\infty$ limit, while the mode function for the NG boson (pion) remains normalizable.
The mode functions corresponding to the glueballs (\ref{Psi_n}) and massive mesons (\ref{NNND})-(\ref{DDDN}) become
\begin{align}
\Psi_n(\eta)\propto\left(\frac{\eta}{L}\right)^{\frac{d}{2}}
J_{\frac{d}{2}}(M_n\eta)\ ,~~~
\psi_n(\eta)\propto\left(\frac{\eta}{L}\right)^{\frac{d}{2}-1}
J_{\frac{d}{2}-1}(m_n\eta)\ ,
\label{wf_limit}
\end{align}
respectively, in the $\yuv\ra\infty$ limit, where the masses $M_n$ and $m_n$ are determined by the conditions (\ref{J=0}) and (\ref{d>4_mn})
((\ref{d=4_mn_1})--(\ref{d=4_mn_2}) for $d=4$), respectively. These modes are normalizable and interact with each other via the QCD interactions. From these results, we find that the massless gravitons and photons are decoupled from the QCD sector in the $\yuv\ra\infty$ limit, as expected. (See (\ref{eq: couplings limit}), which shows explicitly that the photon couplings $e_0=\tilde g_{0\pi\pi}$ vanish in this limit.)
As discussed around (\ref{force}),
this explains a reason why gravitational and electromagnetic interactions are much weaker than the strong interaction even though the graviton and photon are unified with the glueballs and mesons.

Next, we consider the nearly massless mode discussed in section \ref{meson_mass} (see also section \ref{SSB}). The nearly massless mode (for $d\ge 4$) is a mode in the DN sector for which the mass $m_0$ becomes zero in the $\yuv\ra\infty$ limit. Assuming $m_0\ll 1/\eir\ll 1/\euv$ and using the formulas summarized in appendix \ref{bessel}, the mode function (\ref{DDDN}) for the nearly massless mode can be approximated by
\bea
\psi_0
&\propto&\left(\frac{\eta}{L}\right)^{d-2}
-\left(\frac{\eir}{L}\right)^{d-2}\ .
\eea
This mode function approaches a non-zero constant when $\eta\ra0$
and hence becomes non-normalizable with respect to the norm defined by the inner product (\ref{psipsi2}) in the $\euv\ra 0$ limit. This means that the corresponding vector field $B_\mu^{0}(x^\mu)$ in the expansion (\ref{mode exp}) decouples from the QCD sector. On the other hand, the mode function corresponding to the scalar field $\varphi^0(x^\mu)$ in the expansion (\ref{mode exp}) becomes
\be
\phi_0\propto \p_\eta\psi_0\propto \left(\frac{\eta}{L}\right)^{d-3}
= \frac{1}{k(\eta)}\ .
\ee
This agrees with the zero mode of the DD sector found in (\ref{phi0}), which implies that the scalar field $\varphi^0(x^\mu)$ is interpreted as the massless NG boson associated with the spontaneous chiral symmetry breaking $H\ra H\cap U(N_f)_V$. Therefore, the gauge symmetry $H$ becomes a part of the global symmetry and the global $G$ symmetry is recovered in the $\yuv\ra\infty$ limit.

\section{Scattering amplitudes and comparison with hidden local symmetry model}
\label{scattering}

In this section, we consider the case discussed in section \ref{case1} with $G=U(2)_L\times U(2)_R$ and $H=U(1)_{\rm EM}$.
The massless gauge particle that corresponds to $H$ is the photon.
In this model, we compute $ee$, $\pi\pi$, and $e\pi$ scattering amplitudes at the tree-level, and compare them with those in the well-known \textit{hidden local symmetry model} (HLS model)
\cite{Bando:1984ej,Bando:1984pw,Bando:1985rf,Fujiwara:1984mp}\footnote{See \cite{Bando:1987br,Harada:2003jx} for reviews.}
in order to see if they are compatible.

\subsection{Review of the hidden local symmetry model}
\label{HLS_review}
We consider the HLS model for $SU(N_c)$ QCD with $N_f=2$ massless flavors. In this model, the $\rho$ and $\omega$ meson fields are introduced as the hidden local $U(2)_V^{\rm HLS}$ gauge field.
Here, we will not review the construction of the effective action in detail,\footnote{
We refer to review papers \cite{Bando:1987br,Harada:2003jx} for analyses of the HLS model.
Note the difference in the convention of $\eta_{\mu\nu}$. It is mostly plus in this paper.
} but use the fact that the effective Lagrangian in the model, when the dynamical photon and electron fields are added to it, is given by
\begin{align}
    \mathcal{L}_\mathrm{HLS}
    =& -\frac{1}{4}F_{\mu\nu}^2 - \frac{1}{2}\tr(V_{\mu\nu}^2)
    -\tr\Biggl[
        \Bigl(
            \partial_\mu \pi - i [eA_\mu Q,\pi]+\cdots
        \Bigr)^2
    \Biggr]\nonumber\\
        &-af_\pi^2 \tr\biggl[
        \Bigl(
            g\rho_\mu - e A_\mu Q+ \frac{i}{2f_\pi^2}[\partial_\mu \pi,\pi]
            +\cdots
        \Bigr)^2
    \biggr]
    + i\bar{\psi}\gamma^\mu(\partial_\mu + i e A_\mu)\psi
    \nn\\
    =& -\frac{1}{4}F_{\mu\nu}^2
    -\tr\biggl[\frac12 V_{\mu\nu}^2+(\partial_\mu \pi)^2
    +af_\pi^2(g\rho_\mu-eA_\mu Q)^2+\frac{4-3a}{12f_\pi^2}[\p_\mu\pi,\pi]^2+\cdots\biggr]
    \nn\\
    &-\,i\tr\biggl[\bigl(ag\rho_\mu+(2-a)eA_\mu Q\bigr)[\p^\mu\pi,\pi]
    \biggr]
    + i\bar{\psi}\gamma^\mu(\partial_\mu + i e A_\mu)\psi
    \ ,\label{eq: HLS lagrangian}
\end{align}
where $A_\mu$ is the $U(1)_{\rm EM}$ gauge field, $F_{\mu\nu}$ is its field strength, $\rho_\mu$ is the $\rho$ meson field ($U(2)_V^{\rm HLS}$ gauge field), $V_{\mu\nu}$ is its field strength, $\pi$ is the pion field, $\psi$ is the electron field, and $Q$ is the electric charge matrix. $a$ is a free parameter of the model.

Let us choose the following $U(2)$ generators:
\begin{align}
    t^1 = \frac{1}{2}
        \left(\begin{array}{cc}
         0&1  \\
         1&0 
         \end{array}\right),~~
    t^2 = \frac{1}{2}
        \left(\begin{array}{cc}
         0&-i  \\
         i&0
        \end{array}\right),~~
    t^3 = \frac{1}{2}
        \left(\begin{array}{cc}
         1&0  \\
         0&-1 
        \end{array}\right),~~
    t^4 = \frac{1}{2}\left(\begin{array}{cc}
         1&0  \\
         0&1 
        \end{array}\right),
        \label{T}
\end{align}
which satisfy\footnote{In this section, unlike in the previous sections, the indices $a,b,c,\cdots=1,2,3$ are used for the $SU(2)$ part of the $U(2)$ generators.}
\begin{align}
&    [t^a,t^b] = i\epsilon^{abc} t^c,~~~
    [t^a,t^4] = 0\ ,~~~(a,b,c=1,2,3)\ ,\nn\\
&    \tr(t^{\hat a} t^{\hat b}) = \frac{1}{2}\delta^{\hat a\hat b},~~
    (\hat a, \hat b=1,2,3,4)\ .
\end{align}
The charge matrix is given by\footnote{This charge matrix is chosen so that the charges of the proton and neutron become +1 and 0, respectively.}
\begin{align}
    Q = t^3+\frac{1}{N_c}t^4\ .
    \label{Q}
\end{align}
The electromagnetic gauge field $A_\mu$ is introduced by gauging the $U(1)_{\rm EM}:=\{e^{iQ\theta}|\theta\in \mathbf{R}\}$, which is identified with a subgroup of $G$, given by $\{{\rm diag}(e^{iQ\theta},e^{iQ\theta})\}\subset U(2)_L\times U(2)_R=G$. Note that, because of this gauging, the global $G$ symmetry is explicitly broken to the subgroup that commutes with $Q$. The $G$ symmetry is recovered when the gauge coupling $e$ vanishes.
Now at this stage, the symmetry and its breaking match those in our holographic model with $G=U(2)_L\times U(2)_R$ and $H=U(1)_{\rm EM}$.

For later convenience, we decompose the $\rho$ meson and pion fields as
\begin{align}
    \rho_\mu = \rho^a_\mu t^a+\omega_\mu t^4,\qquad
    \pi = \pi^a t^a+\eta' t^4,\label{eq: rho and pi decompositioin}
\end{align}
where $\rho_\mu^3$, $\omega_\mu$, $\pi^3$ and $\eta'$ are the fields corresponding to the $\rho^0$, $\omega$, $\pi^0$ and $\eta'$ mesons, respectively, and are electromagnetically neutral.

The effective action (\ref{eq: HLS lagrangian}) induces the mass terms for the $\rho_\mu$ and $A_\mu$ fields as
\be
\mathcal{L}_{\rm mass}=-m_\rho^2\rho_\mu^+\rho^{-\mu}
-\frac{m_\rho^2}{2}\left(\rho^3_\mu-\frac{e}{g}A_\mu\right)^2
-\frac{m_\rho^2}{2}\left(\omega_\mu-\frac{e}{N_c g}A_\mu\right)^2\ ,
\label{HLS_mass}
\ee
where $m_\rho^2:=ag^2f_\pi^2$ and $\rho_\mu^\pm:=(\rho^1_\mu\mp i\rho^2_\mu)/\sqrt{2}$.

To simplify the analysis, we only consider the leading terms in the $1/N_c$ expansion in the following. Here, the masses and couplings scale as
\be
m_\rho\sim\cO(N_c^0)\ ,~~a\sim\cO(N_c^0)\ ,~~f_\pi\sim\cO(N_c^{1/2})\ ,~~
e\sim g\sim\cO(N_c^{-1/2})\ .
\ee
The $N_c$-dependence of the electric charge $e$ is chosen to be consistent with our model. (See (\ref{Ndep}).)
In this case, the charge matrix (\ref{Q}) is approximated by $Q=t^3$ and the mixing between $\omega_\mu$ and $A_\mu$ in (\ref{HLS_mass}) is neglected. Then, diagonalizing the mass terms (\ref{HLS_mass}) for $\rho_\mu^3$ and $A_\mu$, we find that the eigenstates are
\begin{align}
    \tilde A_\mu = \frac{1}{\sqrt{g^2+e^2}}(e\rho^3_\mu + gA_\mu)\ ,\qquad
    \tilde \rho_\mu^3 = \frac{1}{\sqrt{g^2+e^2}}(g\rho_\mu^3 - eA_\mu)\ ,\label{eq: tilde fields}
\end{align}
and their mass eigenvalues are
\begin{align}
    m_{\tilde A}^2 = 0\ ,\qquad \tilde m_{\rho}^2 := af_\pi^2(g^2 + e^2)\ ,
    \label{mtilde}
\end{align}
respectively.

In this basis, the last line of (\ref{eq: HLS lagrangian}) is written as
\begin{align}
{\cal L}_{\rm HLS}=&\cdots
    +ig_{\rho\pi\pi}\left(\rho_\mu^+(\pi^-\p^\mu\pi^3-\p^\mu\pi^-\pi^3)
    -\rho_\mu^-(\pi^+\p^\mu\pi^3-\p^\mu\pi^+\pi^3)\right)\nn\\
    &+i\big(\tilde e\tilde A_\mu+\tilde g_{\rho\pi\pi}\tilde\rho^3_\mu \big)\left(\pi^+\p^\mu\pi^--\pi^-\p^\mu\pi^+\right)
    + i\bar{\psi}\gamma^\mu\big(\partial_\mu + i
    \tilde e\tilde A_\mu+i e_{\rho}\tilde\rho_\mu^3
    \big)\psi\ ,
    \label{eq: HLS lagrangian2}
\end{align}
where $\pi^\pm:=(\pi^1\mp i\pi^2)/\sqrt{2}$ and
\be
g_{\rho\pi\pi}:=\frac{ag}{2}\ ,~~~
\tilde g_{\rho\pi\pi}:=\frac{ag^2+(a-2)e^2}{2\sqrt{g^2+e^2}}\ ,~~~
\tilde e:=\frac{eg}{\sqrt{g^2+e^2}}\ ,~~~
e_\rho:=-\frac{e^2}{\sqrt{g^2+e^2}}\ .
\label{couplings}
\ee

\subsection{The effective action in our model}

The effective action in our model is (\ref{action}) with $G=U(2)_L\times U(2)_R$ and $H=U(1)_{\rm EM}$.
The generators of the diagonal subgroup $U(2)_V\subset G$ are $T_+^{\hat a}:={\rm diag}(t^{\hat a},t^{\hat a})$ ($\hat a=1,2,3,4$) (see (\ref{Tpm})) and the generator of $H=U(1)_{\rm EM}$ is given by the charge matrix $Q_+:=T^3_++\frac{1}{N_c}T^4_+$. The generators of $U(2)_V$ orthogonal to $Q_+$ are given by 
\be
T_{U/H}^{1,2}:=T_+^{1,2}\ ,~~~
T_{U/H}^3:=\left(1+\frac{1}{N_c^2}\right)^{-1/2}\left(T_+^4-\frac{1}{N_c}T_+^3\right)\ .
\label{T_U/H}
\ee

As discussed in section \ref{case1}, the 5-dimensional $G$ gauge field $A$ is decomposed as
\be
A=A_{H}^{(+)}+A_{U/H}^{(+)}+A^{(-)}
\label{5dimA}
\ee
with
\begin{align}
&A_{H\mu}^{(+)}(x^\mu,y)=A^Q_\mu(x^\mu,y)Q_+=\left(\sum_{p=0}^\infty B^p_\mu(x^\mu)\psi_p^{\rm NN}(y)\right)Q_+\ ,\label{A^Q}\\
&A_{Hy}^{(+)}(x^\mu,y)=\left(\sum_{n=1}^\infty \varphi^n(x^\mu)\phi_n^{\rm NN}(y)\right)Q_+ ,\\
&A_{U/H\mu}^{(+)}(x^\mu,y)=\sum_{n=1}^\infty v^n_\mu(x^\mu)\psi_n^{\rm ND}(y)\ ,~~~
A_{U/Hy}^{(+)}(x^\mu,y)=\sum_{n=1}^\infty v_y^n(x^\mu)\phi_n^{\rm ND}(y)\ ,\\
&A_{\mu}^{(-)}(x^\mu,y)=\sum_{n=1}^\infty a^n_\mu(x^\mu)\psi_n^{\rm DD}(y)\ ,~~~
A_{y}^{(-)}(x^\mu,y)=\sum_{p=0}^\infty a_y^p(x^\mu)\phi_p^{\rm DD}(y)\ ,
\label{A-}
\end{align}
where $\psi_n^\Gamma$ and $\phi_n^\Gamma$ with $\Gamma={\rm NN,ND,DD}$ are the mode functions in $\Gamma$ sectors defined in section \ref{case1}.
$v^n(x^\mu)$ and $a^n(x^\mu)$ are decomposed as
\begin{align}
v_\mu^n=v_\mu^{n,i}T^i_{U/H}\ ,~~
v_y^n=v_y^{n,i}T^i_{U/H}\ ,~~
a_\mu^n=a_\mu^{n,\hat a}T_-^{\hat a}\ ,~~
a_y^p=a_y^{p,\hat a}T_-^{\hat a}\ ,
\end{align}
where $T^i_{U/H}$ ($i=1,2,3$) are defined in (\ref{T_U/H}) and $T_-^{\hat a}:={\rm diag}(t^{\hat a},-t^{\hat a})$ ($\hat a=1,2,3,4$).

As discussed in section \ref{case1}, $A_\mu^Q$ and $A_y^{(-)}$ contain zero modes $B^0_\mu$ and $a_y^0$, which are interpreted as photon and pion fields, respectively. The other modes are all massive. $v_\mu^n$ and $B_\mu^n$ ($n=1,2,\cdots$) are vector mesons ($\rho$ and $\omega$ mesons), and $a_\mu^n$ ($n=1,2,\cdots$) are axial-vector mesons ($a_1$ and $f_1$ mesons). $v_y^n$ and $a_y^n$ are the would-be NG modes that are absorbed by the vector and axial-vector meson fields to make them massive. In this way, photon, pion and all these vector and axial-vector mesons are unified in the 5-dimensional gauge field (\ref{5dimA}).
The 4-dimensional effective action with the 4-dimensional  meson and photon fields is obtained by inserting the expansions (\ref{A^Q})--(\ref{A-}) into the action (\ref{action}) and integrating over $y$.

In addition, we consider the electron field $\psi$ on the UV brane\footnote{Given the motivation discussed in Section \ref{introduction}, it may be more natural to put the electron field on a brane placed away from the UV cutoff. We leave the exploration of this possibility to future work.} with the action
\be
S_{\rm matter}=\intb{\yuv}d^4x \,
i\bar\psi\gamma^\mu(\p_\mu+iA_\mu^{\rm uv})\psi\ ,
\label{Smatter}
\ee
where the induced metric on the UV brane is assumed to be flat and
\be
A_\mu^{\rm uv}(x^\mu):= A_\mu^Q(x^\mu,\yuv)
\label{A_yuv}
\ee
is the 4-dimensional component of the 5-dimensional $H=U(1)_{\rm EM}$ gauge field $A_\mu^Q$ (\ref{A^Q}) evaluated at $y=\yuv$.

In the following, we will compare the scattering amplitudes obtained by the HLS model (\ref{eq: HLS lagrangian}) and our model (\ref{action}) to see the similarities and differences between our model and a traditional model of mesons.
For this purpose, we ignore the axial-vector mesons and consider the photon, vector mesons and pion. Furthermore, as mentioned in section \ref{HLS_review}, we focus on the leading terms in the $1/N_c$ expansion, in which (\ref{Q}) and (\ref{T_U/H}) are simplified to $Q_+=T_+^3$ and $T^3_{U/H}=T_+^4$.
It is convenient to take a gauge in which the would-be NG modes are all set to zero.
In this case, it is convenient to use the following notation:
\be
B_\mu^0=:\tilde A_\mu\ ,~~B_\mu^{n}=:\tilde\rho_\mu^{n,3}\ ,~~v_\mu^n=:\rho_\mu^{n,1}T^1_++\rho_\mu^{n,2}T^2_++\omega_\mu^n T^4_+\ ,~~a_y^0=:\pi=:\pi^aT^a_-+\eta'T^4_-
\label{fields}
\ee
for $n\ge 1$. The massless photon field $\tilde A_\mu$ and pion field $\pi$ in (\ref{fields}) are identified with those of the HLS model in section \ref{HLS_review}.
Note that the mode expansions (\ref{A^Q})--(\ref{A-}) are chosen so that the kinetic terms and the mass terms are diagonal. This is why $B_\mu^0$ and $B_\mu^n$ ($n\ge 1$) in (\ref{A^Q}) are identified with $\tilde A_\mu$ and $\tilde\rho_\mu^3$ rather than $A_\mu$ and $\rho_\mu^3$, respectively, in the effective Lagrangian (\ref{eq: HLS lagrangian}) of the HLS model.

Then, the effective action (\ref{F+F-}) becomes
\begin{align}
S_{\rm YM}^0
&=-\int d^4x
\Bigg[\sum_{p=0}^\infty\left(\frac{1}{4}(\p_\mu B_\nu^{p}-\p_\nu B_\mu^{p})^2
+\frac12 \tilde m_p^2(B_\mu^{p})^2\right)
\nn\\
&~~~~~~~
+\Tr\left(
\sum_{n=1}^\infty\left(\frac{1}{4}(\p_\mu v_\nu^{n}-\p_\nu v_\mu^{n})^2
+\frac12 m_n^2(v_\mu^{n})^2\right)
+\frac12 (\p_\mu a^0_y)^2\right)
\label{eff_action1}
\nn\\
&~~~~~~~
+i\Tr\left(
\left(\sum_{p=0}^\infty \tilde g_{p\pi\pi} B_\mu^p Q_+
+\sum_{n=1}^\infty g_{n\pi\pi} v_\mu^n\right)
[\p^\mu a_y^0,a_y^0]\right)+\cdots\Bigg]
\\
&=-\int d^4x
\Bigg[\frac{1}{4}\tilde F_{\mu\nu}^2+
\sum_{n=1}^\infty\left(\frac{1}{4}(\p_\mu \tilde \rho_\nu^{n,3}-\p_\nu \tilde\rho_\mu^{n,3})^2
+\frac12 \tilde m_n^2(\tilde\rho_\mu^{n,3})^2\right)
\nn\\
&~~~~~~~
+\sum_{n=1}^\infty\left(\frac{1}{4}(\p_\mu v_\nu^{n,i}-\p_\nu v_\mu^{n,i})^2
+\frac12 m_n^2(v_\mu^{n,i})^2\right)
+\frac12(\p_\mu \pi^{\hat a})^2
\nn\\
&~~~~~~~
-i\sum_{n=1}^\infty g_{n\pi\pi}\left(
\rho_\mu^{n,+}(\pi^-\p^\mu\pi^3-\p^\mu\pi^-\pi^3)
-\rho_\mu^{n,-}(\pi^+\p^\mu\pi^3-\p^\mu\pi^+\pi^3)
\right)
\nn\\
&~~~~~~~
-i\bigg(
\tilde g_{0\pi\pi}\tilde A_\mu+
\sum_{n=1}^\infty\tilde g_{n\pi\pi}\tilde \rho_\mu^{n,3}\bigg)
(\pi^+\p^\mu\pi^--\pi^-\p^\mu\pi^+)
+\cdots\Bigg]\ ,
\label{eff_action2}
\end{align}
where $\rho_\mu^{n,\pm}:=(\rho_\mu^{n,1}\mp i\rho_\mu^{n,2})/\sqrt{2}$
and $\tilde F_{\mu\nu}:=\p_\mu\tilde A_\nu-\p_\nu\tilde A_\mu$ is the field strength of $\tilde A_\mu$.
The mass squared $m_n^2$ and $\tilde m_p^2$ are the eigenvalues of the eigenvalue equations (\ref{eigeneq}) in the ND and NN sectors, respectively. The coupling constants $\tilde g_{p\pi\pi}$ and $g_{n\pi\pi}$ are defined as
\be
\tilde g_{p\pi\pi}=\frac{1}{g_{(5)}^2}\int_{\yir}^{\yuv}dy\,k(y)\psi_p^{\rm NN}(y)(\phi_0^{\rm DD}(y))^2\ ,~~~
g_{n\pi\pi}=\frac{1}{g_{(5)}^2}\int_{\yir}^{\yuv}dy\,k(y)\psi_n^{\rm ND}(y)(\phi_0^{\rm DD}(y))^2\ ,
\label{gBpp}
\ee
with $p=0,1,2,\cdots$; $n=1,2,3,\cdots$. Here, the normalization of the mode functions is chosen such that
\begin{align}
\langle\psi_p^{\rm NN},\psi_q^{\rm NN}\rangle_h&
=\delta_{pq}\ ,~~~
\langle\psi_p^{\rm ND},\psi_q^{\rm ND}\rangle_h
=\delta_{pq}\ ,~~~
\langle\phi_p^{\rm DD},\phi_q^{\rm DD}\rangle_k
=\delta_{pq}\ ,
\label{normalization_psiphi}
\end{align}
where the inner products $\langle~,~\rangle_h$ and $\langle~,~\rangle_k$ are defined as
\begin{align}
\langle \psi_m,\psi_n\rangle_h:=&\frac{1}{g_{(5)}^2}\int^{\yuv}_{\yir}
dy \,h(y)\psi_m\psi_n
=\frac{1}{g_{(5)}^2}\int_{\yir}^{\yuv}
dy \,\psi_m\psi_n\ ,
\\
\langle \phi_m,\phi_n\rangle_k:=&\frac{1}{g_{(5)}^2}\int_{\yir}^{\yuv}
dy \,k(y)\phi_m\phi_n
=\frac{1}{g_{(5)}^2}\int_{\yir}^{\yuv}
dy\, e^{2y/L}\phi_m\phi_n\ .
\end{align}

The coupling to the electron field (\ref{Smatter}) is written as
\begin{align}
S_{\rm matter}&=
\intb{\yuv}d^4 x\,i\bar\psi\gamma^\mu
\left(\p_\mu+i 
\sum_{p=0}^\infty e_p B_\mu^{p}\right)\psi
\nn\\
&=
\intb{\yuv}d^4 x\,i\bar\psi\gamma^\mu
\left(\p_\mu+ie_0\tilde A_\mu+
i\sum_{n=1}^\infty e_n\tilde\rho_\mu^{n,3}\right)\psi\ ,
\label{bdry_action}
\end{align}
where
\be
e_p:=\psi_p^{\rm NN}(\yuv)\ ,~~~(p=0,1,2,\cdots)\ .
\label{ep}
\ee

The zero modes $\psi_0^{\rm NN}$ and $\phi_0^{\rm DD}$ are given by (\ref{psi0}) and (\ref{phi0}) with the normalization constants $c'$ and $c$ fixed by the conditions (\ref{normalization_psiphi}). Using (\ref{hk}), we obtain
\begin{align}
\psi_0^{\rm NN}&=c'=\frac{g_{(5)}}{\sqrt{\yuv-\yir}}=e_0\ ,
\label{psi0e0}\\
\phi_0^{\rm DD}&=\frac{c}{k(y)}=\frac{\sqrt{2}g_{(5)}}{\sqrt{L\left(e^{-2\frac{\yir}{L}}-e^{-2\frac{\yuv}{L}}\right)}}\frac{1}{k(y)}\ .
\label{phi0DD}
\end{align}
Note that $e_0$ agrees with the gauge coupling $e_0$ defined in (\ref{1/e^2}), although the normalization of the gauge field and hence the value of $c'$ are different from those used in section \ref{gauge_coupling}.
The relation (\ref{psi0e0}) and (\ref{normalization_psiphi}) imply
\be
\tilde g_{0\pi\pi}=e_0\ .
\label{gB0e0}
\ee
This reproduces the structure of the gauge interaction
found in (\ref{eq: HLS lagrangian2}) with the identification $\tilde e=e_0$. 

Another useful expression for $g_{n\pi\pi}$ is obtained as follows:
\begin{align}
    g_{n\pi\pi} &= \frac{c^2}{g_{(5)}^2}\int_{\yir}^{\yuv}\frac{dy}{k(y)}
    \psi_n^\mathrm{ND}
    = -\frac{c^2}{m_n^2g_{(5)}^2}\int_{\yir}^{\yuv}\frac{dy}{k(y)h(y)}(k(y)(\psi_n^\mathrm{ND})')'\nonumber\\
    &= \frac{c^2}{m_n^2g_{(5)}^2}\left(\inty\left(\frac{1}{k(y)h(y)}\right)'k(y)(\psi_n^\mathrm{ND})'
    -\frac{1}{h(\yuv)}(\psi_n^\mathrm{ND})'(\yuv)\right)
    \nonumber\\
    &= \frac{4}{m_n^2L^2}\cdot \frac{\psi_n^\mathrm{ND}(\yir)-\frac{L}{2}\p_y\psi_n^\mathrm{ND}(\yuv)}{e^{-2\yir/L}-e^{-2\yuv/L}}\ ,
    \label{eq: g_n ND}
\end{align}
where we have used (\ref{hk}) in the final step.
Similarly, $\tilde g_{n\pi\pi}$ (with $n\ge 1$) can be written as
\begin{align}
    \tilde g_{n\pi\pi}
    = \frac{4}{\tilde m_n^2L^2}\cdot \frac{\psi_n^\mathrm{NN}(\yir)-e_n}{e^{-2\yir/L}-e^{-2\yuv/L}}\ .
    \label{eq: g_n NN}
\end{align}

The expression (\ref{psi0e0}) implies that the zero mode $\psi_0^\mathrm{NN}$ vanishes in the decoupling limit $\yuv\ra\infty$. In this limit, as we found in (\ref{wf_limit}), both $\psi_n^{\rm NN}$ and $\psi_n^{\rm ND}$ ($n\ge 1$)
are proportional to $\eta J_1(m_n\eta)$, which vanish at $y=\yuv\ra\infty$ ($\eta=\eta_{\rm UV}\ra 0$).
Therefore, in the $\yuv\ra\infty$ limit, $e_p$ for all $p\ge 0$ vanish and the fields localized at $y=\yuv$,
coupled through (\ref{bdry_action}), are completely decoupled from the QCD sector.
Since $\psi_0^{\rm NN}$ vanishes and $\psi_n^{\rm NN}$ with $n\ge 1$ approach $\psi_n^{\rm ND}$ in the $\yuv\ra\infty$ limit, the coupling constants and the masses behave as\footnote{See Appendix \ref{explicit} for the explicit expressions for these couplings.}
\begin{align}
    e_0 =\tilde g_{0\pi\pi} \to 0,~~e_n \to 0,~~\tilde g_{n\pi\pi} \to g_{n\pi\pi},~~\tilde m_n\to m_n~~
    \mathrm{as}~~\yuv\to \infty~~(n=1,2,\cdots)\ .
    \label{eq: couplings limit}
\end{align}
Furthermore, it is possible to show that $e_n/e_0^2$ ($n\ge 1$) converges to finite values in the $\yuv\ra \infty$ limit. (See (\ref{mnen}) or (\ref{enlimit})--(\ref{anlimit}).) Similar behavior is observed in the HLS approach, as (\ref{couplings}) implies that $e_\rho/\tilde e^2$ converges to a finite value in the $e\ra 0$ limit.

The $N_c$-dependence can be extracted from the $g_{(5)}$-dependence and $g_{(5)}\sim\cO(N_c^{-1/2})$. The normalization conditions (\ref{normalization_psiphi}) imply
\be
\psi_p^{\rm NN}\sim\psi_n^{\rm ND}\sim\phi_p^{\rm DD}\sim\cO(N_c^{-1/2})\ ,
\ee
and the masses and couplings are
\be
m_n\sim\tilde m_p\sim\cO(N_c^0)\ ,~~~
e_p\sim g_{n\pi\pi}\sim \tilde g_{p\pi\pi}\sim\cO(N_c^{-1/2})\ .
\label{Ndep}
\ee

\subsection{\texorpdfstring{$ee$ scattering}{e e scattering}}
\label{ee_scattering}
\begin{figure}
    \centering
    \begin{minipage}{0.3\columnwidth}
        \centering
        \includegraphics[height = 100pt]{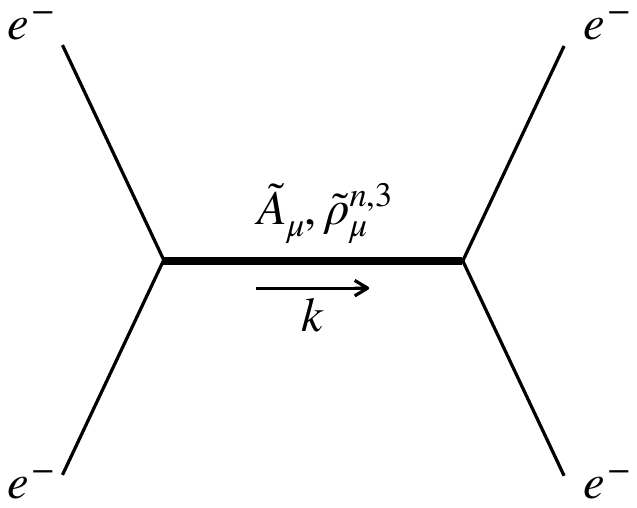}\\
        (a)
    \end{minipage}
    \hspace{24pt}
    \begin{minipage}{0.3\columnwidth}
        \centering
        \includegraphics[height = 100pt]{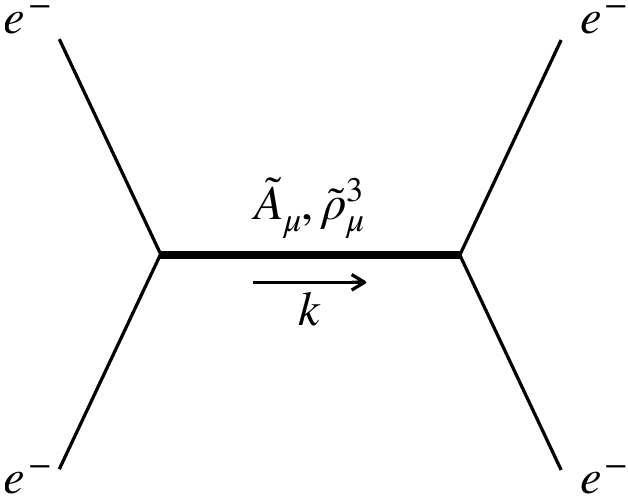}\\
        (b)
    \end{minipage}
    \caption{$e^-e^- \to e^-e^-$ scattering at tree-level: (a) is in our model, and (b) is in the HLS model.}
    \label{fig: eeee scattering}
\end{figure}

\subsubsection*{Our model}
The tree-level diagram for the scattering process $e^-e^-\to e^-e^-$, derived from the effective action \eqref{eff_action2} and \eqref{bdry_action}, is shown in Figure \ref{fig: eeee scattering} (a).
For our purpose of comparing the two models, we ignore the factors from the external lines and only consider one channel (t-channel).
The amplitude is given as
\ba
&&   \mathcal{T}_{e^-e^-\to e^-e^-}^{\textrm{(t-channel)}}=
    G_{ee}(k^2)j_e^\mu j'_{e\mu}\ ,\nn\\
&&    G_{ee}(k^2):=
    \sum_{p=0}^\infty \frac{e_p^2}{k^2+\tilde m_p^2}
    =\frac{e_0^2}{k^2}+\sum_{n=1}^\infty \frac{e_n^2}{k^2+\tilde m_n^2}\ ,
    \label{eq: eeee holo}
\ea
where $k_\mu$ is the exchanged momentum and $j_e^\mu j_{e\mu}'$ is the contribution from the external lines of $e^-$. Since the factor $j_e^\mu j_{e\mu}'$ is not important in our discussion, we will not describe it in detail.

Note that we have $\tilde m_0=0$ since the NN boundary condition allows the constant massless mode, which is regarded as the photon here. The first term of the last expression in (\ref{eq: eeee holo}) is the contribution of the photon exchange and the other terms are the hadronic contributions obtained from the exchange of $\tilde\rho_\mu^{n,3}$. As we will see in (\ref{mnen}), $e_n\sim\cO(e_0^2)$ in the $\yuv\ra\infty$ limit, which implies that the hadronic contributions are of higher order in the electromagnetic coupling $e_0$.

The amplitude (\ref{eq: eeee holo}) can also be written as
\be
G_{ee}(k^2)=G^{\rm NN}(\yuv,\yuv;k^2)\ ,
\label{eq: eeee holo2}
\ee
where $G^{\rm NN}(y,y';k^2)$ is defined by
\be
G^{\rm NN}(y,y';k^2):=
\sum_{p=0}^\infty \frac{\psi^{\rm NN}_p(y)\psi^{\rm NN}_p(y')}{k^2+\tilde m_p^2}\ .
\label{5d_prop}
\ee
The equivalence between (\ref{eq: eeee holo}) and (\ref{eq: eeee holo2}) can easily be shown by (\ref{ep}) and (\ref{eigeneq}).
The completeness relation
\be
\frac{1}{g_{(5)}^2}\sum_{p=0}^\infty\psi^{\rm NN}_p(y)\psi^{\rm NN}_p(y')=
h(y')^{-1}\delta(y-y')\ ,
\label{comp_NN}
\ee
implies that $G^{\rm NN}(y,y';k^2)$ satisfies
\be
h(y)(k^2-\Delta_y) G^{\rm NN}(y,y';k^2)=g_{(5)}^2\delta(y-y')
\label{Green}
\ee
with $\Delta_y$ being a differential operator defined as
\be
\Delta_y \psi(y):=h(y)^{-1}\p_y(k(y)\p_y\psi(y))\ .
\label{Deltay}
\ee
This means that $G^{\rm NN}(y,y';k^2)$ is a Green's function for the operator acting on $A_\mu$ in (\ref{eom:Amu}).
Therefore, $G^{\rm NN}(y,y';k^2)$ is the propagator of the 5-dimensional gauge field in the NN-sector with 4-momentum $k_\mu$ propagating from $y$ to $y'$.
(\ref{eq: eeee holo2}) shows that the amplitude (\ref{eq: eeee holo}) is given by a propagator of the massless gauge field in 5 dimensions connecting electrons localized at the UV boundary $y=\yuv$.

In terms of the 4-dimensional fields,
the bulk-to-bulk propagator (\ref{eq: eeee holo2}) is interpreted as the propagator of the photon dressed with the contributions from the hadrons. Therefore, the photon effective action obtained by integrating over hadronic degrees of freedom contains the inverse of (\ref{eq: eeee holo2}) as the kinetic term of the photon field.
In holographic QCD, the photon is treated as the external gauge field coupled with the electromagnetic current operator $J_\mu^q$ in QCD, and the effective action for the external photon field is used as the generating functional of the current correlators. Therefore, the inverse of the propagator (\ref{eq: eeee holo2}) is proportional to the current-current correlator in holographic QCD
(with the UV cut-off). The current-current correlator has been calculated using the GKP-Witten relation \cite{Gubser:1998bc,Witten:1998qj} and, for the holographic models on the AdS$_5$ background with UV/IR cutoffs, it can be written down explicitly using Bessel functions \cite{Arkani-Hamed:2000ijo,Agashe:2004rs,DaRold:2005mxj,Hirn:2005nr}:
\be
-i\int d^4 x\,e^{ikx}\langle J^q_\mu(0)J^q_\nu(x)\rangle_{\rm QCD} 
=:\left(\eta_{\mu\nu}-\frac{k_\mu k_\nu}{k^2}\right)\Pi(k^2)|_{\euv\ra 0}
\label{JJ}
\ee
with
\be
\Pi(k^2)
=-\frac{L}{g_{(5)}^2}\frac{ik}{\euv}\frac{X_{00}(ik\eir,ik\euv)}{X_{01}(ik\eir,ik\euv)}\ ,
\label{Pi0}
\ee
where, $k:=\sqrt{k^2}$ and $X_{\nu\nu'}(v,w)$ is the cross-product of the Bessel functions defined in (\ref{cross}).\footnote{$\Pi(k^2)$ here is also often written as $k^2\Pi_V(k^2)$ in the literature.}\footnote{More precisely, $\Pi(k^2)$ is divergent in the $\yuv\ra\infty$ limit and it should be regularized in holographic QCD. See \cite{Hirn:2005nr,Hong:2009jv,Leutgeb:2022cvg} and comments around (\ref{Pi2-2})
for the explicit procedure of the regularization.}
From this consideration, we find an important relation between the $ee$ scattering amplitude and the current-current correlator in QCD with the UV cut-off:
\footnote{See \cite{Agashe:2002jx} for closely related discussion. Similar consideration can also be found in \cite{Arkani-Hamed:2000ijo}, but the interpretation is slightly different. $\Pi(k^2)$ in (\ref{Pi0}) is considered as the self-energy of the dynamical gauge field, denoted as $\Sigma(q)$ in \cite{Arkani-Hamed:2000ijo}, and the inverse of the propagator, denoted as $\Pi^{-1}(q)$ in \cite{Arkani-Hamed:2000ijo}, has an additional $q^2$ term, which could be interpreted as the contribution from an additional explicit kinetic term of the gauge field localized at the boundary.}
\be
\Pi(k^2)=\frac{1}{G_{ee}(k^2)}\ .
\label{Pi3}
\ee
Here, we emphasize that $\euv$ ($\yuv$) is kept fixed.

On the other hand, in holographic QCD, $\Pi(k^2)$ is often expressed as
\be
\Pi(k^2)=k^2\sum_{n=1}^\infty\frac{g_n^2}{(k^2+m_n^2)m_n^2}\ ,
\label{Pi2}
\ee
where $g_n$ is the decay constant of the $n$-th vector meson\cite{Son:2003et,Agashe:2004rs,DaRold:2005mxj,Hirn:2005nr}. In our notation, $g_n$ is given by
\be
g_n=-\frac{1}{g_{(5)}^2}k(\yuv)\p_y\psi_n^{\rm ND}(\yuv)\ .
\label{gn}
\ee
This expression follows from the interpretation that the current-current correlator is calculated by summing up the contributions from the vector meson exchange (see section \ref{VMDeffaction}). Comparing the expression (\ref{Pi3}) with (\ref{Pi2}), we find a relation
\be
k^2\sum_{n=1}^\infty\frac{g_n^2}{(k^2+m_n^2)m_n^2}
=\left(
\sum_{p=0}^\infty \frac{e_p^2}{k^2+\tilde m_p^2}\right)^{-1}\ .
\label{key_relation}
\ee
Note here that $\tilde m_p$ ($p=0,1,2,\cdots$) in (\ref{Pi3}) and $m_n$ ($n=1,2,3,\cdots$) in (\ref{Pi2}) are masses for the vector meson fields in NN and ND-sectors, respectively.\footnote{The relation (\ref{key_relation}) can be viewed as a special case of the relation between the Green's functions for the Neumann and Dirichlet problems studied in \cite{Barvinsky:2005ms}.}
The relation (\ref{key_relation}) implies highly non-trivial relations among $e_p$, $g_n$, $\tilde m_p$, $m_n$.
We will develop an effective action that naturally reproduces the expression (\ref{Pi2}) in section \ref{VMDeffaction}, and obtain the relation (\ref{key_relation}) using it in section \ref{ee_scattering2}.
Direct proofs of the relation (\ref{key_relation}) will be given in sections \ref{sumrules} and Appendix \ref{Another}.

An immediate consequence of (\ref{key_relation}) is that
\be
\sum_{n=1}^\infty \frac{g_n^2}{m_n^4}=\frac{1}{e_0^2}\ ,
\label{gn-e0}
\ee
which is obtained by taking the $k^2\ra 0$ limit.
The left-hand side is a combination of hadronic quantities, while the right-hand side is given by the electric coupling.
One might wonder how this can be consistent with the decoupling limit $\yuv\ra\infty$,
because the right-hand side diverges, as $e_0\ra0$, 
while each term in the left-hand side converges to a finite value. In fact, one can show from an explicit calculation of the couplings (see Appendix \ref{explicit}) that the behavior of the coupling for large $n$ is changed from $g_n/m_n^2\sim \cO(n^{-1})$ to $\cO(n^{-1/2})$ in the $\yuv\ra\infty$ limit and the infinite sum in the left-hand side becomes logarithmically divergent. Note that (\ref{gn-e0}) suggests an inequality
\be
\left|e_0\frac{g_1}{m_1^2}\right|< 1\ .
\ee
The left-hand side is estimated as $\sim 0.06$ for the realistic value of the electric coupling $e_0^2\simeq 4\pi/137\simeq 0.092$, 
the decay constant and mass for the $\rho$ meson:
$g_1\simeq 0.12$ GeV$^2$ and $m_1\simeq 0.775$ GeV, and this inequality is easily satisfied.

Using the relation (\ref{gn-e0}), $\Pi(k^2)$ is also written as
\be
\Pi(k^2)=\frac{k^2}{e_0^2}+\Sigma(k^2)
\label{Pi2-2}
\ee
with
\be
\Sigma(k^2)=
-k^4\sum_{n=1}^\infty\frac{g_n^2}{(k^2+m_n^2)m_n^4}
\ .
\label{Sigma}
\ee
Then, from the relation (\ref{Pi3}), we have
\be
G_{ee}(k^2)=\frac{e_0^2}{k^2}
-\frac{e_0^2}{k^2}\Sigma(k^2)\frac{e_0^2}{k^2}
+\frac{e_0^2}{k^2}\Sigma(k^2)\frac{e_0^2}{k^2}\Sigma(k^2)\frac{e_0^2}{k^2}
+\cdots\ ,
\ee
and hence $\Sigma(k^2)$ corresponds to the self-energy of the electromagnetic gauge field. Since $\Sigma(k^2)$ converges in the $\yuv\ra\infty$ limit, and the first term in (\ref{Pi2-2}) can be regarded as the contribution from the counter term in holographic renormalization\footnote{One could choose the counter term such that its contribution is $k^2(e_0^{-2}+\gamma)$, where $\gamma$ is an arbitrary finite constant. The freedom to choose $\gamma$ corresponds to the scheme dependence of holographic renormalization.} \cite{Bianchi:2001kw,Skenderis:2002wp}, $\Sigma(k^2)|_{\yuv\ra\infty}$  is considered to be a renormalized version of $\Pi(k^2)$ in holographic QCD.\cite{Hirn:2005nr,Hong:2009jv,Leutgeb:2022cvg}

\subsubsection*{Comparison with HLS}
Expanding the traces in \eqref{eq: HLS lagrangian}, one finds that the tree-level contribution to $e^-e^-\to e^-e^-$ in the HLS model is simply the propagation of $\tilde A_\mu$ and $\tilde \rho^3_\mu$ as in Figure \ref{fig: eeee scattering} (b).
The coupling of each field to the electron can be read from the Dirac term in \eqref{eq: HLS lagrangian2}.
So, the amplitude in t-channel is given by
\begin{align}
    &\mathcal{T}_{e^-e^-\to e^-e^-}^\mathrm{HLS\,\textrm{(t-channel)}} 
    =G_{ee}^{\rm HLS}(k^2)j_e^\mu j_{e\mu}'\ ,\nn\\
    &G_{ee}^{\rm HLS}(k^2):=\frac{\tilde e^2}{k^2} +\frac{e_\rho^2}{k^2+\tilde m_{\rho}^2}\ .
    \label{eq: eeee HLS}
\end{align}
We see that \eqref{eq: eeee holo} and \eqref{eq: eeee HLS} have the same form, while the former consists of an infinite tower.
Note that each of them contains a single massless pole induced by the photon exchange.

We can also calculate this amplitude using the propagators of $A_\mu$ and $\rho_\mu^3$ rather than $\tilde A_\mu$ and $\tilde\rho_\mu^3$. As we have seen in (\ref{HLS_mass}), $A_\mu$ has a mass term with mass squared $af_\pi^2 e^2$, and the coefficient of the mixing term is given by $m_\rho^2 e/g=af_\pi^2eg$. Then, summing up all the relevant tree-level diagrams, the amplitude can be written as
\be
G_{ee}^{\rm HLS}(k^2)
=\frac{e^2}{k^2+af_\pi^2e^2}\left(1+Y+Y^2+\cdots\right)
=\frac{1}{k^2\left(e^{-2}+\frac{af_\pi^2}{k^2+m_\rho^2}\right)}\ ,
\label{eq: eeee HLS2}
\ee
where
\be
Y:=\frac{e^2}{k^2+af_\pi^2 e^2}\frac{a^2f_\pi^4g^2}{k^2+m_\rho^2}\ .
\label{YHLS}
\ee
One can easily verify that (\ref{eq: eeee HLS}) and (\ref{eq: eeee HLS2}) are the same. The denominator of the last expression in (\ref{eq: eeee HLS2}) is analogous to (\ref{Pi2}).

\subsection{\texorpdfstring{$\pi\pi$ scattering}{pi pi scattering}}
\subsubsection*{Our model}

Let us first consider the scattering of $\pi^-(k_1)\pi^-(k_2)\ra\pi^-(k_3)\pi^-(k_4)$, where $k_i$ ($i=1,2,3,4$) represent the momenta of these particles directed towards the vertices, in the t-channel. The relevant diagram is the same as in Figure \ref{fig: eeee scattering} with $e^-$ replaced by $\pi^-$. The amplitude is given by 
\begin{align}
    &\mathcal{T}_{\pi^-\pi^-\to\pi^-\pi^-}^{\textrm{(t-channel)}}
    = -(k_1-k_3)\cdot(k_2-k_4) G_{\pi\pi}(k^2)=(s-u)G_{\pi\pi}(k^2)\ ,
    \nn\\
    &G_{\pi\pi}(k^2)=\sum_{p=0}^\infty \frac{\tilde g_{p\pi\pi}^2}{k^2+\tilde m_p^2}
    =\frac{e_0^2}{-t}+\sum_{n=1}^\infty \frac{\tilde g_{n\pi\pi}^2}{\tilde m_n^2-t}\ ,
    \label{eq: p+p- holo}
\end{align}
where $s := -(k_1 + k_2)^2$, $t:=-k^2=-(k_1+k_3)^2$, and $u:= -(k_1+k_4)^2$ are the Mandelstam variables and we have used (\ref{gB0e0}) in the last equality.

Similarly to (\ref{eq: eeee holo}), there is a massless pole due to photon exchange. 
Although this massless pole vanishes in the $\yuv\ra\infty$ limit, the contribution from vector mesons remains finite, unlike the $ee$ scattering considered in the previous subsection.

The amplitude (\ref{eq: p+p- holo}) can also be written in terms of the propagator (\ref{5d_prop}) of the 5-dimensional gauge field.
Using (\ref{gBpp}), (\ref{5d_prop}), (\ref{comp_NN}) and (\ref{phi0DD}), we obtain
\begin{align}
\mathcal{T}_{\pi^-\pi^-\to\pi^-\pi^-}^{\textrm{(t-channel)}}
&=\frac{s-u}{g_{(5)}^4}\int_{\yir}^{\yuv}dy \int_{\yir}^{\yuv}dy'\,
k(y)(\phi_0^{\rm DD}(y))^2k(y')(\phi_0^{\rm DD}(y'))^2\sum_{p=0}^\infty \frac{\psi_p^{\rm NN}(y)\psi_p^{\rm NN}(y')}{k^2+\tilde m_p^2}
\nn\\
&=\frac{4(s-u)}{\left(e^{-2\frac{\yir}{L}}-e^{-2\frac{\yuv}{L}}\right)^2}\int_{\yir}^{\yuv}\frac{dy}{Lk(y)} \int_{\yir}^{\yuv}\frac{dy'}{Lk(y')}G^{\rm NN}(y,y';k^2)\ .
\end{align}

The amplitude for the scattering $\pi^a(k_1)\pi^b(k_2)\ra\pi^c(k_3)\pi^d(k_4)$ is obtained as follows.
The relevant part of the effective Lagrangian is now
\begin{align}
    \mathcal{L} =& -\frac{1}{2}(\partial_\mu\pi^a)^2 - \frac{1}{4}\tilde F_{\mu\nu}^2- \frac{1}{4}(\partial_\mu\tilde\rho^{n,a}_\nu- \partial_\nu\tilde\rho^{n,a}_\mu)^2 - \frac{1}{2} m_n^2 (\tilde\rho^{n,a}_{\mu})^2 - \frac{1}{2}\Delta m_n^2 (\tilde\rho^{n,3}_\mu)^2\nonumber\\
    &-\epsilon^{abc}g_{n\pi\pi} \tilde\rho_\mu^{n,a}\pi^b\partial^\mu\pi^c 
    - \left(
        e_0\tilde A_\mu + \Delta g_{n\pi\pi} \tilde\rho^{n,3}_{\mu}
    \right)
    (\pi^1\partial^\mu \pi^2 - \pi^2\partial^\mu \pi^1)\ ,\label{eq: pipi lagrangian}
\end{align}
where contractions and sums are implicitly taken with $n$ running over positive integers. Here, we have used the notation $(\tilde\rho_\mu^{n,a}):=(\rho_\mu^{n,1},\rho_\mu^{n,2},\tilde\rho_\mu^{n,3})$, and $\Delta m_n^2$ and $\Delta g_{n\pi\pi}$ are defined as
\begin{align}
    \Delta m_n^2 := \tilde m_n^2 - m_n^2\ ,\qquad
    \Delta g_{n\pi\pi}:= \tilde g_{n\pi\pi}-g_{n\pi\pi}\ .
\end{align}

In the $\yuv\to\infty$ limit, $e_0$, $\Delta m_n^2$ and $\Delta g_{n\pi\pi}$ vanish, and the $U(2)_V$ symmetry is restored due to \eqref{eq: couplings limit}.
This symmetry acts simultaneously on $\pi^a$ and $\tilde\rho_\mu^{n,a}$ as the adjoint representation, which induces the symmetry with respect to the $SO(3)$ rotation acting on the indices $a=1,2,3$.
In this limit, the amplitude for the scattering $\pi^a\pi^b\to \pi^c\pi^d$ respects the $SO(3)$ symmetry and it can be written as
\be
\mathcal{T}_{\pi^a\pi^b\to\pi^c\pi^d}=\delta_{ab}\delta_{cd}A(s,t,u)+\delta_{ac}\delta_{bd}A(t,s,u)+\delta_{ad}\delta_{bc}A(u,t,s) .
\label{Astu}
\ee
This is completely determined by a single function $A(s,t,u)(=A(s,u,t))$, which is fixed by calculating just one example, e.g., $\pi^1\pi^1\ra\pi^2\pi^2$.

When $\yuv$ is finite, the $SO(3)$ symmetry is lost, but all we have to do is to include the corrections due to $\Delta m_n^2$, $e_0$ and $\Delta g_{n\pi\pi}$ in the effective Lagrangian (\ref{eq: pipi lagrangian}). Thereby, the amplitude that has all the necessary information is that of $\pi^1\pi^1\to \pi^2\pi^2$, so let us focus on calculating it.
\begin{figure}
    \centering
    \includegraphics[height = 100pt]{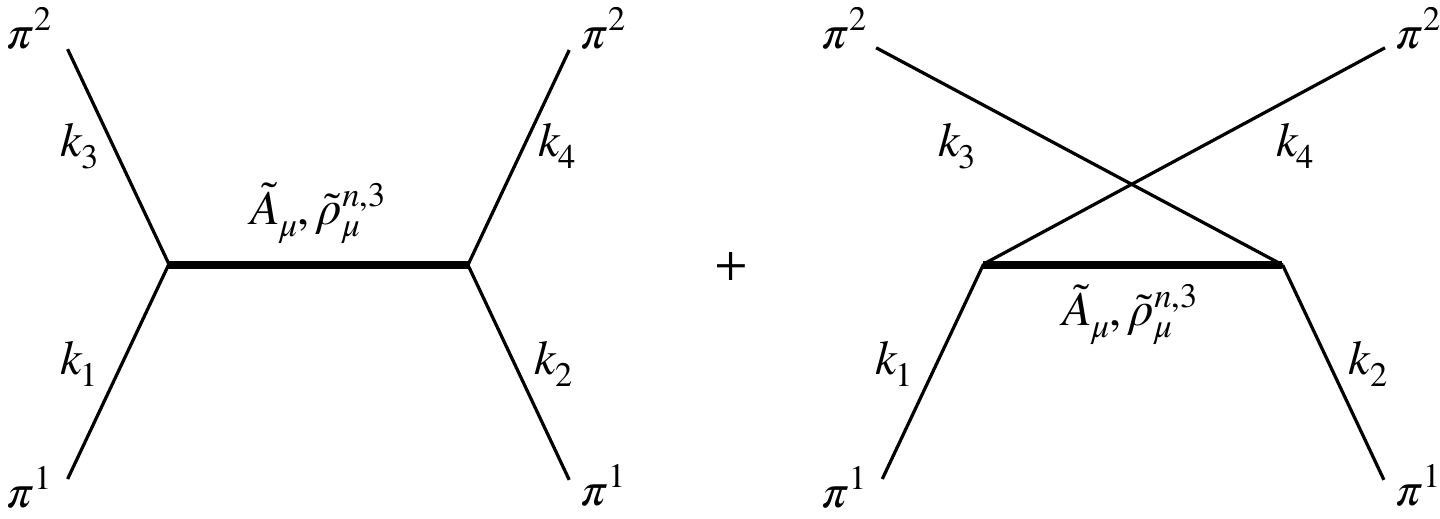}\\ (a)\\[24pt]
    \includegraphics[height = 100pt]{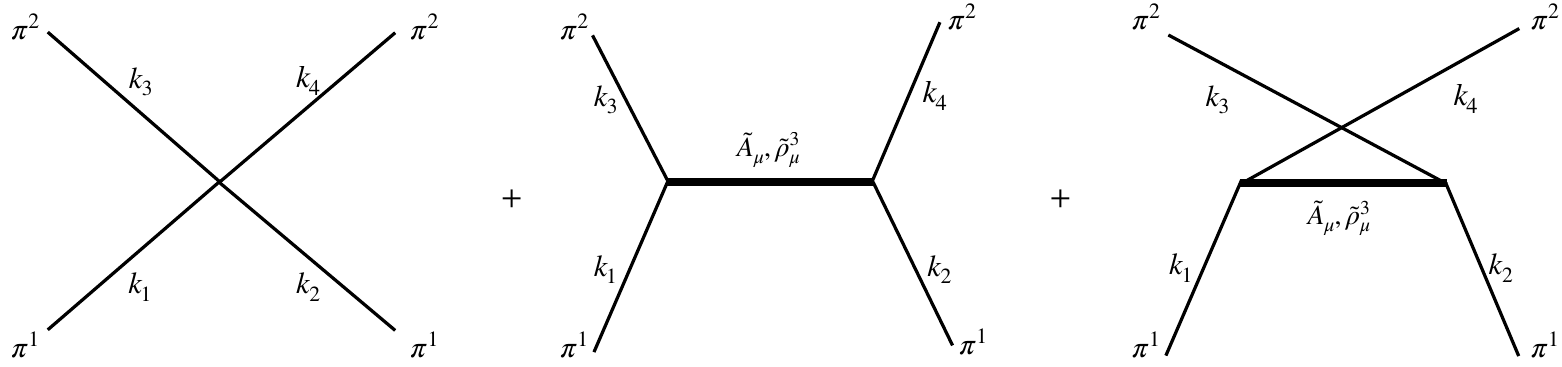}\\ (b)
    \caption{$\pi^1\pi^1 \to \pi^2\pi^2$ scattering at tree-level: (a) is in our model, and (b) is in the HLS model. Momenta are assigned towards vertices.}
    \label{fig: pppp scattering}
\end{figure}
The diagram is depicted in Figure \ref{fig: pppp scattering} (a) and its contribution is given as
\begin{align}
    \mathcal{T}_{\pi^1\pi^1\to\pi^2\pi^2}
    &=- e_0^2\left(\frac{u-s}{-t}+\frac{t-s}{-u}\right)\nn\\
    &~~~ - \sum_{n=1}^\infty(g_{n\pi\pi} + \Delta g_{n\pi\pi})^2\left(\frac{u-s}{m_n^2 + \Delta m_n^2-t}+\frac{t-s}{m_n^2+ \Delta m_n^2-u}\right),\label{eq: pppp holo}
\end{align}
with $s := -(k_1 + k_2)^2$, $t:= -(k_1+k_3)^2$, and $u:= -(k_1+k_4)^2$.
The amplitudes for other combinations can easily be calculated. For example, the amplitudes for $\pi^2\pi^2\to\pi^3\pi^3$ or $\pi^3\pi^3\to\pi^1\pi^1$ are obtained from (\ref{eq: pppp holo}) by formally setting $e_0$, $\Delta g_{n\pi\pi}$, and $\Delta m_n^2$ to zero.\footnote{
This is different from taking $\yuv\to \infty$, since $m_n$ and $g_{n\pi\pi}$ are also affected by the position of the UV brane.}
The expression of \eqref{eq: pppp holo} in the limit $\yuv\to \infty$ is now obvious from \eqref{eq: couplings limit}:
\begin{align}
    \mathcal{T}_{\pi^1\pi^1\to\pi^2\pi^2}\ra A(s,t,u)=-\sum_{n=1}^\infty g_{n\pi\pi}^2\left(\frac{u-s}{m_n^2-t}+\frac{t-s}{m_n^2-u}\right)\qquad
    \mathrm{as}
    \quad
    \yuv\to \infty\ .
    \label{A_holo}
\end{align}

It is known that the $\pi\pi$ scattering amplitude in the chiral limit of QCD should behave as
\be
A(s,t,u)\approx \frac{s}{f_\pi^2}
\label{low}
\ee
at low energies (up to a phase factor).\cite{Weinberg:1966kf}
This behavior can be obtained from the $\pi^4$ term in the chiral Lagrangian. However, in our effective action (\ref{eff_action2}), the $\pi^4$ term does not exist and the behavior (\ref{low}) is recovered entirely from the vector meson exchange diagrams, as it was shown in \cite{Sakai:2005yt} in the context of holographic QCD.\footnote{See also \cite{Hoyos:2022ptd} for recent discussion on the relation between the chiral Lagrangian and holographic QCD.}
In fact, in the low energy regime, $|s|,|t|,|u|\ll m_n^2$, (\ref{A_holo}) is approximated as
\begin{align}
    \mathcal{T}\approx 3s\sum_{n=1}^\infty\frac{g_{n\pi\pi}^2}{m_n^2}\ ,
\end{align}
where we have used $s+t+u=0$. The equivalence between this expression and (\ref{low}) can be shown by using the following sum rule
\be
\sum_{n=1}^\infty\frac{g_{n\pi\pi}^2}{m_n^2}=\frac{1}{3f_\pi^2}
\label{sum_rule}
\ee
found in \cite{DaRold:2005mxj,Sakai:2005yt}.
This sum rule can be shown by using the completeness relation for the ND sector:
\be
\frac{1}{g_{(5)}^2}\sum_{n=1}^\infty\psi^{\rm ND}_n(y)\psi^{\rm ND}_n(y')=
h(y')^{-1}\delta(y-y')\ .
\label{comp_ND}
\ee

Let us demonstrate the derivation of (\ref{sum_rule}) by showing an analogous sum rule for $\tilde g_{n\pi\pi}$:
\be
\sum_{n=1}^\infty\frac{(\tilde g_{n\pi\pi}-e_n)^2}{\tilde m_n^2}=\frac{1}{3f_\pi^2}\ ,
\label{sum_rule2}
\ee
where $f_\pi$ is given by (\ref{f_pi}) with $d=4$:
\be
f_\pi^2=\frac{1}{g_{(5)}^2}\left(\int_{\yir}^{\yuv}\frac{dy}{k(y)}\right)^{-1}\ .
\ee
To show this, first note that $\tilde g_{p\pi\pi}$  and $g_{n\pi\pi}$ (\ref{gBpp}) can be written as
\be
\tilde g_{p\pi\pi}=e_p+\frac{\tilde m_p^2}{2\alpha}\inty\,h(y)(1-\hat\psi_0^2)\psi_p^{\rm NN},~~
g_{n\pi\pi}=\frac{m_n^2}{2\alpha}\inty\,h(y)(1-\hat\psi_0^2)\psi_n^{\rm ND}\ ,
\label{gBpp2}
\ee
where
\be
\hat\psi_0(y):=\alpha\int_{\yir}^y\frac{dy'}{k(y')}\ ,~~~
\alpha:=\left(\int_{\yir}^{\yuv} \frac{dy}{k(y)}\right)^{-1}
=g_{(5)}^2f_\pi^2\ .
\ee
$\hat\psi_0$ satisfies $\hat\psi_0(\yir)=0$, $\hat\psi_0(\yuv)=1$ and $\hat\psi_0'(y)=\alpha/k(y)$.
(\ref{gBpp2}) can be shown by using the eigenvalue equation (\ref{eigeneq}) and integrating by parts:
\begin{align}
    \tilde g_{p\pi\pi} &=
    \inty\hat\psi_0'\psi^\mathrm{NN}_p
    =e_p-\inty\hat\psi_0(\psi^\mathrm{NN}_p)'
    =e_p -\frac{1}{2\alpha}\inty k(y)(\hat\psi_0^2-1)'(\psi^\mathrm{NN}_p)'\nonumber\\
    &=e_p+ \frac{1}{2\alpha}\inty(\hat\psi_0^2-1)(k(y)(\psi^\mathrm{NN}_p)')'
    = e_p+\frac{\tilde m_p^2}{2\alpha}\inty h(y)(1-\hat\psi_0^2) \psi_p^\mathrm{NN}\ .
    \label{gBpp3}
\end{align}
The derivation of the second equation of (\ref{gBpp2}) is similar, but the boundary term does not appear because of the boundary condition $\psi_p^{\rm ND}(\yuv)=0$.
Then, using these relations, we find
\begin{align}
\sum_{n=1}^\infty\frac{(\tilde g_{n\pi\pi}-e_n)^2}{\tilde m_n^2}&=
-\frac{1}{2\alpha}\sum_{p=0}^\infty\inty\hat\psi_0(\psi_p^{\rm NN})'\int_{\yir}^{\yuv}dy'\,h(y')(1-\hat\psi_0^2)\psi_p^{\rm NN}
\nn\\
&=
-\frac{g_{(5)}^2}{2\alpha}
\inty\int_{\yir}^{\yuv}dy'\,\hat\psi_0(y)\delta'(y-y')(1-\hat\psi_0^2(y'))
\nn\\
&=
\frac{g_{(5)}^2}{2\alpha}
\inty\hat\psi_0'(1-\hat\psi_0^2)
=\frac{g_{(5)}^2}{3\alpha}=\frac{1}{3f_\pi^2}\ .
\label{derivation}
\end{align}
Here, we have used the fact that the $p=0$ term in the first line does not contribute, because the zero mode $\psi_0^{\rm NN}$ is constant,
and the completeness relation (\ref{comp_NN}) to obtain the expression in the second line.

It is easy to see that (\ref{sum_rule2}) reduces to (\ref{sum_rule}) in the $\yuv\ra\infty$ limit (\ref{eq: couplings limit}). In fact, the sum rule (\ref{sum_rule}) holds even when $\yuv$ is finite, as it follows from the derivation (\ref{derivation}) with $\psi_n^{\rm NN}$ replaced by $\psi_n^{\rm ND}$.

\subsubsection*{Comparison with HLS}

Let us introduce $\tilde \rho_\mu := (\rho^1_\mu,\rho^2_\mu,\tilde \rho^3_\mu)$ for convenience.
Written in terms of tilde fields, the relevant part of \eqref{eq: HLS lagrangian} 
(see also (\ref{eq: HLS lagrangian2})and (\ref{couplings}))
is as follows:
\begin{align}
    \mathcal{L}_\mathrm{HLS}
    =
    &-\frac{1}{4}\tilde F_{\mu\nu}^2 - \frac{1}{4} (\tilde V_{\mu\nu}^a)^2 - \frac{1}{2}(\partial_\mu\pi^a)^2 - \frac{1}{2}m_{\rho}^2(\tilde\rho_\mu^a)^2 - \frac{1}{2}\Delta m_\rho^2(\tilde\rho_\mu^3)^2 \nonumber\\
    &+\frac{4-3a}{24f_\pi^2}\epsilon^{abc}\epsilon^{dec}(\partial_\mu \pi^a)\pi^b (\partial^\mu \pi^d)\pi^e
    -g_{\rho\pi\pi}\epsilon^{abc}\tilde\rho_\mu^a \pi^b\partial^\mu\pi^c\nonumber\\
    &-\left(\tilde e \tilde A_\mu + \Delta g_{\rho\pi\pi} \tilde\rho_\mu^3\right)(\pi^1\partial^\mu \pi^2 - \pi^2 \partial^\mu \pi^1)\ ,
\end{align}
    where $\Delta m_\rho^2$ and $\Delta g_{\rho\pi\pi}$ are defined as
\begin{align}
    \Delta m_\rho^2 &:= \tilde m_{\rho}^2 - m_\rho^2\
    =af_\pi^2 e^2\ ,\quad
    \Delta g_{\rho\pi\pi} := \tilde g_{\rho\pi\pi}-g_{\rho\pi\pi}
    =\frac{(a-2)e^2+ag(g-\sqrt{e^2+g^2})}{2\sqrt{e^2+g^2}}\ .
\end{align}
$\Delta m_\rho^2$ and $\Delta g_{\rho\pi\pi}$ vanish when the electric charge $e$ is set to zero.
The Lagrangian is of the same form as \eqref{eq: pipi lagrangian}, except the pion 4-point vertex.
We see that $SO(3)$ symmetry discussed around (\ref{Astu}) is restored with vanishing $e$, and only the contributions of $\tilde A_\mu$ and $\tilde\rho_\mu^3$ need to be carefully treated to include the corrections due to the electromagnetic interaction.

Therefore, our interest is again $\pi^1\pi^1 \to \pi^2\pi^2$.
The diagrams to be calculated are those in Figure \ref{fig: pppp scattering} (b)
and the amplitude is
\begin{align}
    \mathcal{T}_{\pi^1\pi^1\ra\pi^2\pi^2}^\mathrm{HLS} &= \left(1-\frac{3a}{4}\right)\frac{s}{f_\pi^2}-\tilde e^2\left(\frac{u-s}{-t}+\frac{t-s}{-u}\right) \nonumber\\
    &~~~-\left(g_{\rho\pi\pi}+\Delta g_{\rho\pi\pi}\right)^2\left(\frac{u-s}{m_\rho^2 + \Delta m_\rho^2-t}+\frac{t-s}{m_\rho^2+ \Delta m_\rho^2-u}\right).
    \label{eq: pppp HLS}
\end{align}
The other types of $\pi\pi\ra\pi\pi$ scattering can be treated in the same way, as explained in the holographic case above.

The structure of the amplitude (\ref{eq: pppp HLS}) is similar to (\ref{eq: pppp holo}). Apart from the fact that the holographic result (\ref{eq: pppp holo}) contains contributions from an infinite tower of vector mesons, the major difference is the existence of the first term in (\ref{eq: pppp HLS}) that comes from the $\pi^4$ coupling in (\ref{eq: HLS lagrangian}). Therefore, the amplitude (\ref{eq: pppp holo}) resembles (\ref{eq: pppp HLS}) with $a=4/3$, though our model has the property of VMD that is realized for $a=2$, as discussed in section \ref{VMD}.
Note that the low energy behavior (\ref{low}) is reproduced from the $e\ra 0$ limit of the above result (\ref{eq: pppp HLS}) for any $a$, as one finds
\begin{align}
\mathcal{T}_{\pi^1\pi^1\to\pi^2\pi^2}^\mathrm{HLS} \approx
    \left(1-\frac{3a}{4}\right)\frac{s}{f_\pi^2}+\frac{3g_{\rho\pi\pi}^2 s}{m_\rho^2}
    = \frac{s}{f_\pi^2}\ ,\label{eq: pppp HLS low}
\end{align}
recalling $m_\rho^2 = ag^2f_\pi^2$ and $g_{\rho\pi\pi}=ag/2$.

\subsection{\texorpdfstring{$e\pi$ scattering}{e pi scattering}}

\begin{figure}
    \centering
    \begin{minipage}{0.3\columnwidth}
        \centering
        \includegraphics[height = 100pt]{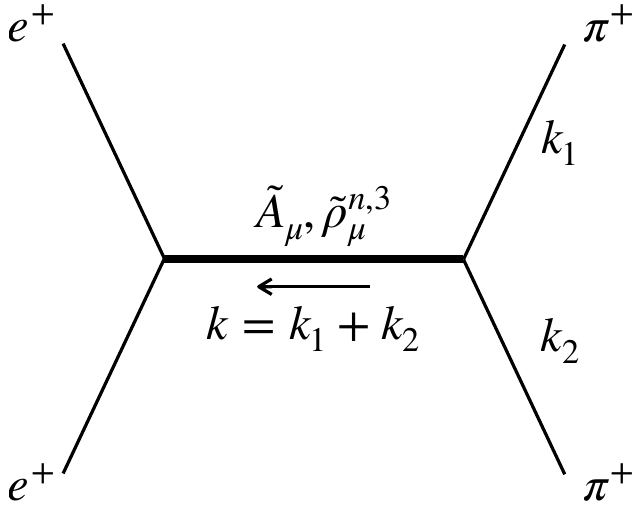}\\
        (a)
    \end{minipage}
    \hspace{36pt}
    \begin{minipage}{0.3\columnwidth}
        \centering
        \includegraphics[height = 100pt]{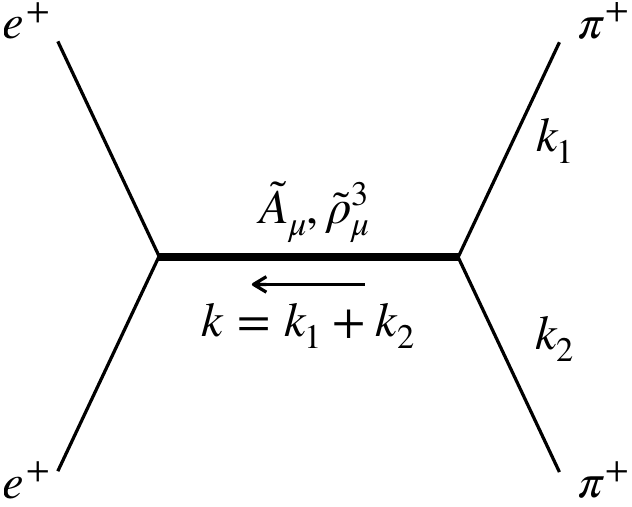}\\
        (b)
    \end{minipage}
    \caption{$e^+\pi^+\to e^+\pi^+$ scattering at tree-level: (a) is in our model, and (b) is in the HLS model.}
    \label{fig: eepp scattering}
\end{figure}

Next, we consider $e^+\pi^+\to e^+\pi^+$ scattering. The relevant diagrams are shown in Figure \ref{fig: eepp scattering}.
It turns out that the amplitude is of the form
\begin{align}
    \mathcal{T}_{e^+\pi^+\to e^+\pi^+} = \frac{1}{k^2}F(k^2)(k_2-k_1)_\mu j_e^\mu\ ,
    \label{epi0}
\end{align}
where $k_1^\mu$ and $k_2^\mu$ are the momenta (directed towards the vertex) of the initial and final $\pi^+$, respectively,
$k^\mu:=k_1^\mu+k_2^\mu$ is the exchanged momentum, the factor $j_e^\mu=\bar v(k_3) \gamma^\mu v(k_4)$ is the contribution from the external lines of $e^+$, whose details are not important here, and $F(k^2)$ is a function of $k^2$ to be determined.
Because the main contribution to the amplitude (\ref{epi0}) in the $k^2\to 0$ limit is from the photon exchange, which gives the $1/k^2$ factor, $\lim_{k\ra 0} F(k^2)$ converges to the electric charge squared.
In the decoupling limit, where the electromagnetic interactions are turned off, $F(k^2)/F(0)$ coincides with the pion electromagnetic form factor, which encodes the charge distribution of the charged pion.

\subsubsection*{Our model}

Using the interaction terms in the action (\ref{eff_action2}) and (\ref{bdry_action}),
the diagram in Figure \ref{fig: eepp scattering} is calculated as
\begin{align}
    &\mathcal{T}_{e^+\pi^+\to e^+\pi^+} = 
    G_{e\pi}(k^2)
    (k_2-k_1)_\mu j_e^\mu\ ,\nn\\
    &G_{e\pi}(k^2):=\sum_{p=0}^\infty\frac{e_p\tilde g_{p\pi\pi}}{k^2+\tilde m_p^2}=
    \frac{e_0^2}{k^2}+\sum_{n=1}^\infty\frac{e_n\tilde g_{n\pi\pi}}{k^2+\tilde m_n^2}\ ,
    \label{epi}
\end{align}
where we have used (\ref{gB0e0}) and $\tilde m_0=0$. 
It can also be written with the 5-dimensional propagator (\ref{5d_prop}) as
\be
G_{e\pi}(k^2)
= \frac{c^2}{g_{(5)}^2}\sum_{p=0}^\infty\psi^\mathrm{NN}_p(\yuv)\int_{\yir}^{\yuv}\frac{dy}{k(y)}\frac{1}{k^2+\tilde m_p^2}\psi^\mathrm{NN}_p(y)
=\frac{c^2}{g_{(5)}^2}\int_{\yir}^{\yuv}\frac{dy}{k(y)} G^{\rm NN}(y,\yuv;k^2)\ ,
\ee
which follows from the definition of the couplings (\ref{gBpp}) and (\ref{ep}), and the expression for the zero mode (\ref{phi0}).

Then, the factor $F(k^2)$ in (\ref{epi0}) is
\begin{align}
F(k^2) =k^2 G_{e\pi}(k^2)
    =\left(\sum_{p=0}^\infty e_p\tilde g_{p\pi\pi}\right)
    -\sum_{n=1}^\infty\frac{e_n\tilde g_{n\pi\pi}\tilde m_n^2}{k^2 + \tilde m_n^2}\ .
    \label{F_our}
\end{align}
The infinite sum in the parentheses in (\ref{F_our}) can be performed as follows:
\begin{align}
    \sum_{p=0}^\infty e_p\tilde g_{p\pi\pi} &= \frac{c^2}{g_{(5)}^2}\sum_{p=0}^\infty\psi^\mathrm{NN}_p(\yuv)\int_{\yir}^{\yuv}\frac{dy}{k(y)}\psi^\mathrm{NN}_p(y)=\frac{c^2}{k(\yuv)h(\yuv)}\nn\\
    &
    =\frac{2g_{(5)}^2}{L(e^{2(\yuv-\yir)/L}-1)}
    =e_0^2 \frac{2(\yuv-\yir)}{L(e^{2(\yuv-\yir)/L}-1)}\ ,
    \label{eq: first ep}
\end{align}
where we have used the completeness relation (\ref{comp_NN}),\footnote{
As $g_{(5)}^{-2}\sum_{q}\psi^\mathrm{NN}_{q}(\yuv)\int dy\, \psi^\mathrm{NN}_q(y)\psi^\mathrm{NN}_p(y) = \psi^\mathrm{NN}_p(\yuv)$ from \eqref{normalization_psiphi}, we should interpret $\psi^\mathrm{NN}_p(\yuv)$ in \eqref{eq: first ep} rather as $\psi^\mathrm{NN}_p(\yuv-0)$ when using the completeness relation (\ref{comp_NN}).}

As we will show in (\ref{mnen}) (See also Appendix \ref{explicit}), $e_n/e_0^2$ ($n\ge 1$) converges to a finite value in the $\yuv\to\infty$ limit. Let us define
\be
\alpha_n:=\lim_{\yuv\to\infty}\left(- \frac{e_n}{e_0^2}\right)\ ,~~~
(n=1,2,3,\cdots)\ .
\label{alpha}
\ee
Then, (\ref{eq: first ep}) and (\ref{eq: couplings limit}) imply
\be
F^0_\pi(k^2):=\lim_{\yuv\to\infty} e_0^{-2}F(k^2)=
 \sum_{n=1}^\infty
    \frac{\alpha_n m_n^2 g_{n\pi\pi}}{k^2 + m_n^2}\Big|_{y\ra\yuv}\ .
    \label{ff_holo}
\ee
Note that (\ref{eq: first ep}) implies a sum rule
\be
\sum_{n=1}^\infty \alpha_n g_{n\pi\pi}|_{y\ra\yuv}=1\ ,
\ee
and hence $F^0_\pi(k^2)$ is normalized as
\be
F^0_\pi(0)=1\ .
\label{F0normalize}
\ee

As mentioned in the paragraph below (\ref{epi}), (\ref{ff_holo}) should agree with the electromagnetic form factor for the pion.
It was shown in \cite{Son:2003et,Sakai:2005yt,Hirn:2005nr} that the pion form factor, in our notation, takes the form
\begin{align}
    F_\pi(k^2) := \sum_{n=1}^\infty \frac{g_n g_{n\pi\pi}}{k^2 + m_{n}^2}\ ,
    \label{Fpi}
\end{align}
where $g_n$ is defined in (\ref{gn}). Therefore, we expect
\be
\lim_{\yuv\ra\infty} F_\pi(k^2) =F_\pi^0(k^2)\ .
\label{Fpilimit}
\ee
This suggests that $\alpha_nm_n^2$ approaches $g_n$ in the $\yuv\ra\infty$ limit.
In section \ref{epi2} (see also section \ref{sumrules}), we will obtain another expression for the $e\pi$ scattering amplitude (\ref{epi}) that shows (\ref{Fpilimit}) is indeed satisfied.

\subsubsection*{Comparison with HLS}

In the $e\pi$ scattering, the diagrammatic structure is the same as that for the holographic model (see figure \ref{fig: eepp scattering}-(b)).
The amplitude is written as in (\ref{epi}) with
$F(k^2)$ given by
\begin{align}
    F_\mathrm{HLS}(k^2)&=\tilde e^2+k^2\frac{e_\rho\tilde g_{\rho\pi\pi}}{k^2+\tilde m_\rho^2}\nn\\
&=e^2\left( 1- \frac{a}{2} 
    + \left(
        \frac{a}{2} - \frac{e^2}{g^2+e^2}\right)\frac{\tilde m_\rho^2}{k^2 + \tilde m_\rho^2}
        \right)\ ,
\end{align}
where we have used (\ref{couplings}).

The pion electromagnetic form factor is 
\be
F_\pi^{\rm HLS}(k^2)
:=\lim_{e\ra0} \tilde e^{-2}F_\mathrm{HLS}(k^2)=
 \left(1- \frac{a}{2}\right)+\frac{a}{2}\frac{m_\rho^2}{k^2 + m_\rho^2}\ .
\ee
In particular, when the parameter $a$ is chosen as $a=2$, this becomes
\be
F_\pi^{\rm HLS}(k^2)=\frac{m_\rho^2}{k^2 + m_\rho^2}\ .
\label{ff_VMD}
\ee
In fact, it is known that $a\approx 2$ is the phenomenologically favored value.\footnote{See, e.g., \cite{Bando:1987br,Harada:2003jx} for reviews.} This corresponds to the case in which the HLS model exhibits VMD. In this case, the $A_\mu \pi\pi$ coupling vanishes in (\ref{eq: HLS lagrangian}) and the interaction between the pion and the electromagnetic gauge field $A_\mu$ is mediated by the vector meson exchange.
The result (\ref{ff_holo}) in our holographic model is a natural generalization of (\ref{ff_VMD}) with an infinite tower of vector mesons.

\section{Comments on the vector meson dominance}
\label{VMD}

It has been argued since the 1960s that the interaction between hadrons and photons is dominated by vector meson exchange.\cite{Sakurai:1960ju,Sakurai:currents}\footnote{
See \cite{Schildknecht:2005xr} for a historical overview.} This property is called the vector meson dominance (VMD). In the hidden local symmetry approach, VMD is realized when the parameter $a$ is chosen to be $a=2$, as the $A_\mu\pi\pi$ coupling in (\ref{eq: HLS lagrangian}) vanishes in this case.\cite{Bando:1984ej}
In a broad class of holographic QCD models, it is known that VMD (with an infinite tower of vector mesons) is satisfied without any fine tuning irrespective of the choice of the metric.\cite{Son:2003et,Sakai:2005yt}
On the other hand, since our action (\ref{eff_action2}) has a direct $\tilde A_\mu\pi\pi$ coupling, one might think that VMD is violated in our model. However, as we will soon show, it is possible to write down, at least formally, an effective action of our model that exhibits VMD.
In fact, it turns out that the electromagnetic gauge field $A_\mu^{\rm uv}$ that couples to the electron field in (\ref{Smatter}) becomes an auxiliary field and can be integrated out. Although the action apparently does not contain the photon degrees of freedom, the massless pole in the propagator corresponding to the photon exchange is induced from the infinite tower of the vector mesons.

In this section, we continue to use the notation introduced in section \ref{scattering}. In particular, $m_n^2$ and $\tilde m_p^2$
denote the eigenvalues of the eigenvalue equations (\ref{eigeneq}) in the ND and NN sectors, respectively.

\subsection{Effective action with complete vector meson dominance}
\label{VMDeffaction}

In order to construct an effective action that exhibits VMD, we change the mode expansion of the 5-dimensional gauge field following section 5 of \cite{Sakai:2005yt}.
First, we define
\be
B_\mu^{(N)}(x^\mu,y):=A_\mu^Q(x^\mu,y)-A_\mu^{\rm uv}(x^\mu)\hat\Psi_N(y)\ ,
\label{B}
\ee
where $A_\mu^{\rm uv}(x)$ is the boundary value of $A^Q_\mu(x^\mu,y)$ defined in (\ref{A_yuv}) and $\hat\Psi_N$ is defined as
\be
\hat\Psi_N(y):=1-\sum_{n=1}^N a_n\psi_n^{\rm ND}(y)
\ee
with
\be
a_n:=\frac{1}{g_{(5)}^2}\inty h(y) \psi_n^{\rm ND}(y)=-\frac{1}{g_{(5)}^2m_n^2}k(\yuv)\p_y\psi_n^{\rm ND}(\yuv)\ .
\label{an}
\ee
Note that $a_n$ is related to $g_n$  in (\ref{gn}) by
\be
g_n=m_n^2a_n\ .
\label{gn2}
\ee
Here, we choose $N$ to be a large number and eventually take the $N\ra\infty$ limit.
This function $\hat\Psi_N$ satisfies
\be
\hat\Psi_N(\yuv)=1\ ,~~~\p_y\hat\Psi_N(\yir)=0\ ,
\ee
and
\be
\frac{1}{g_{(5)}^2}\inty h(y)\hat\Psi_N(y)\psi_n^{\rm ND}(y)=\left\{
\begin{array}{cl}
  0   & (\mbox{for}~n=1,2,\cdots,N) \\
  a_n & (\mbox{for}~n>N)
\end{array}
\right.\ .
\label{hatPsiPsiND}
\ee

Since $B_\mu^{(N)}$ satisfies the ND boundary condition, it can be expanded in terms of $\psi_n^{\rm ND}$. Then, $A^Q_\mu$ is written as
\be
A^Q_\mu(x^\mu,y)=A_\mu^{\rm uv}(x^\mu)\hat\Psi_N(y)+\sum_{n=1}^\infty\rho_\mu^{n,3}(x^\mu)\psi_n^{\rm ND}(y)\ .
\label{AQexp}
\ee
Here, we have used the notation $\rho_\mu^{n,3}$ for the coefficient of $\psi_n^{\rm ND}$, because they play a role similar to $\rho^3_\mu$ in the HLS approach. Note that $\rho_\mu^{n,3}(x^\mu)$ implicitly depends on $N$.
Then, the field strength for $A_\mu^Q$ contains the following terms:
\begin{align}
    F_{\mu\nu}^Q(x^\mu,y)&=F_{\mu\nu}^{\rm uv}(x^\mu)\hat\Psi_N(y)+\sum_{n=1}^\infty
    \rho_{\mu\nu}^{n,3}(x^\mu)\psi_n^{\rm ND}(y)
    +\cdots\ ,\\
    F_{y\mu}^Q(x^\mu,y)&=
    \sum_{n=1}^\infty m_n\rho_\mu^{n,3}(x^\mu)\phi_n^{\rm ND}(y)
    -A_\mu^{\rm uv}(x^\mu)\sum_{n=1}^N a_n m_n\phi_n^{\rm ND}(y)+\cdots\ ,
\end{align}
where
\be
\rho_{\mu\nu}^{n,3}(x^\mu):=\p_\mu\rho_\nu^{n,3}(x^\mu)-\p_\nu\rho_\mu^{n,3}(x^\mu)\ .
\ee
Using the expansion (\ref{AQexp}) instead of (\ref{A^Q}),
the effective action (\ref{eff_action2}) becomes
\begin{align}
 S_{\rm YM}^0
 &=-\int d^4x
 \Bigg[\frac{1}{4e_{\rm uv}^2} (F^{\rm uv}_{\mu\nu})^2+
 \sum_{n=1}^\infty\left(\frac{1}{4}(\rho_{\mu\nu}^{n,\hat a})^2
 +\frac12 m_n^2(\rho_\mu^{n,\hat a})^2\right)
 +\frac12(\p_\mu \pi^{\hat a})^2
 \nn\\
 &~~~~~~~
 + \frac12\left(\sum_{n=N+1}^\infty a_n\rho^{n,3\mu\nu}\right)
 F^{\rm uv}_{\mu\nu}
 -\left(\sum_{n=1}^N m_n^2 a_n\rho_\mu^{n,3}\right)A^{{\rm uv}\mu}
 +\frac12\left(\sum_{n=1}^N m_n^2 a_n^2\right)
  (A_\mu^{\rm uv})^2
\nn\\
&~~~~~~~
 +\sum_{n=1}^\infty g_{n\pi\pi}\epsilon^{abc}
 \rho_\mu^{n,a}\pi^b\p^\mu\pi^c
 -ig^{\rm uv}_{A\pi\pi}A_\mu^{\rm uv}(\pi^+\p^\mu \pi^--\pi^-\p^\mu \pi^+)+\cdots\Bigg]\ ,
\label{eff_action3}
\end{align}
where $(\rho_\mu^{n,\hat a})=(\rho_\mu^{n,a},\omega_\mu^n)=(\rho_\mu^{n,1},\rho_\mu^{n,2},\rho_\mu^{n,3},\omega_\mu^n)$ and
\begin{align}
\frac{1}{e_{\rm uv}^2}&:=\frac{1}{g_{(5)}^2}\inty h(y)\hat\Psi_N(y)^2=\frac{1}{g_{(5)}^2}\inty h(y)\hat\Psi_N(y)
=\frac{1}{e_0^2}-\sum_{n=1}^N a_n^2\ ,
\label{euv}\\
g_{A\pi\pi}^{\rm uv}&:=\frac{1}{g_{(5)}^2}\inty k(y)\hat\Psi_N(y)\phi_0^{\rm DD}(y)^2
=\frac{c^2}{g_{(5)}^2}\int_{\yir}^{\yuv}\frac{dy}{k(y)} \hat\Psi_N(y)
=1-\sum_{n=1}^N a_ng_{n\pi\pi}\ .
\label{guv}
\end{align}

The first term in the second line of (\ref{eff_action3}) formally disappears in the $N\to\infty$ limit.
Furthermore, it can be shown that $1/e^2_{\rm uv}$ and $g_{A\pi\pi}^{\rm uv}$ vanish in the $N\ra\infty$ limit,
which implies sum rules:
\ba
&&\sum_{n=1}^\infty a_n^2=\frac{1}{e_0^2}\ ,
\label{a2sum}
\\
&&\sum_{n=1}^\infty a_n g_{n\pi\pi}=1\ ,
\label{agsum}
\ea
which are equivalent to (\ref{gn-e0}) and 
$F_\pi(0)=1$, respectively.\footnote{(\ref{a2sum}) can also be derived using the completeness relation (\ref{comp_ND}) as in \cite{Batell:2007jv}.} In fact, the orthogonality condition (\ref{hatPsiPsiND}) implies that $\hat\Psi_N$ is orthogonal to any function in the ND sector in the $N\to\infty$ limit. This means that $\hat\Psi_N$ converges to 0 in the bulk, while its boundary value at $y=\yuv$ remains 1.
As a result, the integrals in (\ref{euv}) and (\ref{guv}) vanish in the $N\ra\infty$ limit. (See section \ref{sumrules} for more details.)
For these reasons, we drop the first term in the first line, the first term in the second line, and the second term in the third line in (\ref{eff_action3}).
It should be checked more carefully whether these terms can be dropped in explicit calculations of physical quantities. 
But let us assume that this works for the moment and see what we get.

Because $g_{A\pi\pi}$ vanishes, the $A_\mu^{\rm uv}\pi\pi$ coupling disappears and the electromagnetic gauge field $A_\mu^{\rm uv}$ couples to the mesons only through the mixing term with the vector mesons. Hence, the action satisfies the property of VMD. More surprisingly, the kinetic term for $A_\mu^{\rm uv}$ drops out in the $N\to\infty$ limit. Then,  $A^{\rm uv}$ becomes an auxiliary field, which can be eliminated by using the EOM of the action (\ref{eff_action3})+(\ref{Smatter}):
\be
M^2 A_\mu^{\rm uv}=V_\mu -J^e_\mu , 
\ee
where
$J^e_\mu:=\bar\psi\gamma_\mu\psi$ is the electromagnetic current for the electron field and
\begin{align}
M^2:=\lim_{N\ra\infty}\sum_{n=1}^N m_n^2 a_n^2\ ,~~~
V_\mu:=\lim_{N\ra\infty}\sum_{n=1}^N g_n\rho_\mu^{n,3}\ .
\label{M2V}
\end{align}
Then, the effective action (\ref{eff_action3}) formally becomes
\begin{align}
 S_{\rm YM}^0+S_{\rm matter}
 &=-\int d^4x
 \Bigg[
 \sum_{n=1}^\infty\left(\frac{1}{4}(\rho_{\mu\nu}^{n,\hat a})^2
 +\frac12 m_n^2(\rho_\mu^{n,\hat a})^2\right)
 +\frac12(\p_\mu \pi^{\hat a})^2
 \nn\\
 &~~~~~~~
 -\frac{1}{2M^2}(V_\mu-J^e_\mu)^2
 +\sum_{n=1}^\infty g_{n\pi\pi}\epsilon^{abc}
\rho_\mu^{n,a}\pi^b\p^\mu\pi^c+\cdots\Bigg]\ .
\label{eff_action4}
\end{align}
Note that $M^2$ in (\ref{M2V}) diverges in the $N\ra\infty$ limit, because $m_n$ and $a_n$ behave as $m_n\sim\cO(n)$ and $a_n\sim\cO(n^{-1})$ for large $n$. (See Appendix \ref{explicit}.)
However, the $(V_\mu-J^e_\mu)^2$ term in (\ref{eff_action4}) should not be dropped, because, as we will soon show, the contributions of the infinite tower of mesons compensate for the divergence in $M$. Our proposal is to truncate the modes by $n\le N$ and take the $N\ra\infty$ limit after the calculations of physical quantities such as scattering amplitudes.

\subsection{Propagator and scattering amplitudes}

In this subsection, we reconsider the scattering amplitudes analyzed in section \ref{scattering} using the effective action (\ref{eff_action4}). Since the effective actions (\ref{eff_action2}) and (\ref{eff_action4}) are related by field redefinition, the results should agree with those obtained in section \ref{scattering}, provided that the action (\ref{eff_action4}) and the prescription described below (\ref{eff_action4}) works. This implies a lot of highly non-trivial relations among the masses and couplings of the two effective actions, including (\ref{key_relation}). An independent derivation of these relations will be presented in section \ref{sumrules}.

\subsubsection{Propagator}

Since the action (\ref{eff_action4}) does not contain the electromagnetic gauge field $A_\mu^{\rm uv}$, one might think that the contribution of the massless photon exchange cannot be recovered. However, it is not difficult to show that a massless pole is induced in the propagator of $\rho_\mu^{n,3}$. The propagator of $\rho_\mu^{n,3}$
can be computed by summing up the contributions from the diagrams obtained by
connecting the propagator $\delta_{nm}/(k^2+m_n^2)$ (in 't Hooft-Feynman gauge) read from the first line of (\ref{eff_action4}) and the $V_\mu^2$ vertex in the second line of (\ref{eff_action4}) as
\ba
&&\langle \rho_\mu^{n,3}\rho_\nu^{m,3}\rangle
\nn\\
&=&\eta_{\mu\nu}
\left(
\frac{\delta_{nm}}{k^2+m_n^2}
+\frac{1}{k^2+m_n^2}\frac{g_ng_m}{M^2}\frac{1}{k^2+m_m^2}
+\sum_l\frac{1}{k^2+m_n^2}\frac{g_ng_l}{M^2}\frac{1}{k^2+m_l^2}
\frac{g_lg_m}{M^2}\frac{1}{k^2+m_m^2}
+\cdots\right)
\nn\\
&=&\eta_{\mu\nu}
\left(
\frac{\delta_{nm}}{k^2+m_n^2}
+\frac{g_n}{k^2+m_n^2}\frac{1}{M^2-\sum_l\frac{g_l^2}{k^2+m_l^2}}\frac{g_m
}{k^2+m_m^2}
\right)
=\eta_{\mu\nu}P_{nm}\ ,
\label{propagator}
\ea
where
\bea
P_{nm}:=
\frac{\delta_{nm}}{k^2+m_n^2}+
\frac{1}{\Pi(k^2)}
\frac{g_n}{k^2+m_n^2}\frac{g_m}{k^2+m_m^2}\ ,
\label{Pnm}
\eea
with $\Pi(k^2)$ given as (\ref{Pi2}).
It is easy to check that $[P_{nm}]$ is the inverse matrix of
\be
\left[(k^2+m_n^2)\delta_{nm}-\frac{g_ng_m}{M^2}\right]\ ,
\ee
where $[A_{nm}]$ denotes the matrix, whose $(n,m)$ entry is $A_{nm}$.

A notable feature of the propagator (\ref{propagator}) is that it has a massless pole, since $\Pi(k^2)\sim \cO(k^2)$ as $k^2\ra 0$. In fact, we find
\be
\frac{1}{\Pi(k^2)}\approx\frac{1}{k^2}\left(\sum_{n=1}^\infty\frac{g_n^2}{m_n^4}\right)^{-1}=\frac{e_0^2}{k^2}\ ,
\ee
in the $k^2\ra0$ limit, where we have used (\ref{gn2}) and (\ref{a2sum}). This behavior is consistent with the expression (\ref{Pi3}). As we will see in the following, this massless pole reproduces the contribution of the massless photon exchange discussed in section \ref{scattering}.

\subsubsection{\texorpdfstring{$ee$ scattering}{e e scattering}}
\label{ee_scattering2}

The $ee$ scattering amplitude calculated from the action (\ref{eff_action4}) is of the form (\ref{eq: eeee holo}) with
\be
G_{ee}(k^2) =
\frac{1}{M^2}+
\sum_{n,m=1}^\infty\frac{g_n}{M^2}P_{nm}\frac{g_m}{M^2}\ .
\label{Gee1}
\ee
The first term $1/M^2$ is from $(J_\mu^e)^2$ term in (\ref{eff_action4}) and the second term is obtained by connecting two $J_\mu^e\rho_\mu^{n,3}$ vertices with the propagator (\ref{propagator}). After some calculations, (\ref{Gee1}) is written as
\be
G_{ee}(k^2)=\frac{1}{\Pi(k^2)}
=\frac{1}{k^2}\left(\sum_{n=1}^\infty\frac{g_n^2}{(k^2+m_n^2)m_n^2}
\right)^{-1}\ .
\label{Gee2}
\ee
A quick way to get this result is to retain only terms that survive in the $N\ra\infty$ limit, where $M^2\ra\infty$.
To this end, note that 
\be
\sum_{n=1}^\infty \frac{g_n^2}{k^2+m_n^2}
=\sum_{n=1}^\infty a_n^2m_n^2\left(1-\frac{k^2}{k^2+m_n^2}\right)=M^2+(\mbox{finite})\ .
\ee
Using this relation, we find that the factor $1/\Pi(k^2)$ in (\ref{Pnm}) is extracted from the expression (\ref{Gee1}), yielding (\ref{Gee2}).

Comparing (\ref{Gee2}) with the previous expression (\ref{eq: eeee holo}), we find the relation (\ref{key_relation}). This relation can be shown directly without physical insight, as we will discuss in section \ref{sumrules} and Appendix \ref{Another}.

As already mentioned at the end of section \ref{ee_scattering}, the result (\ref{Gee2}) corresponds to the expression (\ref{eq: eeee HLS2}) in the HLS approach. In fact, it can be written as
\be
\frac{1}{\Pi(k^2)}=\frac{1}{M^2}(1+Y+Y^2+\cdots)\ ,
\ee
where
\be
Y=\frac{1}{M^2}\sum_{n=1}^\infty\frac{g_n^2}{k^2+m_n^2}\ .
\ee
This expression has a similar structure as in (\ref{eq: eeee HLS2}) and (\ref{YHLS}) with the correspondence:
$1/M^2\leftrightarrow\frac{e^2}{k^2+af_\pi^2e^2}$ and $g_n\leftrightarrow af_\pi^2g$.

\subsubsection{\texorpdfstring{$\pi\pi$ scattering}{pi pi scattering}}
\label{pipi_scattering2}

In this subsection, we focus on the factor $G_{\pi\pi}(k^2)$ in the $\pi\pi$ scattering amplitude (\ref{eq: p+p- holo}). The $\pi\pi$ scattering can be calculated from the effective action (\ref{eff_action4}) by connecting the $\rho\pi\pi$ vertices with the propagator (\ref{propagator}) as
\be
G_{\pi\pi}(k^2)
=\sum_{n,m=1}^\infty g_{n\pi\pi}P_{nm}g_{m\pi\pi}
=\sum_{n=1}^\infty\frac{g_{n\pi\pi}^2}{k^2+m_n^2}
+\frac{1}{\Pi(k^2)}
\left(\sum_{m=1}^\infty\frac{g_m g_{m\pi\pi}}{k^2+m_m^2}
\right)^2\ .
\label{Gpp2}
\ee
The last expression in (\ref{Gpp2}) can be interpreted more directly from the effective action (\ref{eff_action3}) before integrating out $A_\mu^{\rm uv}$ as follows.
The first term in the last expression is the contribution of the $\rho_\mu^{n,3}$ exchange with the standard propagator $1/(k^2+m_n^2)$ and the second term is the contribution that involves the electromagnetic interaction. In fact, using the relation (\ref{Pi3}), it can be written as 
\be
G_{\pi\pi}(k^2)=\sum_{n=1}^\infty\frac{g_{n\pi\pi}^2}{k^2+m_n^2}+G_{ee}(k^2) F_\pi(k^2)^2\ ,
\ee
where $F_\pi(k^2)$ is the pion electromagnetic form factor (\ref{Fpi}) and $G_{ee}(k^2)$ is the photon propagator dressed with hadronic contribution discussed in sections \ref{ee_scattering} and \ref{ee_scattering2}. Due to VMD, the pion does not couple directly with the photon field $A_\mu^{\rm uv}$. The interaction of the pion with the photon field is represented by the form factor $F_\pi(k^2)$ (see section \ref{epi2}) and it is connected to the photon propagator $G_{ee}(k^2)$.

The expression of $G_{\pi\pi}$ in (\ref{Gpp2}) obtained from the action (\ref{eff_action4}) should agree with our previous result (\ref{eq: p+p- holo}). As a consistency check, it is easy to see that they agree in the $\yuv\ra\infty$ limit using (\ref{eq: couplings limit}).
We will give a direct proof of the equivalence between (\ref{eq: p+p- holo}) and (\ref{Gpp2}) in section \ref{sumrules}.

\subsubsection{\texorpdfstring{$e\pi$ scattering}{e pi scattering}}
\label{epi2}

The $e\pi$ scattering amplitude obtained from the effective action (\ref{eff_action4}) is written as (\ref{epi}) with
\be
G_{e\pi}(k^2)=\sum_{n,m=1}^\infty \frac{g_n}{M^2}P_{nm}g_{m\pi\pi}
=\frac{1}{\Pi(k^2)}\sum_{m=1}^\infty
\frac{g_m g_{m\pi\pi}}{k^2+m_m^2}\ .
\label{epi3}
\ee
Using (\ref{Gee2}) and (\ref{Fpi}), it can be written as
\be
G_{e\pi}(k^2)=G_{ee}(k^2)F_\pi(k^2)\ ,
\label{GepiGeeFpi}
\ee
which can be interpreted in a similar way as in section \ref{pipi_scattering2}.

From the fact 
$\lim_{\yuv\ra\infty} e_0^{-2}k^2 G_{ee}(k^2)=1$,
which follows from (\ref{eq: eeee holo}) and (\ref{alpha}),
we obtain\footnote{
Here, $k$ is fixed to a value away from the poles of $G_{e\pi}(k^2)$ and $F_\pi(k^2)$ while taking the limit $\yuv\ra\infty$.
}
\be
\lim_{\yuv\ra\infty} e_0^{-2} k^2 G_{e\pi}(k^2)=\lim_{\yuv\ra\infty} F_\pi(k^2)\ .
\ee
This shows (\ref{Fpilimit}).

Note also that the completeness relation for the ND sector (\ref{comp_ND})
together with (\ref{gBpp}), (\ref{an}) and (\ref{gn2}), implies a sum rule
\be
\sum_{n=1}^\infty \frac{g_n g_{n\pi\pi}}{m_n^2}=1\ ,
\ee
which reproduces (\ref{agsum}). This shows $F_\pi(0)=1$ and is consistent with (\ref{F0normalize}). Using this and (\ref{eq: eeee holo}), we find that $G_{e\pi}(k^2)$ in (\ref{epi3}) behaves as
\be
G_{e\pi}(k^2)\approx \frac{e_0^2}{k^2}\ ,
\ee
in the limit $k^2\ra 0$, which corresponds to the contribution of the massless photon exchange in the expression (\ref{epi}).

The equality of the two expressions of $G_{e\pi}(k^2)$ (\ref{epi}) and (\ref{epi3}) gives further non-trivial relations among the masses and couplings. We will give a direct proof of the equality of (\ref{epi}) and (\ref{epi3}) as well as other non-trivial relations in section \ref{sumrules}. (See also Appendix \ref{Another}.)

\subsection{Sum rules}
\label{sumrules}

The key idea to relate the results that follow from the effective actions (\ref{eff_action2}) and (\ref{eff_action4}) is to express $\psi_n^{\rm ND}$ in terms of $\psi_p^{\rm NN}$ and vice versa.
First, we compute the inner product as
\be
\langle \psi_p^{\rm NN},\psi_n^{\rm ND}\rangle_h=
\frac{1}{g_{(5)}^2}\inty h(y)\psi_p^{\rm NN}\psi_n^{\rm ND}
=\frac{e_pm_n^2a_n}{m_n^2-\tilde m_p^2}\ .
\label{overlap}
\ee
This is shown by integrating by parts:
\begin{align}
m_n^2 \langle \psi_p^{\rm NN},\psi_n^{\rm ND}\rangle_h
&=-\frac{1}{g_{(5)}^2}\inty \psi_p^{\rm NN}(y)\left(
\p_y(k(y)\p_y\psi_n^{\rm ND})
\right)
\nn\\
&=-\frac{1}{g_{(5)}^2}\left[\psi_p^{\rm NN}(y)(k(y)\p_y\psi_n^{\rm ND})
\right]^{\yuv}_{\yir}-
\frac{1}{g_{(5)}^2}\inty\p_y (k(y) \p_y\psi_p^{\rm NN})
\psi_n^{\rm ND}
\nn\\
&=e_pm_n^2a_n+\tilde m_p^2\langle \psi_p^{\rm NN},\psi_n^{\rm ND}\rangle_h\ ,
\end{align}
where we have used (\ref{an}). From this, we obtain the following expansions:
\begin{align}
\psi_n^{\rm ND}(y)&=m_n^2a_n\sum_{p=0}^\infty\frac{e_p}{m_n^2-\tilde m_p^2}\psi_p^{\rm NN}(y)\ , ~~~(n=1,2,3,\cdots)\ ,
\label{NDasNN}\\
\psi_p^{\rm NN}(y)&=e_p \sum_{n=1}^\infty\frac{m_n^2 a_n}{m_n^2-\tilde m_p^2}\psi_n^{\rm ND}(y)\ , ~~~(y\ne\yuv,~ p=0,1,2,\cdots)\ .
\label{NNasND}
\end{align}

It is important to note that the right-hand side of (\ref{NDasNN}) is continuous in the interval $[\yir,\yuv]$ and agrees with the left-hand side, while the right-hand side of (\ref{NNasND}) is discontinuous at $y=\yuv$. So, we should not use (\ref{NNasND}) at $y=\yuv$.
The $y$-derivative of the right-hand side of (\ref{NDasNN}) is also discontinuous at $y=\yuv$, where differentiation and infinite summation cannot be interchanged.\footnote{The expansions in terms of $\psi_n^{\rm ND}$ and $\psi_p^{\rm NN}$ are analogous to the Fourier series expansions in terms of $\cos\left(\left(n+\frac12\right) x\right)$ and $\cos(px)$, respectively, on the interval $[0,\pi]$. See, e.g., \cite{LevitanSargsjan:ch1}.}

(\ref{NNasND}) with $p=0$ gives
\be
1=\sumn a_n\psi_n^{\rm ND}(y)\ ,~~~(y\ne\yuv)\ ,
\label{apsiND}
\ee
which means $\lim_{N\ra\infty}\hat\Psi_N(y)\ra 0$ for $y\ne\yuv$.

Integrating (\ref{NNasND})$\times 1/k(y)$ over $y$, we obtain
\be
\tilde g_{p\pi\pi}=e_p\sum_{n=1}^\infty
\frac{m_n^2 a_n}{m_n^2-\tilde m_p^2}g_{n\pi\pi}\ .
\ee
The $p=0$ case of this relation is equivalent to (\ref{agsum}).

Taking the limit $y\ra \yuv$ in (\ref{NDasNN}), we obtain
\be
e_0^2=m_n^2\sum_{m=1}^\infty\frac{e_m^2}{\tilde m_m^2-m_n^2}\ ,~~~(n=1,2,3,\cdots)\ .
\label{e0sum1}
\ee
This shows $G_{ee}(-m_n^2)=0$ and hence the right-hand side of (\ref{Pi3}) has poles at $k^2=-m_n^2$,
which is consistent with the expression (\ref{Pi2}).

The inner product of (\ref{NNasND}) and $\psi_0^{\rm NN}=e_0$ implies
\be
e_0^{-2}\delta_{p,0}=\sum_{n=1}^\infty\frac{m_n^2a_n^2}{m_n^2-\tilde m_p^2}\ ,
\label{e0sum2}
\ee
which includes (\ref{a2sum}) (or, equivalently, (\ref{gn-e0})) as the $p=0$ case. Using (\ref{a2sum}), the $p\ne 0$ case of (\ref{e0sum2}) can be written as
\be
e_0^{-2}=\tilde m_m^2\sum_{n=1}^\infty\frac{a_n^2}{\tilde m_m^2-m_n^2}\ ,~~~(m=1,2,3,\cdots)\ .
\label{e0sum2-2}
\ee

In the $\yuv\ra\infty$ limit, the masses and couplings behave as (\ref{eq: couplings limit}), while $m_n$, $a_n$ and $g_{n\pi\pi}$ ($n=1,2,3,\cdots$) converge to finite and non-zero values. For explicit values, see (\ref{enlimit})--(\ref{gnpplimit}) in Appendix \ref{explicit}. To be consistent with (\ref{e0sum1}) and (\ref{e0sum2-2}), $\tilde m_n$ and $e_n$ approach $m_n$ and $0$, respectively, as
\be
\tilde m_n^2\approx m_n^2(1+a_n^2 e_0^2)\ ,~~~
e_n^2\approx a_n^2 e_0^4\ .~~~(n=1,2,3,\cdots)
\label{mnen}
\ee
as $\yuv\ra\infty$. The first relation is analogous to (\ref{mtilde}).
Choosing the sign of $\psi_n^{\rm ND}$ such that (\ref{overlap}) is positive for $p=n$, we find
\be
\lim_{\yuv\ra\infty} a_n=\lim_{\yuv\ra\infty}\left(-\frac{e_n}{e_0^2}\right)=\alpha_n \ .
\label{anlimit2}
\ee

(\ref{e0sum2}) can also be written as
\begin{align}
e_0^{-2}\delta_{p,0}
&=
(k^2+\tilde m_p^2)
\sum_{n=1}^\infty
\frac{a_n^2 m_n^2}{k^2+m_n^2}\frac{1}{m_n^2-\tilde m_p^2}
+\sum_{n=1}^\infty
\frac{a_n^2 m_n^2}{k^2+m_n^2}\ .
\label{e0sum3}
\end{align}
Using this relation and (\ref{NDasNN}), we can show
\be
\sum_{n=1}^\infty\frac{a_n}{k^2+m_n^2}\psi_n^{\rm ND}(y)
=\frac{1}{k^2}-\sum_{n=1}^\infty\frac{m_n^2a_n^2}{k^2+m_n^2}\sum_{p=0}^\infty\frac{e_p}{k^2+\tilde m_p^2}\psi_p^{\rm NN}(y)\ .
\label{key}
\ee
Taking $y\ra\yuv$, we find the relation:
\be
\Pi(k^2)=\left(\sum_{p=0}^\infty\frac{e_p^2}{k^2+\tilde m_p^2}\right)^{-1}
=k^2\sum_{n=1}^\infty\frac{a_n^2m_n^2}{k^2+m_n^2}\ ,
\label{key2}
\ee
which is nothing but (\ref{key_relation}).

For $y\ne\yuv$, we can use (\ref{apsiND}) to get
\be
\sum_{n=1}^\infty\frac{a_n}{k^2+m_n^2}\psi_n^{\rm ND}(y)
=\frac{1}{k^2}-\frac{1}{k^2}\sum_{n=1}^\infty\frac{m_n^2a_n}{k^2+m_n^2}\psi_n^{\rm ND}(y)\ ,~~~(y\ne\yuv)\ .
\ee

Then, comparing this equation with (\ref{key}), we obtain
\be
F^{\rm ND}(y;k^2):=
\sum_{n=1}^\infty\frac{m_n^2a_n}{k^2+m_n^2}\psi_n^{\rm ND}(y)
=
\Pi(k^2)
\sum_{p=0}^\infty\frac{e_p}{k^2+\tilde m_p^2}\psi_p^{\rm NN}(y)\ ,~~(y\ne\yuv)\ ,
\ee
where we have used (\ref{key2}).
Integrating this equation $\times 1/k(y)$ over $y$, we obtain
\be
\sum_{p=0}^\infty\frac{e_p\tilde g_{p\pi\pi}}{k^2+\tilde m_p^2}
=\frac{1}{\Pi(k^2)}
\sum_{n=1}^\infty\frac{m_n^2a_ng_{n\pi\pi}}{k^2+m_n^2}
\ ,
\ee
which shows the equality of (\ref{epi}) and (\ref{epi3}).

In order to show that (\ref{eq: p+p- holo}) and (\ref{Gpp2}) are equal, it is convenient to consider the identity:
\be
G^{\rm NN}(y,y';k^2)=G^{\rm ND}(y,y';k^2)+\frac{1}{\Pi(k^2)}F^{\rm ND}(y;k^2)F^{\rm ND}(y';k^2)\ ,
~~~(y,y'\ne\yuv)
\label{GGFF}
\ee
where $G^{\rm ND}(y,y';k^2)$ is the 5-dimensional bulk-to-bulk propagator in the ND sector analogous to (\ref{5d_prop}):
\be
G^{\rm ND}(y,y';k^2):=\sum_{n=1}^\infty\frac{\psi_n^{\rm ND}(y)\psi_n^{\rm ND}(y')}{k^2+m_n^2}\ .
\ee
To show the identity (\ref{GGFF}), it is convenient to 
consider the inner product of (\ref{GGFF}) and $\psi_p^{\rm NN}(y')$,
which gives
\be
\frac{\psi_p^{\rm NN}(y)}{k^2+\tilde m_p^2}=
\sumn\frac{\psi_n^{\rm ND}(y)}{k^2+m_n^2}\frac{e_pm_n^2a_n}{m_n^2-\tilde m_p^2}
+\frac{e_p}{\Pi(k^2)}F^{\rm ND}(y;k^2)\sumn\frac{m_n^2a_n^2}{k^2+m_n^2}\frac{m_n^2}{m_n^2-\tilde m_p^2}\ .~~~(y\ne\yuv)
\ee
This equation can be shown by using (\ref{NNasND}) and
\be
\Pi(k^2)=(k^2+\tilde m_p^2)\sumn\frac{m_n^2a_n^2}{k^2+m_n^2}
\frac{m_n^2}{m_n^2-\tilde m_p^2}\ ,~~~(p=0,1,2,\cdots)\ ,
\ee
which follows from (\ref{e0sum3}) and (\ref{key2}).

Then, integrating (\ref{GGFF})$\times 1/(k(y)k(y'))$ over $y$ and $y'$, we obtain
\be
\sum_{p=0}^\infty\frac{\tilde g_{p\pi\pi}^2}{k^2+\tilde m_p^2}=
\sum_{n=1}^\infty\frac{g_{n\pi\pi}^2}{k^2+m_n^2}+\frac{1}{\Pi(k^2)}
\left(\sum_{n=1}^\infty\frac{m_n^2a_ng_{n\pi\pi}}{k^2+m_n^2}\right)^2\ ,
\ee
which shows the equality of (\ref{eq: p+p- holo}) and (\ref{Gpp2}).

\section{Summary and discussion}
\label{conclusion}

In this paper, we studied a bottom-up holographic model of QCD coupled to dynamical gauge fields and gravity. By imposing appropriate boundary conditions on a five-dimensional gauge theory with gauge group $G=U(N_f)_L\times U(N_f)_R$, we made a subgroup of the chiral symmetry dynamical in 4 dimensions. In this description, photons and mesons arise as modes of the same bulk gauge field, while gravitons and glueballs arise from fluctuations of the bulk metric.

We analyzed the spectrum and the dependence of the effective couplings on the positions of the UV and IR boundaries. The model accommodates a hierarchy between the Planck and hadronic scales, together with electromagnetic interactions that are weaker than the strong interaction. As the ultraviolet boundary approaches the AdS boundary, the electromagnetic and gravitational couplings vanish while the hadronic mass scale remains finite. We also examined the case in which the gauged subgroup is partially broken by chiral symmetry breaking. The resulting spectrum realizes the Higgs mechanism, and the would-be NG modes become physical NG bosons in the decoupling limit.

To investigate the interactions, we computed tree-level electron-electron, pion-pion, and electron-pion scattering amplitudes and expressed them both in terms of 5-dimensional propagators and as sums over 4-dimensional particle exchanges. Comparison with the hidden local symmetry model revealed common structures, with the holographic description incorporating an infinite tower of vector mesons. We further constructed a formal effective action in which VMD is manifest. In this effective action, the photon field no longer appears explicitly. Nevertheless, electromagnetic interactions are recovered through a massless pole that emerges by summing over the contributions from the infinite tower of the vector mesons. Since this description is equivalent to the original one, comparing the two leads to nontrivial identities and sum rules among the electric charge, meson masses, and hadronic couplings, for which we also provided direct proofs.

These results illustrate how dynamical photons and gravitons can be incorporated into holographic QCD within a common higher-dimensional framework. Although the model is not intended as an exact holographic dual of QCD coupled to electromagnetism and gravity, it provides a concrete setting in which generic features of such theories can be studied.

Several interesting questions remain for future investigation. First, can this framework yield experimentally testable predictions, for example, by comparing the prediction in (\ref{Pi3}) with precision measurements? Second, can the model be extended to incorporate the full field content and interactions of the Standard Model, including the Higgs sector and electroweak symmetry breaking? It would also be interesting to explore whether this construction admits an embedding in string theory. Finally, could this framework provide observable signatures of an extra dimension? In particular, it would be worthwhile to investigate whether short-distance deviations from Newton's law can be interpreted in terms of glueball exchange, and whether this interpretation leads to distinctive experimental consequences.

\section*{Acknowledgement}

YS is supported by Grant-in-Aid for JSPS Fellows No.\ 23KJ1337 and the Special Postdoctoral Researchers Program in RIKEN.
DT was supported by Grant-in-Aid for JSPS Fellows No.\ 22KJ1944 and is currently supported by the Special Postdoctoral Researchers Program in RIKEN.
The work of SS is supported by the JSPS KAKENHI (Grant-in-Aid for Scientific Research (B)) grant number JP24K00628 and MEXT KAKENHI (Grant-in-Aid for Transformative Research Areas A "Extreme Universe") grant number 21H05187.

\appendix

\section{The mode functions in Schr\"odinger form}
\label{Schrodinger}

In the literature on the Randall-Sundrum model, the mode functions are often studied in Schr\"odinger form, where the eigenvalue equation (\ref{eigeneq_gravity}) is written as a Schr\"odinger equation for a particle moving in a potential. In this appendix, we rewrite the eigenvalue equations (\ref{eigeneq}) and (\ref{eigeneq_gravity}) in the Schr\"odinger form and
analyze the behavior of the zero modes.

We consider the mode functions $\psi_n$, $\phi_n$ and $\Psi_n$ written in the coordinate $\eta=Le^{-y/L}$. They are eigenfunctions of the eigenvalue equation (\ref{eigeneq2}) and (\ref{eigeneq_gravity2}).
The weighted inner products associated with these eigenvalue equations are
\begin{align}
\langle \psi_m,\psi_n\rangle_h:=&\frac{1}{g_{(d+1)}^2}\int_{\euv}^{\eir}
d\eta \,h(\eta)\psi_m\psi_n
=\frac{1}{g_{(d+1)}^2}\int_{\euv}^{\eir}
d\eta \left(\frac{L}{\eta}\right)^{d-3}\psi_m\psi_n\ ,
\label{psipsi2}\\
\langle \phi_m,\phi_n\rangle_k:=&\frac{1}{g_{(d+1)}^2}\int_{\euv}^{\eir}
d\eta \,k(\eta)\phi_m\phi_n
=\frac{1}{g_{(d+1)}^2}\int_{\euv}^{\eir}
d\eta \left(\frac{L}{\eta}\right)^{d-3}\phi_m\phi_n\ ,
\\
\langle \Psi_m,\Psi_n\rangle_g:=
&\int_{\euv}^{\eir}
d\eta\left(\frac{L}{\eta}\right)^{d-1}\Psi_m\Psi_n\ .
\label{PsiPsi2}
\end{align}
Here, we have assumed that the eigenfunctions satisfy either Dirichlet or Neumann boundary conditions at the boundaries.

In order to get rid of the weight functions in the inner products (\ref{psipsi2})--(\ref{PsiPsi2}), we introduce rescaled mode functions:
\be
\wt\psi_n:=\left(\frac{L}{\eta}\right)^{\frac{d-3}{2}}\psi_n\ ,~~~\wt\phi_n:=\left(\frac{L}{\eta}\right)^{\frac{d-3}{2}}\phi_n\ ,~~~\wt\Psi_n:=\left(\frac{L}{\eta}\right)^{\frac{d-1}{2}}\Psi_n\ .
\ee
Then, (\ref{eigeneq2}) and (\ref{eigeneq_gravity2}) are written in the Schr\"odinger form as
\be
(-\p_\eta^2+V_\psi(\eta))\wt\psi_n=m_n^2\wt\psi_n\ ,
~~~
(-\p_\eta^2+V_\phi(\eta))\wt\phi_n=m_n^2\wt\phi_n
\ee
and
\be
(-\p_\eta^2+V_\Psi(\eta))\wt\Psi_n=M_n^2\wt\Psi_n\ ,
\ee
respectively, where the potentials are
\begin{align}
&V_\psi(\eta)=\frac{(d-3)(d-1)}{4\eta^2}+
\frac{d-3}{\eta}\left(\delta(\eta-\eir)-\delta(\eta-\euv)\right)\ ,
\label{Vpsi}\\
&V_\phi(\eta)=\frac{(d-5)(d-3)}{4\eta^2}-
\frac{d-3}{\eta}\left(\delta(\eta-\eir)-\delta(\eta-\euv)\right)\ ,\\
&V_\Psi(\eta)=\frac{d^2-1}{4\eta^2}+
\frac{d-1}{\eta}\left(\delta(\eta-\eir)-\delta(\eta-\euv)\right)\ .
\label{VPsi}
\end{align}
Here, $\euv\le\eta\le\eir$,\footnote{More precisely, $\eta$ is considered to be a coordinate of an orbifold $S^1/{\bf Z_2}$, where ${\bf Z_2}$ acts as the reflection of $S^1$ and $\eta=\eir,\euv$ are the fixed points of the ${\bf Z_2}$ action.
$\eta$ in (\ref{eigeneq2}) and (\ref{eigeneq_gravity2}) is related to a coordinate $x\in (-\epsilon,\epsilon)$ ($0<\epsilon\ll 1$) near the fixed point $\eir$ or $\euv$ in the covering space as $\eta=\eir-|x|$ or $\eta=\euv+|x|$, respectively, and $\p_\eta$ is considered as $\p_x$. The delta function $\delta(\eta-\eta_{\rm IR/UV})$ in the potentials (\ref{Vpsi})--(\ref{VPsi}) comes from the contribution of $\p_x^2\eta=\mp2\delta(x)$.}
where
\be
\eta_{\rm UV}:=Le^{-\yuv/L}\ ,~~~\eta_{\rm IR}:=Le^{-\yir/L}\ .
\ee

The zero modes of these Schr\"odinger equations corresponding to (\ref{psi0}), (\ref{phi0}) and (\ref{Psi0}) are
\be
\wt\psi_0=
c'\left(\frac{L}{\eta}\right)^{\frac{d-3}{2}}
~~(\mbox{NN sector})\ ,~~~
\wt\phi_0=c\left(\frac{L}{\eta}\right)^{\frac{3-d}{2}}~~(\mbox{DD sector})\ ,
\ee
and
\be
\wt\Psi_0=C\left(\frac{L}{\eta}\right)^{\frac{d-1}{2}}\ ,
\ee
respectively. For $d\ge 4$, we find that the mode functions corresponding to graviton ($\wt\Psi_0$) and photon ($\wt\psi_0$) are both peaked at $\eta=\euv$, while that of the NG mode ($\wt\phi_0$) is peaked at $\eta=\eir$. The behavior for general $d$ is summarized in table \ref{table:wavefunc}.\footnote{The entries for the graviton with $d\le 2$ and those for the photon and the NG boson with $d=1$ are formal: the $(d+1)$-dimensional bulk has no propagating graviton for $d\le 2$ and no propagating gauge field for $d=1$.}
\begin{table}[htbp]
  \centering
  \begin{tabular}{|l|c|c|c|c|}
  \hline
  \hspace{7ex}$d$ & 1 & 2 &3 & $\ge 4$\\ \hline
  $\rule{0pt}{2.7ex}\wt\psi_0$ (photon)&$\eir$&$\eir$&-&$\euv$
  \\
  $\wt\phi_0$ (NG boson)&$\euv$&$\euv$&-&$\eir$
  \\
  $\wt\Psi_0$ (graviton)&-&$\euv$&$\euv$&$\euv$
  \\
  \hline
  \end{tabular}
  \captionsetup{width=0.8\textwidth}
  \caption{The peak of the zero mode.}
  \label{table:wavefunc}
\end{table}

The norm of the zero modes (omitting the $1/g_{(5)}^2$ factor) are given as follows:
\be
\|\psi_0\|^2:=
\int_{\euv}^{\eir} d\eta\, \wt\psi_0^2
=
\left\{
\begin{array}{lll}
\frac{c'^2L}{4-d}\left(\left(\frac{\eir}{L}\right)^{4-d}-\left(\frac{\euv}{L}\right)^{4-d}\right)
&=\,\frac{c'^2L}{d-4}\left(e^{(d-4)\frac{\yuv}{L}}-e^{(d-4)\frac{\yir}{L}}\right)
& (d\ne 4) \\
c'^2L\log\left(\frac{\eir}{\euv}\right)
&=\,c'^2(\yuv-\yir)   &  (d=4)\ ,
\end{array}
\right.
\ee
\be
\|\phi_0\|^2:=
\int_{\euv}^{\eir} d\eta\, \wt\phi_0^2
=
\left\{
\begin{array}{lll}
\frac{c^2L}{d-2}\left(\left(\frac{\eir}{L}\right)^{d-2}-\left(\frac{\euv}{L
}\right)^{d-2}\right)
&=\,\frac{c^2L}{2-d}\left(e^{(2-d)\frac{\yuv}{L}}-e^{(2-d)\frac{\yir}{L}}\right)
& (d\ne 2) \\
c^2L\log\left(\frac{\eir}{\euv}\right)
&=\,c^2(\yuv-\yir)   &  (d=2)\ ,
\end{array}
\right.
\label{phi0norm}
\ee
\be
\|\Psi_0\|^2:=
\int_{\euv}^{\eir} d\eta\, \wt\Psi_0^2
=
\left\{
\begin{array}{lll}
\frac{C^2L}{2-d}\left(\left(\frac{\eir}{L}\right)^{2-d}-\left(\frac{\euv}{L}\right)^{2-d}\right)
&=\,\frac{C^2L}{d-2}\left(e^{(d-2)\frac{\yuv}{L}}-e^{(d-2)\frac{\yir}{L}}\right)
& (d\ne 2) \\
C^2L\log\left(\frac{\eir}{\euv}\right)
&=\,C^2(\yuv-\yir)   &  (d=2)\ .
\end{array}
\right.
\ee
The behavior of these norms in the $\yuv\ra\infty$ and $\yir\ra -\infty$ limits (with $c$, $c'$ and $C$ kept fixed) is shown in tables \ref{normUV} and \ref{normIR}, respectively.
\begin{table}[htbp]
  \centering
  \begin{tabular}{|l|c|c|c|c|c|}
  \hline
  \hspace{7ex}$d$ & 1 & 2 &3 & 4& $\ge 5$\\ \hline
  $\rule{0pt}{2.5ex}\|\psi_0\|$ (photon)
  &finite&finite&finite&$\infty$&$\infty$
  \\
  $\|\phi_0\|$ (NG boson)
  &$\infty$&$\infty$&finite&finite&finite
  \\
  $\|\Psi_0\|$ (graviton)
  &finite&$\infty$&$\infty$&$\infty$&$\infty$
  \\
  \hline
  \end{tabular}
  \captionsetup{width=0.8\textwidth}
  \caption{Norms of the zero modes in the $\yuv\ra \infty$ limit.}
  \label{normUV}
\end{table}
\begin{table}[htbp]
  \centering
  \begin{tabular}{|l|c|c|c|c|c|}
  \hline
  \hspace{7ex}$d$ & 1 &\,~~2~~\,&3 & 4& $\ge 5$\\ \hline
  $\rule{0pt}{2.5ex}\|\psi_0\|$ (photon)
  &$\infty$&$\infty$&$\infty$&$\infty$&finite
  \\
  $\|\phi_0\|$ (NG boson)
  &finite&$\infty$&$\infty$&$\infty$&$\infty$
  \\
  $\|\Psi_0\|$ (graviton)
  &$\infty$&$\infty$&finite&finite&finite
  \\
  \hline
  \end{tabular}
  \captionsetup{width=0.8\textwidth}
  \caption{Norms of the zero modes in the $\yir\ra -\infty$ limit.}
  \label{normIR}
\end{table}

\section{Useful formulas for Bessel functions}
\label{bessel}
\begin{itemize}
\item Basic relations:
\be
J_{-n}(z)=(-1)^nJ_n(z)\ ,~~~Y_{-n}(z)=(-1)^nY_n(z)\ ,~~~\mbox{for}~n\in{\bf Z}\ .
\ee
\be
Y_\nu(z)=\frac{1}{\sin(\nu\pi)}\left(
\cos(\nu\pi)J_\nu(z)-J_{-\nu}(z)\right)\ ,~~~\mbox{for}~\nu\notin{\bf Z}
\ .
\ee
\be
J_{-n+\frac12}(z)=(-1)^n Y_{n-\frac12}(z)
~~~\mbox{for}~n\in{\bf Z}\ .
\ee

\item The behavior of the Bessel functions as $z\ra +0$:
\ba
J_\nu(z)&\simeq& \left(\frac{z}{2}\right)^\nu\frac{1}{\Gamma(1+\nu)}\ ,~~~\mbox{for}~\nu\notin{\bf Z}_{<0}\ ,
\label{Jlimit}\\
J_n(z)&\simeq& \left(\frac{z}{2}\right)^n\frac{1}{n!}\ ,~~~\mbox{for}~n\in{\bf Z}_{\ge 0}\ ,\\
Y_\nu(z)&\simeq&-\frac{\Gamma(\nu)}{\pi}\left(\frac{z}{2}\right)^{-\nu}\ ,~~~\mbox{for}~\nu>0\ ,\\
Y_n(z)&\simeq&-\frac{(n-1)!}{\pi}\left(\frac{z}{2}\right)^{-n}\ ,~~~\mbox{for}~n\in{\bf Z}_{>0}\ ,\\
Y_0(z)&\simeq&\frac{2}{\pi}\log z\ .
\label{Ylimit}
\ea

\item The asymptotic behavior as $z\ra +\infty$:
\ba
J_\nu(z)&\simeq&\sqrt{\frac{2}{\pi z}}\cos\left(z-\frac{(2\nu+1)\pi}{4}\right)\ ,
\\
Y_\nu(z)&\simeq&\sqrt{\frac{2}{\pi z}}\sin\left(z-\frac{(2\nu+1)\pi}{4}\right)\ ,
\\
X_{\nu\nu'}(z,\lambda z)&\simeq&
-\frac{2}{\pi z\sqrt{\lambda} 
}\sin\left((1-\lambda)z-\frac{\nu-\nu'}{2}\pi\right)\ ,
\label{Xasymp}
\ea
where $X_{\nu\nu'}(z,\lambda z)$ is the cross-product defined in (\ref{cross}). Here, we have assumed that $\lambda$ is positive.

\item Wronskian identities for the Bessel functions:
\ba
&&J_\nu(z)Y'_\nu(z)-J'_\nu(z)Y_\nu(z)=\frac{2}{\pi z}\ ,
\label{Wronskian}\\
&&J_\nu(z)Y_{\nu+1}(z)-J_{\nu+1}(z)Y_\nu(z)=-\frac{2}{\pi z}\ .
\ea

\item Identities for the cross-product (\ref{cross}):
\ba
&&X_{\nu\nu'}(v,w)=-X_{\nu'\nu}(w,v)\ ,\\
&&X_{\nu,\nu+1}(z,z)=-\frac{2}{\pi z}\ ,\\
&&X_{\nu\nu}(v,w)X_{\nu'\nu'}(v,w)
-X_{\nu\nu'}(v,w)X_{\nu'\nu}(v,w)=X_{\nu\nu'}(v,v)X_{\nu\nu'}(w,w)\ ,
\\
&&X_{\nu\nu}(v,w)X_{\nu+1,\nu+1}(v,w)-X_{\nu,\nu+1}(v,w)X_{\nu+1,\nu}(v,w)=\frac{4}{\pi^2 vw}\ .
\ea

\item Other useful relations:\\
In the following, $Z_\nu(z),Z^*_\nu(z)$ denote either $J_\nu(z)$ or $Y_\nu(z)$.
\be
Z_{\nu-1}(z)+Z_{\nu+1}(z)=2\nu z^{-1}Z_\nu(z)\ .
\ee
\be
\frac{d}{dz}(z^{\pm\nu} Z_\nu(az))=\pm az^{\pm\nu} Z_{\nu\mp 1}(az)\ .
\ee
\be
\int^{z_1}_{z_0} dz\,z^{\pm\nu+1} Z_\nu(az)=\left[\pm\frac{z^{\pm\nu+1}}{a}Z_{\nu\pm 1}(az)\right]^{z_1}_{z_0}\ .
\label{int0}
\ee
\begin{align}
\int_{z_0}^{z_1}dz\,zZ_\nu(az)Z_\nu^*(az)
&=\left[
\frac{z^2}{4}\left(2Z_{\nu}(az)Z^*_{\nu}(az)-Z_{\nu-1}(az)Z^*_{\nu+1}(az)-Z_{\nu+1}(az)Z^*_{\nu-1}(az)\right)
\right]_{z_0}^{z_1}\ .
\label{int1}
\end{align}
For $a\ne b$,
\begin{align}
\int_{z_0}^{z_1}dz\,zZ_\nu(az)Z_\nu^*(bz)
&=\left[
\frac{z}{a^2-b^2}\left(aZ_{\nu+1}(az)Z^*_{\nu}(bz)-bZ_{\nu}(az)Z^*_{\nu+1}(bz)\right)
\right]_{z_0}^{z_1}
\nn\\
&=\left[
\frac{z}{a^2-b^2}\left(bZ_\nu(az)Z^*_{\nu-1}(bz)-aZ_{\nu-1}(az)Z^*_{\nu}(bz)\right)
\right]_{z_0}^{z_1}\ .
\label{int2}
\end{align}

\end{itemize}

\section{Explicit expressions of
mode functions and couplings}
\label{explicit}

In this appendix, we summarize the explicit expressions of masses and couplings for $d=4$ used in section \ref{scattering} and \ref{VMD}.

As we have seen in (\ref{NNND}), using the coordinate $\eta=Le^{-y/L}$, the mode functions in the ND and NN sectors are
\begin{align}
&\psi_n^{\rm ND}(\eta)= C_n\frac{\eta}{L}\left(
Y_0(m_n\eir) J_1(m_n\eta)-J_0(m_n\eir)Y_1(m_n\eta)\right)\ ,\\
&\psi_n^{\rm NN}(\eta)=\tilde C_n\frac{\eta}{L}\left(
Y_0(\tilde m_n\eir) J_1(\tilde m_n\eta)-J_0(\tilde m_n\eir)Y_1(\tilde m_n\eta)\right)\ ,
\end{align}
for $n=1,2,3,\cdots$ and
\be
\psi_0^{\rm NN}=e_0=\frac{g_{(5)}}{\sqrt{\yuv-\yir}}
\ee
for the zero mode in the NN sector.
The normalization constants $C_n$ and $\tilde C_n$ are chosen to satisfy (\ref{normalization_psiphi}). Using the formulas in Appendix \ref{bessel}, and the conditions (\ref{NN_X=0})--(\ref{ND_X=0}), they are obtained as
\begin{align}
&C_n^{-2}
=\frac{2}{\pi^2 g_{(5)}^2L}\frac{1}{m_n^2}\left(1-r_n^2\right)\ ,~~~
\tilde C_n^{-2}
=\frac{2}{\pi^2g_{(5)}^2L}\frac{1}{\tilde m_n^2}\left(1-\tilde r_n^2\right)\ ,
\end{align}
where
\ba
r_n:=\frac{J_0(\eir m_n)}{J_1(\euv m_n)}=\frac{Y_0(\eir m_n)}{Y_1(\euv m_n)}\ ,~~~
\tilde r_n:=\frac{J_0(\eir\tilde m_n)}{J_0(\euv \tilde m_n)}=\frac{Y_0(\eir \tilde m_n)}{Y_0(\euv \tilde m_n)}\ .
\ea

Then, the couplings $e_n$ and $a_n$ ($n=1,2,3,\cdots$) defined in (\ref{ep}) and (\ref{an}) are evaluated as
\begin{align}
e_n&
=g_{(5)}\sqrt{\frac{2}{L}}\frac{\tilde r_n}{\sqrt{1-\tilde r_n^2}}\ ,
\label{e1}
\\
a_n&
=-\frac{\sqrt{2L}}{g_{(5)}}\frac{1}{m_n\euv}\frac{r_n}{\sqrt{1-r_n^2}}\ .
\label{ma1}
\end{align}

The couplings $g_{n\pi\pi}$ and $\tilde g_{n\pi\pi}$ are computed by using (\ref{eq: g_n ND}) and (\ref{eq: g_n NN}):
\begin{align}
g_{n\pi\pi}&
=\frac{2g_{(5)}}{m_n^2}\sqrt{\frac{2}{L}}\frac{1}{\eir^2-\euv^2}
\frac{2-m_n\euv r_n}{\sqrt{1-r_n^2}}\ ,
\\
\tilde g_{n\pi\pi}&
=\frac{4g_{(5)}}{\tilde m_n^2}\sqrt{\frac{2}{L}}\frac{1}{\eir^2-\euv^2}
\frac{1-\tilde r_n}{\sqrt{1-\tilde r_n^2}}\ .
\end{align}

The asymptotic forms of the masses $m_n$ (ND sector) and $\tilde m_n$ (NN sector) for large $n$ are obtained by analyzing the conditions (\ref{ND_X=0}) and (\ref{NN_X=0}) using (\ref{Xasymp}):
\begin{align}
m_n\simeq \frac{\left(n-\frac12\right)\pi}{\eir-\euv}\sim\cO(n)\ ,~~~
\tilde m_n\simeq \frac{n\pi}{\eir-\euv}\sim\cO(n)
\ .
\end{align}
Then, we find that both $r_n$ and $\tilde r_n$ behave as
\be
r_n, \tilde r_n\simeq (-1)^n\sqrt{\frac{\euv}{\eir}}\sim\cO(n^0)
\ee
for large $n$, which implies
\be
e_n\sim\cO(n^0)\ ,~~~
a_n\sim\cO(n^{-1})\ ,~~~g_{n\pi\pi}\sim\cO(n^{-1})\ ,~~~
\tilde g_{n\pi\pi}\sim\cO(n^{-2})\ .
\label{couplings_asymp}
\ee

The behavior of $r_n$ and $\tilde r_n$ in the $\euv\ra 0$ limit is determined by using (\ref{Jlimit})--(\ref{Ylimit}) as
\begin{align}
&r_n\simeq -\frac{\pi}{2}j_n Y_0(j_n)\frac{\euv}{\eir}
=-\frac{1}{J_1(j_n)}\frac{\euv}{\eir}\ra 0
\ ,
\\
&\tilde r_n\simeq\frac{\pi}{2}\frac{Y_0(j_n)}{\log(\euv/\eir)}=\frac{1}{j_nJ_1(j_n)}\frac{1}{\log(\euv/\eir)}\ra  0\ ,
\end{align}
where $j_n$ is the $n$-th zero of the Bessel function $J_0(z)$.
Using these results, we find that
the normalization constants converge as
\be
C_n,~\tilde C_n
\ra
\pi g_{(5)}\sqrt{\frac{L}{2}} \frac{j_n}{\eir}\ ,
\ee
and masses and couplings behave as
\begin{align}
&e_n\simeq g_{(5)}\sqrt{\frac{2}{L}}\frac{1}{j_n J_1(j_n)}\frac{1}{\log(\euv/\eir)}\ra 0\ ,
\label{enlimit}\\
&e_0^2\simeq -\frac{g_{(5)}^2}{L\log(\euv/\eir)}\ra 0\ ,\\
&a_n\ra \frac{\sqrt{2L}}{g_{(5)}}\frac{1}{j_nJ_1(j_n)}\ ,
\label{anlimit}\\
&\eir m_n\ra j_n\ ,\\
&\eir(\tilde m_n-m_n)\simeq -\frac{1}{j_nJ_1(j_n)^2}\frac{1}{\log(\euv/\eir)}\ra 0\ ,\\
&g_{n\pi\pi},~\tilde g_{n\pi\pi}\ra
4g_{(5)}\sqrt{\frac{2}{L}}\frac{1}{j_n^2}\ ,
\label{gnpplimit}
\end{align}
in the $\euv\ra 0$ limit.
We can easily check that (\ref{mnen}) is satisfied.

\section{Another proof of (\ref{key_relation})}
\label{Another}

Although we gave a formal proof of (\ref{key_relation}) in section \ref{sumrules}, we provide another proof in this appendix, since (\ref{key_relation}) is one of the key relations in our paper.

We first define
\be
f(y;k^2):=1-k^2\sumn\frac{a_n}{k^2+m_n^2}\psi_n^{\rm ND}(y)\ .
\label{f(yk)}
\ee
The infinite sum in the right-hand side converges because of the asymptotic behavior (\ref{couplings_asymp}).
Then, with $\Delta_y$ defined in (\ref{Deltay}), it satisfies
\be
(k^2-\Delta_y)f(y;k^2)=
\lim_{N\ra\infty}k^2\hat\Psi_N(y)=
\left\{
\begin{array}{cc}
    0 & (y<\yuv) \\
    k^2 & (y=\yuv) 
\end{array}
\right.\ .
\label{Deltaf}
\ee
Next, let us expand (\ref{f(yk)}) with respect to $\psi^{\rm NN}_p(y)$ as
\be
f(y;k^2)=\sump b_p\psi_p^{\rm NN}(y)\ .
\ee
The coefficient $b_p$ can be calculated by the following trick:
\begin{align}
(k^2+\tilde m_p^2)b_p&=
\langle f(y;k^2),(k^2-\Delta_y)\psi_p^{\rm NN}\rangle_h
\nn\\
&=
\langle (k^2-\Delta_y)f(y;k^2),\psi_p^{\rm NN}\rangle_h+\left[
\frac{1}{g_{(5)}^2}k(y)(\p_y f(y;k^2))\psi_p^{\rm NN}(y)
\right]_{\yir}^{\yuv}
\nn\\
&=\Pi(k^2)e_p\ .
\end{align}
The second line is obtained by integrating by parts.
The first term of the second line vanishes due to (\ref{Deltaf}). The last expression is obtained using (\ref{an}) and (\ref{Pi2}).
Then, we have
\be
f(y;k^2)=\Pi(k^2)\sump\frac{e_p}{k^2+\tilde m_p^2}\psi_p^{\rm NN}(y)\ .
\ee
Taking the $y\ra\yuv$ limit, we obtain 
\be
1=\Pi(k^2)\sump \frac{e_p^2}{k^2+\tilde m_p^2}\ ,
\ee
which completes the proof of (\ref{key_relation}).

\bibliographystyle{JHEP}
\bibliography{Unification.bib}

\end{document}